\documentclass[trackchanges,twocolumn]{aastex7}

\usepackage{caption} 
\usepackage{physics}
\usepackage{xcolor}

\begin{document}

\title{Searching For Water Masers in the Central Molecular Zone with SWAG}

\author[0009-0005-0369-4364,gname=Dylan,sname=Ward]{Dylan Ward}
\affiliation{New Mexico Institute of Mining and Technology, 801 Leroy Place, Socorro, NM 87801, USA}
\affiliation{National Radio Astronomy Observatory, 1011 Lopezville Road, Socorro, NM 87801, USA}
\email[show]{dylan.ward@student.nmt.edu}  

\author[0000-0001-8224-1956,gname=J\"{u}rgen, sname=Ott ]{J\"{u}rgen Ott} 
\affiliation{National Radio Astronomy Observatory, 1011 Lopezville Road, Socorro, NM 87801, USA}
\affiliation{New Mexico Institute of Mining and Technology, 801 Leroy Place, Socorro, NM 87801, USA}
\email{jott@nrao.edu}

\author[0000-0001-9436-9471,gname=David,sname=Meier]{David S. Meier}
\affiliation{New Mexico Institute of Mining and Technology, 801 Leroy Place, Socorro, NM 87801, USA}

\email{david.meier@nmt.edu}

\author[0000-0001-6431-9633]{Adam Ginsburg}
\affiliation{Department of Astronomy, University of Florida, P.O. Box 112055, Gainesville, FL 32611, USA}
\email{adamginsburg@ufl.edu}

\author{Tierra M Candelaria}
\affiliation{New Mexico Institute of Mining and Technology, 801 Leroy Place, Socorro, NM 87801, USA}
\affiliation{National Radio Astronomy Observatory, 1011 Lopezville Road, Socorro, NM 87801, USA}
\email{tierra.candelaria@student.nmt.edu}

\author[0000-0002-9512-9792]{Dana K. Baylis-Aguirre}
\affiliation{New Mexico Institute of Mining and Technology, 801 Leroy Place, Socorro, NM 87801, USA}
\email{dana.baylisaguirre@nmt.edu}

\author[0000-0002-0533-8575]{Nazar Budaiev}
\affiliation{Department of Astronomy, University of Florida, P.O. Box 112055, Gainesville, FL 32611, USA}
\email{nbudaiev@ufl.edu}

\author[0000-0002-8186-4753,gname=Philip,sname=Edwards]{Philip G. Edwards}
\affiliation{CSIRO Space and Astronomy, Australia Telescope National Facility, Epping NSW 1710, Australia}
\email{philip.edwards@csiro.au}

\author[0000-0002-7495-4005]{Christian Henkel}
\affiliation{Max-Planck-Institut f{\"u}r Radioastronomie, Auf dem, H{\"u}gel 69, 53125 Bonn, Germany}
\email{chenkel@mpifr-bonn.mpg.de}

\author{James M. Jackson}
\affiliation{Green Bank Observatory, 155 Observatory Road, Green Bank, WV 24944, USA}
\email{jmjackso@nrao.edu}

\author[0000-0001-9281-2919]{Sergio Mart\'in}
\affiliation{European Southern Observatory, Alonso de C\'ordova, 3107, Vitacura, Santiago 763-0355, Chile}
\affiliation{Joint ALMA Observatory, Alonso de C\'ordova, 3107, Vitacura, Santiago 763-0355, Chile}
\email{Sergio.Martin@alma.cl}

\author[0000-0001-8782-1992]{Elisabeth A.C. Mills}
\affiliation{Department of Physics and Astronomy, University of Kansas, 1251 Wescoe Hall Drive, Lawrence, KS 66045, USA}
\email{eacmills@ku.edu}

\author[0000-0002-6753-2066]{Mark R. Morris}
\affiliation{Department of Physics and Astronomy, University of California, Los Angeles, CA 90095-1547 USA}
\email{morris@astro.ucla.edu}

\author[0000-0003-4793-7880]{Fabian Walter}
\affiliation{Max Planck Institut f\"ur Astronomie, K\"onigstuhl 17, D-69117 Heidelberg, Germany}
\email{walter@mpia.de}

\begin{abstract}

We present a catalog of 22 GHz H$_2$O masers detected with the Australia Telescope Compact Array as part of the Survey of Water and Ammonia in the Galactic Center (SWAG), covering the Central Molecular Zone (CMZ) at $\sim \! 0.9$\,pc spatial and 0.4\,km\,s$^{-1}$ spectral resolution. Using the \texttt{astrodendro} algorithm with a 5$\sigma$ threshold, we identify 593 maser sources and characterize their spectral properties with Gaussian fits. Cross-matching with multi-wavelength catalogs identifies 59 masers associated with young stellar objects (YSOs) and 248 with evolved stars (ESs). Additional associations include infrared (88), mid-infrared (38), submillimeter sources (20), NH$_3$ gas (13), dense cores (4), molecular clouds (6) and a small number of stellar and other counterparts (9) and 108 have no known counterpart.

Both YSO and ES masers are symmetrically distributed throughout the CMZ, in contrast to the molecular gas. For ES masers, this likely reflects orbital mixing, while for YSOs it may arise from line-of-sight projection effects or H$_2$O masers tracing more evolved stages. Using maser counts and lifetimes (1.6--3.0$\times10^4$\,yr), we estimate a low CMZ star formation rate of $\dot{M} \sim \!0.008-0.069$\,M$_{\odot}$\,yr$^{-1}$. A radio continuum estimate yields $\dot{M} \sim \! 0.018$\,M$_{\odot}$\,yr$^{-1}$, consistent with this range but likely a lower limit due to resolved-out emission. For ESs, correlations between mid-infrared color and H$_2$O wind speeds support a pulsation-enhanced, dust-driven wind mechanism. These results establish SWAG as the most complete H$_2$O maser survey of the CMZ to date.

\end{abstract}


\section{Introduction}
The Central Molecular Zone (CMZ) represents the inner 500 pc around the center of our Galaxy, located 8.2 kpc away \citep[Sgr A$^*$ position,][]{GravityCollab2019}, and is the nearest galactic nucleus. The CMZ contains several times $10^7$ M$_{\odot}$ of molecular gas, which is about five percent of the H$_2$ content of the entire galaxy \citep{Morris1996,Dahmen1998,BRYANT2021}. Molecular gas in the CMZ is asymmetrically distributed, with approximately 75\% concentrated at positive galactic longitudes \citep{Bally1988}. Compared to the Galactic disk, the CMZ exhibits higher gas temperature, increased pressure, broader line widths, and higher volume densities \citep{Morris1996,Ao2013,Ginsburg2016,Krieger2017, Mills2018, Candelaria2023, Nilipour2024}. These conditions make the CMZ an ideal region to study dense, dynamic environments, also found in the central regions of other galaxies, with higher sensitivity and resolution. 

Gas inflow from the Galactic bar drives non-circular motions and shocks along the leading edges of the bar, creating inflow channels from the Galactic disk toward the CMZ \citep{Binney1991,Sormani2015}. This inflow is thought to be time-variable \citep{Tress2024}, leading to episodic build-up of dense gas and bursts of star formation \citep{Kruijssen2014, Krumholz2017, Sormani2019}. Large-scale accretion from the Galactic disk dominates mass supply to the CMZ \citep{Armillotta2019, Sormani2019,Sormani_Barnes2019}, contributing to a mixed population of both young and evolved stars \citep{Kruijssen2014,BRYANT2021}. Despite its dense gas reservoir, the CMZ forms stars inefficiently \citep{Morris1996,Kruijssen2013,Kruijssen2014}. Proposed explanations include episodic star formation cycles, higher turbulent pressure increasing the density threshold for collapse, shear, and stellar feedback or tidal forces suppressing star formation efficiency \citep{Kruijssen2013,Kruijssen2014,Barnes2017, Sormani2020, BRYANT2021,Henshaw2023}.

Because the CMZ is heavily obscured at optical and near-infrared wavelengths, radio lines become an important tool for studying this environment. The 22.2350798 GHz H$_2$O maser transition ($6_{1,6} \rightarrow 5_{2,3}$) was first detected by \cite{Cheung1969} toward Sgr B2, the Orion Nebula, and W49, motivating subsequent H$_2$O surveys of H\,{\sc ii} regions, evolved stars, and protostars \citep{Buhl1969,Knowles1969, Litvak1969, Meeks1969, Schwartz1970}. The transition is collisionally pumped in post-shock regions and traces dense ($n_{H_2} \gtrsim 10^{7}$ cm$^{-3}$), warm ($T \gtrsim 400$\,K) gas \citep{Kylafis1987,Elitzur1989,Kylafis1991,Elitzur1992,Tools}, with the ratio of H$_2$O to H$_2$ number densities being in the range 10$^{-8}$--$10^{-2}$ \citep{Elitzur1979,Babkovskaia2006}. The maser transition is commonly associated either with shocks and outflows in young stellar objects (YSOs) \citep{Rodriguez1980,Elitzur1989}, or with the circumstellar envelopes of evolved stars such as Asymptotic Giant Branch (AGB) stars \citep{Kleinmann1978,Engels1986}. The H$_2$O masers associated with YSOs can trace both: collimated jets and protoplanetary disks \citep{Torrelles1997,Torrelles1998,Budaiev2025}, key ingredients in the formation of stars via accretion. In evolved stars, these masers are detectable in the circumstellar environment around 10--20 R$_{\star}$, having temperatures around 300--1000\,K, and H$_2$ number densities of $10^7 \! \lesssim n_{H_2} \lesssim \! 10^9$ cm$^{-3}$ \citep{Benson1996}, and in water fountain nebula \citep{Likkel1988,Sahai1999,Claussen2007}. Mapping the H$_2$O maser emission in the CMZ provides information on ongoing and previous star formation activity in a region more extreme than the disk.

Different maser species are valuable complementary tracers for identifying the H$_2$O maser counterparts. SiO masers are observed toward oxygen-rich evolved stars, and are detected inside the dust-formation layer at $\sim \!2$--4 R$_\star$, where densities exceed $10^{9}$ cm$^{-3}$ and temperatures surpass 1000\,K \citep{Gomez1990,Diamond1994,Kim2010,Gray2012book}. Although four SiO masers have been reported in star-forming environments \citep{Snyder1974,Hasegawa1986,Morita1992,Ginsburg2015}, these detections are rare compared with their well-established association with evolved stars. Detection of SiO maser emission alone is therefore a strong indication for an evolved star counterpart. Their line-of-sight velocities trace stellar motion \citep{Cho1996} and can constrain wind speeds in these stars, which are typically between 3 and 30\,km\,s$^{-1}$ \citep{SHofner2018}. Because H$_2$O masers form farther out in the circumstellar envelope, within the wind acceleration zone \citep{Hofner2008}, comparing SiO and H$_2$O velocities can reveal wind acceleration conditions in these systems. In contrast, class I CH$_3$OH masers are found towards star-forming regions and are collisionally pumped, but are offset from infrared sources, H\,{\sc ii} regions, OH and water masers \citep{Cragg1992,Ellingsen2005}, while class II CH$_3$OH masers are radiatively pumped \citep{Cragg1992,Sobolev1997}, found close to high-mass star-forming regions, or high-mass YSOs, and are often associated with H\,{\sc ii} regions and infrared sources \citep{Walsh1998,Ellingsen2005}. Together, these maser species enable the distinction between young and evolved stellar counterparts and provide kinematic diagnostics for the environments hosting the H$_2$O masers.

Previous H$_2$O maser studies toward the CMZ have included single-dish surveys, most notably the H$_2$O Southern Galactic Plane Survey \citep[HOPS;][]{Walsh2011}, which detected a limited number of CMZ masers but lacked the angular resolution required to fully resolve individual maser sites or identify counterparts. Interferometric observations have either targeted HOPS detections \citep{Walsh2014} or focused on specific CMZ regions or objects \citep[e.g.,][]{Levine1993,Caswell2011,Walsh2014,Lu2019,Sakai2023,Budaiev2025}. As a result, the overall maser population across the CMZ has remained poorly characterized. The Survey of Water and Ammonia in the Galactic center (SWAG) overcomes these limitations by providing a wide-field interferometric coverage of the entire CMZ with sub-parsec resolution \citep{Krieger2017}. SWAG contains several thermal molecular transitions and also includes the 22 GHz H$_2$O maser line, allowing for unbiased representation of young and evolved stellar maser sources within this complex environment.

In this paper, Section \ref{sec:data_observations} describes the details of the survey and observations. Section \ref{sec:extraction} goes into detail about the method for extracting the maser sources. Then Section \ref{sec:source_id_sec} explains the H$_2$O maser counterpart identification process. We describe what complementary tracers were used, spatial and kinematic requirements necessary for association, and information on the color diagrams used for identification. Section \ref{sec:results} discusses the global properties of the masers, including spatial distribution in the CMZ and luminosity function. The masers associated with YSOs and evolved stars are analyzed separately to highlight differences in their spectral and spatial properties. Additionally, a star formation rate from the H$_2$O masers tracing YSOs is estimated and wind speeds for the masers associated with evolved stars are derived. This work provides the first dedicated catalog and statistical characterization of H$_2$O masers covering the entire CMZ.

\section{Data and Observations} \label{sec:data_observations}
The Survey of Water and Ammonia in the Galactic Center (SWAG) is a molecular line survey that covers the entire CMZ, providing data from an area of approximately $-1.4^{\circ} \lesssim l \lesssim +2^{\circ}$, $|b| \lesssim 0.4^{\circ}$ \citep[project id: C2927; Ott et al. in prep;][]{Krieger2017}. Observations were carried out with the Australia Telescope Compact Array (ATCA) in its most compact H75 configuration, providing baselines of 31--89 m between five antennas. The sixth antenna at 4.4 km was excluded because its long baselines drastically reduce the surface brightness sensitivity and creates an extreme gap in ($u,v$)-coverage. The mosaic consists of about 6500 pointings observed over $\sim \! 525$ hr of on-source time, with typical integration times of four minutes per pointing. Each sky position was covered by at least three overlapping primary beams. Some fields were reobserved due to adverse weather, leading to variations in rms noise across the survey area \citep{Krieger2017}. The mean sensitivity across the survey ranges from $0.059$\,K to $\!0.257$\,K ($12$\,mJy to $\! 53$\,mJy), as determined by the sensitivity map described in Section \ref{sec:extraction}. The source extraction procedure described in Section \ref{sec:extraction} identifies emission above a minimum threshold of $5\sigma$, corresponding to approximately $0.30$--$1.29$\,K ($60$--$265$\,mJy) across this range of sensitivities.

SWAG targeted $\sim\!42$ spectral lines in two 2 GHz intermediate frequency (IF) bands using the Compact Array Broadband Backend \citep[CABB;][]{Wilson2011}, spanning 21.2--25.4 GHz. Each IF band contains 32 ``continuum'' channels (64 MHz each) and 16 zoom bands (2048 channels, 32 kHz per channel) for high-resolution line spectroscopy. The resulting synthesized beam is $\sim\!27'' \times 19''$, corresponding to $\sim \! 0.9$ pc at the Galactic center distance. The targeted lines include the 22.2350798 GHz H$_2$O maser transition, multiple ammonia inversion lines, and several radio recombination lines \citep{Krieger2017,Ott2018}. The spectral resolution is roughly 0.4\,km\,s$^{-1}$ for H$_2$O, whereas lines of other molecules (mostly thermal lines) were smoothed to 2\,km\,s$^{-1}$.

Data calibration and imaging were performed using an ATCA-specific version of \textsc{MIRIAD} \citep{Sault1995}. This is described in \cite{Krieger2017} and is summarized here for completeness. Standard procedures were followed for flagging instrumental artifacts and radio frequency interference. Cross-polarization is not necessary for the analysis, so the data were flagged. PKS 1934$-$638 served as the primary flux calibrator, PKS 1253$-$055 (3C\,279) as the bandpass calibrator, and PKS 1710$-$269 for gain and phase calibration. According to the ATCA calibrator database\footnote{\url{https://www.narrabri.atnf.csiro.au/calibrators/calibrator_database.html}}, the calibrators show a variation of about 15\% across the observation timescales. Continuum subtraction was applied in the visibility domain using a first-order polynomial fit to line-free channels determined from known rest frequencies and a $\pm400$ channel window.

Thermal lines were imaged with the \texttt{invert} and \texttt{mosmem} tasks to create mosaicked data cubes via maximum entropy deconvolution, followed by \texttt{restor} to add residuals. For the non-thermal, point-like H$_2$O maser lines, the Steer CLEAN algorithm \citep[\texttt{mossdi};][]{Steer1984} was used instead of \texttt{mosmem} for deconvolution. Because H$_2$O maser emission is expected to arise from compact or unresolved sources, a CLEAN-based approach is more appropriate for this emission. This choice reflects the difference spatial characteristics of the thermal and maser emission. Reconstruction of the residual and component images was finally done with the task \texttt{restor}

The 22 GHz water maser data cube exhibited prominent sidelobes around the brightest sources. Because these artifacts occur across multiple channels, an integrated intensity map was first created to identify their spatial locations (see Figure \ref{fig:nonmasked_mom0} in Appendix \ref{sec:appendix_figs}). These regions were then inspected channel by channel, and masks were created in CASA using the \texttt{drawmask} tool for channels in which sidelobes were present, including the Sgr B2 region where the extremely bright masers produced the strongest artifacts. The resulting channel-dependent masks were applied to the original cube with \texttt{immath}.

\begin{figure*}
\includegraphics[width=\linewidth]{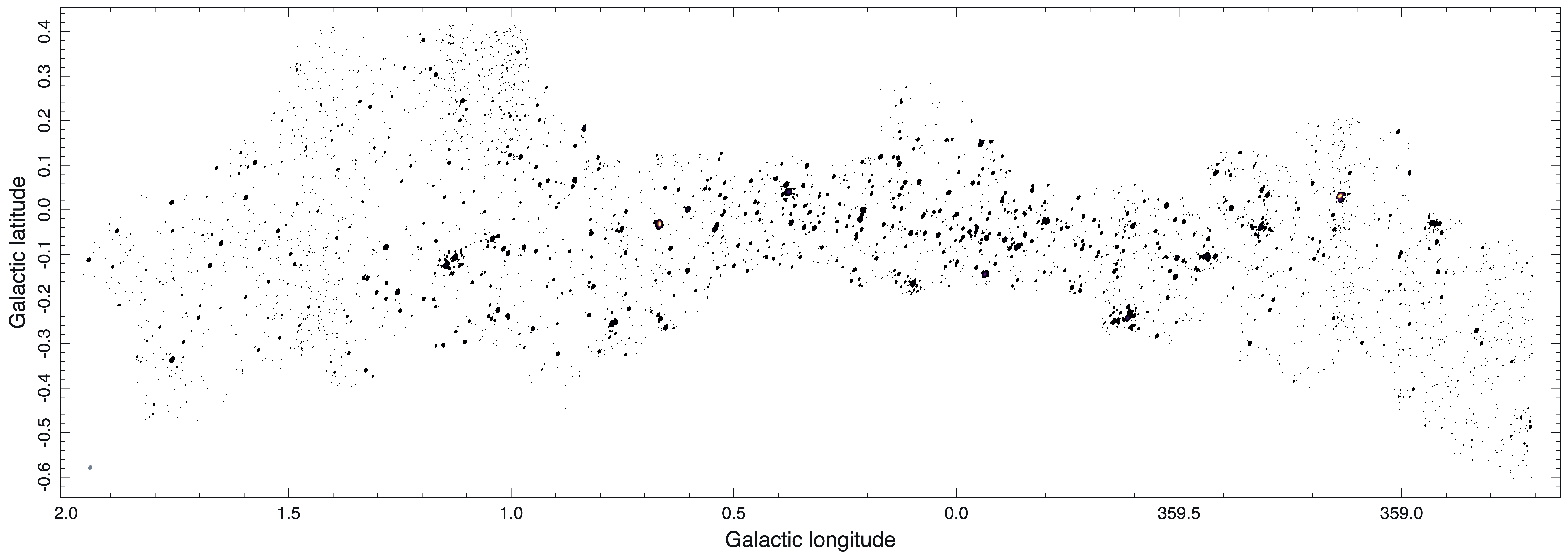}
\caption{The 5$\sigma$ integrated intensity map of 22 GHz water maser data after masking has been completed and applied.}
\label{fig:final_mom0}
\end{figure*}

The masking process substantially improved the quality of the maser cube, as illustrated in Figure \ref{fig:final_mom0}. With the sidelobe contamination removed, nearby maser features in the affected regions can be identified with greater confidence, enabling more reliable extraction of genuine emission. Because multiple channels were masked around the brightest masers, most notably in Sgr B2, some faint sources located within those masked areas may be removed, and the source count in those regions may be underestimated. However, the overall integrity of the data is improved, as the masking minimizes false detections and reduces confusion from imaging artifacts. The resulting cube provides a cleaner and more accurate representation of the 22 GHz H$_2$O maser emission across the CMZ and forms the basis for the source extraction and analysis presented in this work.

\section{Maser Extraction} \label{sec:extraction}

The Python package \texttt{astrodendro}\footnote{\url{http://www.dendrograms.org/}} was used to identify local maxima in the spectral cube associated with H$_2$O emission. At the angular resolution of SWAG, all masers are point sources, and \texttt{astrodendro} is therefore used purely as a peak-finding algorithm in position-position-velocity space rather than to characterize extended emission.

Because the noise in SWAG is not spatially uniform, the cube was divided into 31 subregions based on the sensitivity map, and \texttt{astrodendro} was run independently on each region. The sensitivity map was created using the \texttt{mossen} task in \textsc{MIRIAD}, which calculates the expected rms noise as a function of position in a mosaicked image. The sensitivity values agree with rms values in individual line-free channels of the SWAG cube (see the \texttt{mossen} documentation\footnote{\url{https://www.atnf.csiro.au/computing/software/miriad/doc/mossen.html}}). Each region contained relatively uniform noise levels and was chosen by inspection (see Figure \ref{fig:sens_regions} in Appendix \ref{sec:appendix_figs}). Neighboring regions overlap by approximately $1'$. To reduce false detections near region boundaries and masked areas affected by strong sidelobes, the outer 30$''$ of each region, roughly the beam size, was excluded. The mean sensitivity within each subregion was calculated from the sensitivity map, and the minimum and maximum of these regional mean values define the $0.059$--$0.257$\,K ($12$--$53$\,mJy) range quoted in Section~\ref{sec:data_observations}.

Uncertainties for the \texttt{astrodendro} detections are obtained by repeatedly adding random Gaussian noise (matched to the region's rms) to the cube, rerunning \texttt{astrodendro}, and measuring the resulting scatter in the clump properties. While \texttt{astrodendro} also reports the major and minor axes and position angle of each clump, these parameters can be influenced by the synthesized beam and by the detection threshold, particularly for unresolved or marginally resolved sources. The synthesized beam has dimensions of $26.9'' \times 18.9''$ with a position angle of $-29.3^\circ$. The measured source position angles are strongly concentrated around the beam position angle, with a median position angle of $-27.1^\circ$; 91.7\% of the detected sources have position angles within $20^\circ$ of the beam position angle. Sources with position angles more than $20^\circ$ from the beam are more frequently associated with nearly circular fitted morphologies: 30.6\% have a minor-to-major axis ratio greater than 0.8, compared with only 4.6\% of sources within $20^\circ$ of the beam position angle. Thus, sources with discrepant position angles are more likely to have similar fitted major and minor axes, for which the position angle is less well constrained. Position angles differing by $180^\circ$ are treated as equivalent. These results indicate that the measured orientations are generally consistent with the synthesized beam, while the discrepant position angles may in part result from the reduced constraint on the orientation of nearly circular sources. The measured major and minor axes have median values of $16.44''$ and $11.45''$, respectively. These values can be smaller than the synthesized beam because the \texttt{astrodendro} measurements characterize the emission above the adopted detection threshold and may therefore be affected by source clipping. Consequently, the major and minor axis measurements should not be interpreted as intrinsic sizes of the maser emission. The $1\sigma$ uncertainties are taken from the spread of these measurements, providing a noise-based Monte Carlo estimate of the measurement errors.

Clumps at the same spatial location but in different velocity channels are treated as separate detections in \texttt{astrodendro}. In SWAG, clumps with central coordinates within one pixel ($\sim \! 3''$) of each other were considered the same maser source. Maser spectra were extracted from the peak-intensity pixel identified by \texttt{astrodendro}, and fitted with one or more Gaussian components to extract peak intensity, velocity, and line width. Initial estimates for the fits were obtained using \texttt{scipy.signal.find\_peaks} with a 5$\sigma$ threshold, and spectra were fitted using \texttt{scipy.optimize.curve\_fit}. Gaussian amplitudes were constrained to be non-negative, and a broad upper bound, typically set above the observed peak, was applied for numerical stability. Each spectrum was visually inspected to confirm fit reliability. Maser sources with uncertainties equal to or exceeding the fitted parameter were manually refitted, to correct for clear failures in the automated procedure and ensure physically plausible fit parameters; broad single component fits to blended or multi-peaked spectra were retained where they provided a meaningful characterization of the overall emission. 

\begin{figure*}[hbt!]
\includegraphics[width=\linewidth]{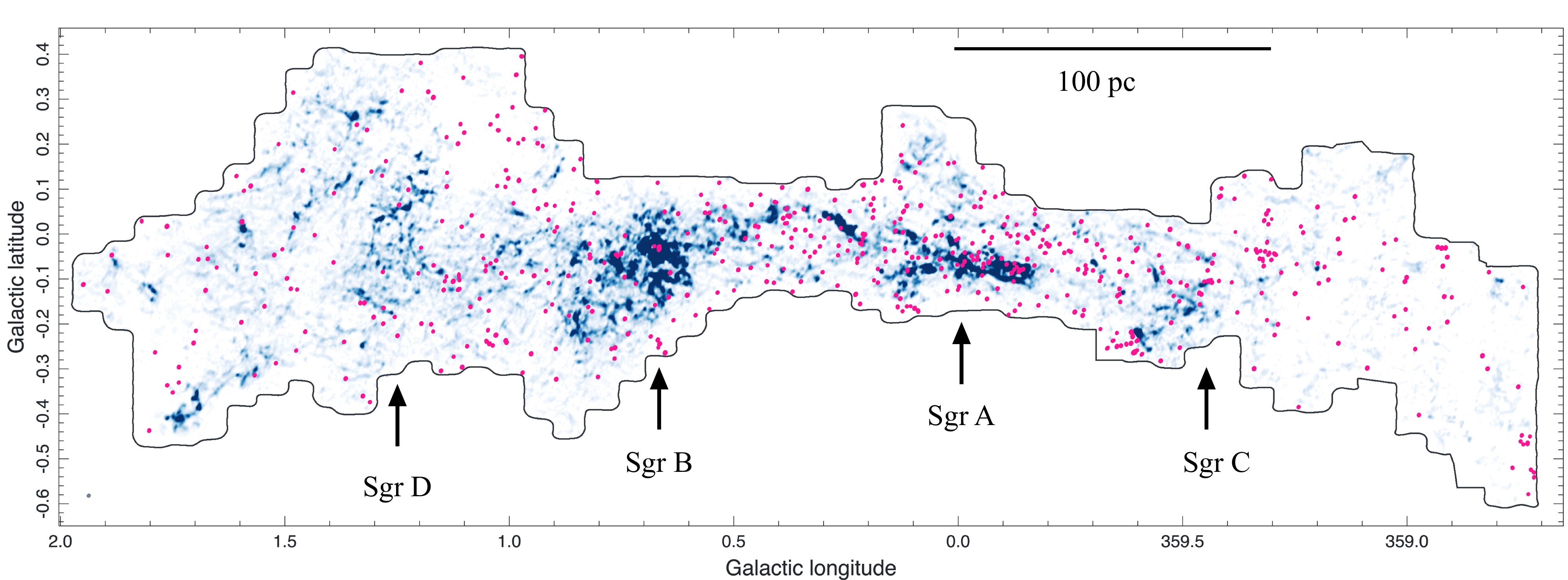}
\caption{NH$_3$ (3,3) integrated intensity map (Candelaria et al., in prep) showing the field of view of SWAG with all the detected 22 GHz H$_2$O maser positions shown as pink ellipses.}
\label{fig:positions}
\end{figure*}

A total of 593 H$_2$O masers, matching the detection criteria, were found by SWAG toward the CMZ. Their spatial distribution is shown in Figure \ref{fig:positions}, where each detection is marked by a pink ellipse on the NH$_3$ (3,3) integrated intensity map (Candelaria et al., in prep). Of these, 29 have been previously reported H$_2$O masers within 3$''$. The \texttt{astrodendro} extraction parameters and Gaussian fit results are summarized in Tables \ref{tab:astrodendro} and \ref{tab:ironclad}.

\begin{splitdeluxetable*}{ccccccBcccccccc}
\digitalasset
\tabletypesize{\scriptsize}
\tablewidth{0pt}
\tablecaption{Information obtained from astrodendro for each SWAG H$_2$O maser source. \label{tab:astrodendro}}
\tablehead{\colhead{ID} & \colhead{GLON} & \colhead{$\sigma_{\mathrm{GLON}}$} & \colhead{GLAT} & \colhead{$\sigma_{\mathrm{GLAT}}$} & \colhead{PA} & \colhead{MajAxis} & \colhead{$\sigma_{\mathrm{MajAxis}}$} & \colhead{MinAxis} & \colhead{$\sigma_{\mathrm{MinAxis}}$} & \colhead{ClumpArea} & \colhead{$\sigma_{\mathrm{ClumpArea}}$} & \colhead{EllipseArea} & \colhead{$\sigma_{\mathrm{EllipseArea}}$} \\ \colhead{} & \colhead{(deg)} & \colhead{(deg)} & \colhead{(deg)} & \colhead{(deg)} & \colhead{(deg)} & \colhead{(arcsec)} & \colhead{(arcsec)} & \colhead{(arcsec)} & \colhead{(arcsec)} & \colhead{(arcsec2)} & \colhead{(arcsec2)} & \colhead{(arcsec2)} & \colhead{(arcsec2)}}
\startdata
1 & 358.7171 & 0.0006 & $-$0.5411 & 0.0008 & $-$24.6 & 16.1 & 1.56 & 9.65 & 0.84 & 441 & 137 & 122 & 26 \\
2 & 358.7177 & 0.0006 & $-$0.5301 & 0.0007 & 25.1 & 13.18 & 1.44 & 11.02 & 1.1 & 387 & 115 & 114 & 28 \\
3 & 358.724 & 0.0005 & $-$0.5242 & 0.0006 & 8.4 & 14.5 & 1.64 & 11.36 & 1.68 & 522 & 462 & 129 & 46 \\
4 & 358.7263 & 0.0006 & $-$0.4502 & 0.0007 & $-$44.3 & 11.06 & 1.28 & 8.3 & 1.06 & 261 & 157 & 72 & 21 \\
5 & 358.7299 & 0.0007 & $-$0.5787 & 0.0006 & $-$24.4 & 10.08 & 1.74 & 7.73 & 0.82 & 225 & 46 & 61 & 20 \\
6 & 358.7315 & 0.0007 & $-$0.4656 & 0.0008 & $-$4.5 & 23.42 & 4.5 & 13.18 & 2.27 & 909 & 555 & 242 & 102 \\
7 & 358.7408 & 0.0006 & $-$0.4678 & 0.0007 & $-$243.4 & 13.18 & 1.29 & 9.83 & 1.03 & 396 & 205 & 102 & 26 \\
8 & 358.7417 & 0.0006 & $-$0.1178 & 0.0007 & $-$28.1 & 13.76 & 1.9 & 10.95 & 2.68 & 468 & 335 & 118 & 58 \\
\enddata
\tablecomments{The full version of Table \ref{tab:astrodendro} in the machine-readable format will be published in the online journal. A small sample of the table is shown here. Column 1 lists the SWAG maser ID. Column 2 gives the Galactic longitude from Astrodendro, and Column 3 provides its uncertainty. Columns 4 and 5 list the Galactic latitude and its uncertainty. Column 6 gives the position angle of the estimated ellipse. Columns 7 and 8 provide the major axis and its uncertainty, and Columns 9 and 10 give the minor axis and its uncertainty. Column 11 lists the clump area measured by Astrodendro, with its uncertainty in Column 12. Column 13 shows the clump area estimated as an ellipse, and Column 14 provides the corresponding uncertainty. \textbf{The fitted axes, position angles, and areas characterize the detected emission and should not be interpreted as intrinsic maser sizes, since they may be affected by the synthesized beam and the adopted detection threshold.}}
\end{splitdeluxetable*}

\begin{deluxetable*}{ccccccc}
\digitalasset
\tabletypesize{\scriptsize}
\tablewidth{0pt} 
\tablecaption{Gaussian fit information for each SWAG H$_2$O maser source. \label{tab:ironclad}}
\tablehead{
\colhead{ID} & \colhead{Amp} & \colhead{$\sigma_\mathrm{Amp}$} & \colhead{Centroid} & \colhead{$\sigma_\mathrm{Centroid}$} & \colhead{FWHM} & \colhead{$\sigma_\mathrm{FWHM}$}\\
\colhead{} & \colhead{(K)} & \colhead{(K)} & \colhead{($\rm km~s^{-1}$)} & \colhead{($\rm km~s^{-1}$)} & \colhead{($\rm km~s^{-1}$)} & \colhead{($\rm km~s^{-1}$)}
}
\startdata
1  & 1.04 & 0.13 & $-$21.93 & 0.07 & 1.14 & 0.16 \\
2  & 0.74 & 0.10 & $-$22.03 & 0.13 & 1.83 & 0.30 \\
3  & 1.06 & 0.12 & $-$21.92 & 0.08 & 1.59 & 0.20 \\
4  & 0.72 & 0.10 & $-$21.71 & 0.13 & 1.78 & 0.30 \\
5  & 1.04 & 0.28 &  36.42 & 0.05 & 0.58 & 0.20 \\
6  & 1.19 & 0.13 & $-$21.82 & 0.06 & 1.14 & 0.14 \\
7  & 1.04 & 0.11 & $-$21.79 & 0.08 & 1.52 & 0.19 \\
8  & 0.95 & 0.13 & $-$32.05 & 0.08 & 1.25 & 0.19\\
\enddata
\tablecomments{The full version of Table \ref{tab:ironclad} in the machine-readable format will be published in the online journal. A small sample of the table is shown here. Column 1 lists the maser ID and is only populated when spectral information for a distinct maser source is presented. Columns 2, 4, and 6 provide the amplitude, velocity centroid, and FWHM derived from the Gaussian fit, respectively, with their associated uncertainties given in Columns 3, 5, and 7.}

\end{deluxetable*}

\section{Source Identification} \label{sec:source_id_sec}
To determine the origins of the detected H$_2$O maser emission, counterparts were identified using catalog cross-matching \citep[positional cross-matching among all datasets was performed with TOPCAT;][]{topcat2005}, SIMBAD\footnote{\url{https://simbad.u-strasbg.fr/simbad/}} queries, ancillary data, and analysis of IR color-magnitude and color-color diagrams. Unlike most previous H$_2$O maser surveys that target specific stellar populations such as YSOs or evolved stars (ESs), SWAG observes the entire CMZ without prior selection, allowing all maser populations to be detected. Counterpart associations require spatial overlap and velocity coincidence, when available.

A SWAG maser is considered to be associated with a potential counterpart if the positional offset was less than $3''$ (one pixel). This conservative threshold was adopted based on the estimated positional uncertainty \citep{Thompson2017}, 
\begin{equation}
    \sigma_\theta = \frac{\theta_{\text{res}}}{2\mathcal{R}_{\text{sn}}},
\end{equation}
where $\theta_{\text{res}}$ approximately 30$''$ and $\mathcal{R}_{\text{sn}}$ is the signal-to-noise ratio. For SNR = 5, then $\sigma_\theta$ $\approx\!3''$. Given that $3''$ corresponds to $\sim\!0.1$ pc ($\sim \! 2\times10^4$ AU) at the Galactic center, this scale is substantially larger than the typical size of protostellar disks or circumstellar envelopes. This indicates that multiple stellar objects may lie within a single SWAG pixel. Associations with separations of $3''$-$4.5''$ but lacking velocity information are flagged with a `?', indicating a lower-confidence in the identification. Table \ref{tab:datasets} lists the surveys and datasets cross-referenced with the SWAG H$_2$O masers and whether the association criteria was met.

\startlongtable
\begin{deluxetable*}{p{0.7in}p{1.0in}p{0.9in}p{1.1in}p{2.2in}c}
\tabletypesize{\scriptsize}
\tablewidth{\textwidth} 
\tablecaption{Surveys and datasets used to identify and classify counterparts to SWAG H$_2$O masers \label{tab:datasets}}
\tablehead{
\colhead{Reference} &  \colhead{Source Type} & \colhead{$\nu$ or $\lambda$} & \colhead{Telescope} & \colhead{Resolution} & \colhead{Association} \\
}
\startdata
\cite{Slysh1994} & CH$_3$OH masers & 44 GHz & Parkes & 1.6$'$; 0.053 km s$^{-1}$ & Y \\
\cite{Caswell1995} & CH$_3$OH masers & $6.7~\mathrm{GHz}$ & Parkes & $3.3'$; $0.088~\mathrm{km~s^{-1}}$ & Y \\
\cite{Caswell1996-meth} & CH$_3$OH masers & $6.7~\mathrm{GHz}$ & ATCA & $2'' \times 4''$; $0.18~\mathrm{km~s^{-1}}$ & Y \\
\cite{Mehringer1997} & CH$_3$OH masers & $44.1~\mathrm{GHz}$ & VLA & $4'' \times 2''$; $0.33~\mathrm{km~s^{-1}}$ & Y  \\
\cite{Walsh1997} & CH$_3$OH masers & 6.7 GHz & Parkes & 3.3'; 0.18 km s$^{-1}$ & Y \\
\cite{Walsh1998} & CH$_3$OH masers & 6.7 GHz & ATCA & $\sim\!2''$; 0.18 km s$^{-1}$\tablenotemark{a} & N \\
\cite{VES2000} & CH$_3$OH masers & 95 GHz & MOPRA & 52$''$; 0.39 km s$^{-1}$, & Y \\
\cite{Caswell2010} & CH$_3$OH masers & $6.7~\mathrm{GHz}$ & Parkes; ATCA & $\sim2''$; $0.11~\mathrm{km~s^{-1}}$\tablenotemark{b} & Y  \\
\cite{Yusef-Zadeh2013} & CH$_3$OH masers & 36.2 GHz & VLA & $1.8'' \times 0.7''$; $16.6~\mathrm{km~s^{-1}}$ & Y \\
\cite{Urquhart2013} & CH$_3$OH masers & 6.7 GHz & APEX & 19.2$''$; N/A & Y \\
\cite{Cotton2016} & CH$_3$OH masers & $36.2~\mathrm{GHz}$ & VLA & $0.14'' \times 0.05''$; 1 km s$^{-1}$ & Y \\
\cite{Rickert2017} & CH$_3$OH masers & 6.7 GHz & VLA & $0.86'' \times 0.29''$; 0.4 km s$^{-1}$ & Y \\
\cite{Lu-Mills2019} & CH$_3$OH masers & 6.7 GHz & VLA & 1$''$; 0.35 km s$^{-1}$ & Y \\
\cite{Walsh2014} & H$_2$O masers & 22.2 GHz & ATCA & $0.55'' \times 0.35''$--$14.0''\times 10.2''$; 0.42 km s$^{-1}$ & Y \\
\cite{Lu2019} & H$_2$O masers & $22.235~\mathrm{GHz}$ & VLA &
$2.8'' \times 2.2''$--$3.6'' \times 2.4''$; $0.2~\mathrm{km~s^{-1}}$ & Y \\
\cite{Qiao2018} & OH masers & 1612, 1665, 1667, 1720 MHz & ATCA & $13'' \times 4.5''$--$20'' \times 7''$; $0.09~\mathrm{km~s^{-1}}$ & Y \\
\cite{Messineo2002} & SiO masers & 86 GHz & IRAM 30 m & 29$''$; 1.1 km s$^{-1}$ & Y \\
\cite{Deguchi2004} & SiO masers & 43 GHz & Nobeyama 45 m & $40''$; $0.3~\mathrm{km~s^{-1}}$ & N \\ 
\cite{Deguchi2004variable} & SiO masers & 43 GHz & Nobeyama 45-m & $40''$; $0.3~\mathrm{km~s^{-1}}$ & Y \\
\cite{Stroh2019} & SiO masers & 86 GHz & ALMA &  3$''$; 0.85 km s$^{-1}$ & N \\
\cite{Lu2026} & SiO masers & $86~\mathrm{GHz}$ & ALMA &
$\sim2''$; $1.7~\mathrm{km~s^{-1}}$ & Y \\
\cite{Lindqvist1992} & OH masers and OH/IR stars & 1612 MHz & VLA & 6$''$--8$''$; 1.36 km s$^{-1}$ & Y \\
\cite{Sevenster1997} & OH masers & $1612~\mathrm{MHz}$ & ATCA & $6'' \times 12''$; $1.46~\mathrm{km~s^{-1}}$ & Y \\
\cite{Sjouwerman1998} & OH masers & $1612~\mathrm{MHz}$ & VLA; ATCA & $17''$--$37''$; $1.14$--$2.27~\mathrm{km~s^{-1}}$\tablenotemark{d} & Y \\
\cite{Felli2002} & YSO candidates & 7, 15 m & ISO/ISOCAM & $\sim3''$,$\sim6''$; N/A & Y \\
\cite{Yusef-Zadeh2009} & YSO candidates & 3.6--24 $\mu\mathrm{m}$ & Spitzer/IRAC, MIPS; MSX & $2''$, $6''$, $18.3''$; N/A\tablenotemark{e} & Y \\
\cite{An2011} & YSO candidates & $5$--$35~\mu\mathrm{m}$ & Spitzer/IRS & 3.7$''$--22.3$''$; $\lambda/\Delta\lambda\sim\!60$--$120,\ \sim\!600$\tablenotemark{c} & Y \\
\cite{Kuhn2021} & YSO candidates & $3.6$--$8.0~\mu\mathrm{m}$ & Spitzer/IRAC & $1.66''$--$1.98''$; N/A & Y \\
\cite{Benson1984} & H\,{\sc ii} regions & $4.885,\ 15.015~\mathrm{GHz}$ & VLA & $1.04''$--$2.71''$; N/A & Y \\
\cite{Chini1987} & H\,{\sc ii} regions & $1$--$5~\mu\mathrm{m}$ & ESO 1-m & $6''$--$15''$; N/A & Y \\
\cite{Gaume1995} & H\,{\sc ii} regions & $22.4~\mathrm{GHz}$ & VLA & $2.03''\times1.89''$--$0.27''\times0.23''$; N/A & Y \\
\cite{Schultheis2000} & Variable stars & $0.8$--$2.15~\mu\mathrm{m}$ & ESO 1-m & 1$''$--3$''$; N/A & Y \\
\cite{Glass2001} & Variable stars & $1.25$--$2.2~\mu\mathrm{m}$ & SAAO 0.75-m & $0.8''$--$0.9''$; N/A & Y \\
\cite{Matsunaga2009} & Variable stars & $1.25,\ 1.63,\ 2.14~\mu\mathrm{m}$ & IRSF 1.4-m and SIRIUS & $1.0''$--$1.3''$; N/A & Y \\
\cite{Samus2017} & Variable stars & Various & Various & Various; N/A & Y \\
\cite{Braga2019} & Variable stars & $0.9$--$2.5~\mu\mathrm{m}$ & VISTA/VIRCAM & $0.51''$; N/A & Y \\
\cite{GaiaDR3data2020,GaiaDR3variability2022} & Stellar catalog & $330$--$1050~\mathrm{nm}$ & Gaia &
$\sim1.5''$; $R\sim11\,700$ & Y \\
\cite{Green2014} & SNRs & Various & Various & Various; N/A & Y \\
\cite{Purcell2012} & NH$_3$ emission & 23.7 GHz & Mopra 22 m & 2$'$; 0.42 km s$^{-1}$ & Y \\
\cite{Immer2016} & Molecular clouds & $218,\ 291~\mathrm{GHz}$ & APEX & $30''$ ($218~\mathrm{GHz}$), $24''$ ($291~\mathrm{GHz}$); $0.9~\mathrm{km~s^{-1}}$ & Y \\
\cite{Miville-Desch2017} & Molecular clouds & $115~\mathrm{GHz}$ & CfA 1.2-m; CTIO 1.2-m &
$\sim7.5'$; 1.3 km s$^{-1}$ & Y \\
\cite{Cabral2021} & Molecular clouds & $220.399~\mathrm{GHz}$ & APEX & $28''$; $0.25~\mathrm{km~s^{-1}}$ & Y \\
\cite{Green1974} & Radio continuum & $408~\mathrm{MHz}$ & Molonglo Cross & $2.86' \times 2.86'$; N/A & Y \\
\cite{Liszt1992} & Radio continuum & 1616 MHz & VLA & $13.2'' \times 23''$; N/A & Y \\
\cite{Contreras2013} & Submillimeter continuum  & 870 $\mu$m & APEX & 19.2$''$; N/A & Y  \\
\cite{Francesco2008} & Submillimeter continuum  &
$450,\ 850~\mu\mathrm{m}$ & JCMT/SCUBA & $17.3''$--$22.9''$; N/A & Y \\
\cite{Qin2008} & Molecular gas and submillimeter continuum  & $1.3~\mathrm{mm}$ & SMA & $5.4'' \times 3.2''$; $1.1~\mathrm{km~s^{-1}}$ & Y \\
\cite{Qin2011} & Submillimeter continuum sources & $850~\mu\mathrm{m}$ & SMA & $0.4'' \times 0.24''$; $\sim \! 0.7$ km s$^{-1}$ & N \\
\cite{Miettinen2012} & Submillimeter continuum sources & $870~\mu\mathrm{m}$ & APEX/LABOCA & $19.2''$; N/A & Y \\
\cite{Csengeri2017} & Submillimeter continuum sources & $870~\mu\mathrm{m}$ & APEX/LABOCA & $19.2''$; N/A & Y \\
\cite{Parsons2018} & Submillimeter continuum sources &
$450,\ 850~\mu\mathrm{m}$ & JCMT/SCUBA-2 & $7.9''$ ($450~\mu\mathrm{m}$), $13.0''$ ($850~\mu\mathrm{m}$); N/A & Y \\
\cite{Spitzer2008} & Infrared  & 3.6--8.0 $\mu$m & Spitzer/IRAC & $\sim \! 2''$; N/A & Y \\
\cite{Robitaille2008} & Infrared  & $4.5,\ 8.0~\mu\mathrm{m}$ & Spitzer/IRAC & $\sim2''$; N/A & Y \\
\cite{AllWISE2013} & Mid-infrared  & $3.4$--$22~\mu\mathrm{m}$ & WISE & $6.1''$--$12.0''$; N/A & Y \\
\cite{Muno2006} & X-ray  & $0.5$--$8~\mathrm{keV}$ & Chandra/ACIS-I & $0.49''$; N/A & Y \\
\enddata
\tablenotetext{a}{The spatial resolution is estimated from $\theta \approx 1.22 \times\lambda/D$, where $\lambda$ is the observing wavelength and $D=6$ km is the maximum ATCA baseline.}
\tablenotetext{b}{The angular resolution refers to the high-resolution ATCA follow-up observations, while the spectral resolution refers to the Parkes MMB survey observations.}
\tablenotetext{c}{The spatial values refer to the IRS slit dimensions: $3.7''$ (SL), $10.7''$ (LL), $4.7''\times11.3''$ (SH), and $11.1''\times22.3''$ (LH).}
\tablenotetext{d}{The VLA low- and high-resolution cubes have spatial resolutions of $37''$ and $17''$, with velocity resolutions of $1.14$ and $2.27~\mathrm{km~s^{-1}}$, respectively. The ATCA cube has a spatial resolution of $37''$ and velocity resolution of $1.45~\mathrm{km~s^{-1}}$.}
\tablenotetext{e}{The spatial resolutions are approximately $2''$ for IRAC, $6''$ for MIPS at $24~\mu\mathrm{m}$, and $18.3''$ for MSX.}
\tablecomments{Columns 1--3 give the survey or dataset reference, the type of objects observed, and the observing frequency or wavelength, respectively. Columns 4 and 5 give the telescope and angular and spectral resolutions, respectively, with resolution listed in the format spatial;velocity when applicable. Column 6 indicates whether at least one source in the survey or dataset was associated with a SWAG H$_2$O maser: `Y' indicates that an association was identified, while `N' indicates that no association was identified.}
\end{deluxetable*}

For ES candidates with available line-of-sight velocities, associations were accepted when the velocity difference to the maser was less than 30\,km\,s$^{-1}$, consistent with typical AGB wind speeds \citep{SHofner2018}. The same criteria were applied to SiO masers since they are known ES tracers.

To supplement the ES identifications, SiO maser data ($v = 1$, $J = 2-1$ at 86.33992 GHz) from the interferometric observations of the ALMA CMZ Exploration Survey (ACES) were analyzed \citep[][]{Nonhebel2024,Sofue2025,Longmore2026,Ginsburg2026,Lu2026}. For the SiO maser data, ACES observed 45 fields across the CMZ using ALMA's 12-m array and 7-m Atacama Compact Array, covering $-0.6^{\circ} \lesssim l \lesssim 0.9^\circ$, $-0.3^\circ \lesssim b \lesssim 0.1^\circ$. The SiO maser data have 1.7\,km\,s$^{-1}$ spectral resolution, where channel widths are 0.85\,km\,s$^{-1}$. To compare with SWAG, the ACES data were smoothed to the SWAG beam size and trimmed to a $\pm250$\,km\,s$^{-1}$ velocity range. Emission peaks exceeding 5$\sigma$ were accepted as detections after visual inspection to exclude thermal H$^{13}$CN ($J=1-0$) contamination at nearby frequencies. 

Associations with class II CH$_3$OH masers \citep{Walsh1997,Caswell2010,Rickert2019} were made using a 3$''$ separation and a maximum velocity difference of 20\,km\,s$^{-1}$, following \cite{Szymczak2005}. Because class II CH$_3$OH masers trace massive star-forming regions \citep{Cragg1992,Ellingsen2005}, H$_2$O masers matching these are interpreted as related to YSOs. For class I CH$_3$OH masers \citep{Mehringer1997,VES2000,Yusef-Zadeh2013,Cotton2016}, which can appear up to $\sim\!0.5$-$2$ pc from the site of origin \citep{Kurtz2004}, the association radius was increased to $13''$ (0.5 pc) with the same velocity constraint.

Class I CH$_3$OH masers have also been detected in clouds with no star formation activity \citep{Sjouwerman2010,Zhang2016} and toward supernova remnants \citep{Pihlstrom2014}, indicating that they are not exclusively associated with star forming regions. In clouds, these masers are thought to arise from shocks, such as cloud-cloud or supernova remnant-cloud interactions, possibly occurring before individual stars are formed \citep{Sjouwerman2010}. In this paper, because these are rare, we assume an association with class I CH$_3$OH masers hints at a star forming region, unless other evidence suggests otherwise.

Broader associations were also explored with submillimeter, millimeter, or radio continuum sources \citep{Liszt1992,Spitzer2008,AllWISE2013,Parsons2018,Francesco2008,Contreras2013}. These objects are typically more extended, so a search radius of $12''$ was adopted based on the effective beam radius $r_{eff} = \sqrt{\theta_{smaj}\theta_{smin}}$ rounded to the pixel scale. When physical source sizes were available, the maser was required to lie within the boundary of the potential counterpart.

Maser positions were also compared with NH$_3$  gas detected in SWAG \citep[Candelaria et al. in prep;][]{Krieger2017}. SWAPS (Candelaria et al. in prep) is a combination of SWAG and H$_2$O Southern Galactic Plane Survey \citep[HOPS;][]{Walsh2011,Purcell2012,Longmore2013} single dish Mopra observations to recover extended NH$_3$ structure. All six NH$_3$ transitions ((1,1)--(6,6)) were fit using \texttt{pyspeckit}, yielding parameters such as peak intensitiy, centroid velocity, and FWHM; line widths from the six transitions were measured per pixel and averaged to obtain a single representative value (Candelaria et al., in prep). A spatial offset of $<12''$ and a velocity difference within $3\Delta \overline{v_{NH_3}}$, corresponding to three times the average line width from the SWAPS line width map (Candelaria et al., in prep.), was required in order to assign an NH$_3$ counterpart.

Although HOPS includes 22 GHz H$_2$O data, it is used here only to provide short-spacing information for the NH$_3$ emission; the SWAG H$_2$O maser data were not zero-spacing corrected, as the maser emission is compact rather than extended. When an H$_2$O maser was spatially and kinematically associated with NH$_3$ emission but showed no association with any other tracer, it was recorded as NH$_3$-only association. The same velocity requirement for NH$_3$ association ($3\Delta \overline{v_{NH_3}}$) is applied for molecular cloud associations if the H$_2$O maser is within the bounds of the cloud. Masers without any clear spatial or kinematic association were classified as ``unknown.''

\begin{figure*}[hbt!]
\includegraphics[width=\linewidth]{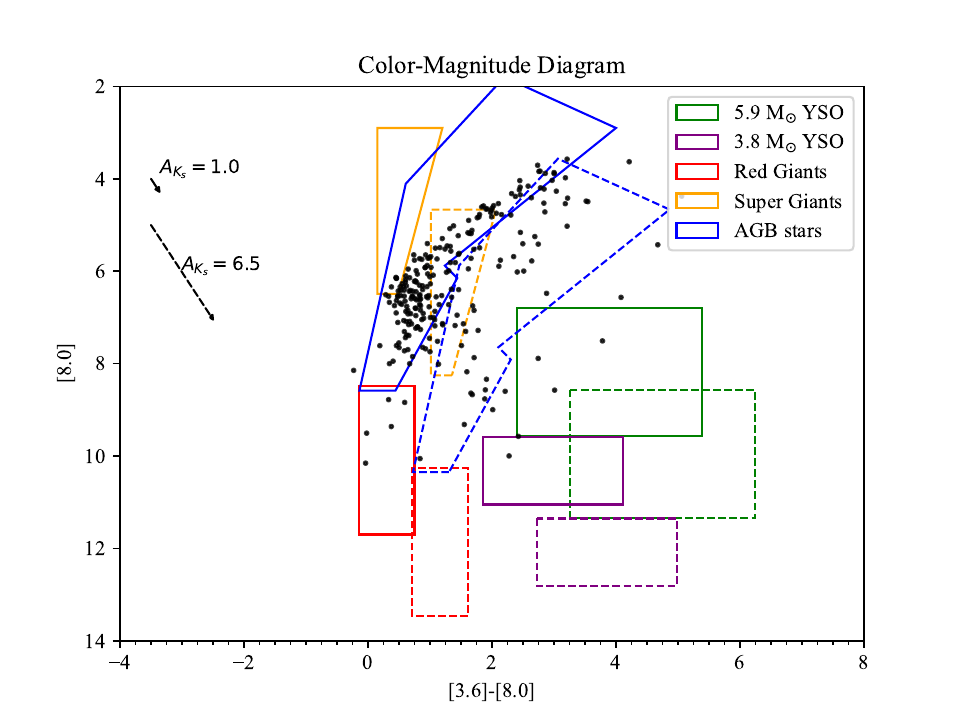}
\caption{[8.0] vs. [3.6]$-$[8.0] color–magnitude diagram showing 246 SWAG H$_2$O masers with \textit{Spitzer} counterparts that have [8.0] and [3.6] information. Regions used to classify sources by stellar type are overlaid. YSO classification boxes are adopted from \cite{Whitney2003,Whitney2004} and placed at the Galactic center distance. Evolved star regions are adopted from \cite{Blum2006}, also shifted to the Galactic center distance. Arrows indicate reddening vectors based on the extinction law from \cite{Chen2018} and \cite{Wang2019}. Solid boundaries correspond to an extinction value of $A_{k_s} = 1$, while dotted boundaries correspond to $A_{k_s} = 6.5$.}
\label{fig:all_regions_cmd}
\end{figure*}

Infrared photometry was used to place sources associated with SWAG masers onto color-magnitude diagrams (CMDs) and color-color diagrams (CCDs) to further identify YSO and ES counterparts. Existing infrared-selected YSO catalogs were also used when available as complementary information for identifying maser counterparts. However, these catalogs were constructed using their own selection criteria and are not necessarily complete for the H$_2$O maser-selected population. We therefore use CMD and CCD analyses as an additional, independently applied diagnostic rather than relying solely on existing catalogs. The Galactic center point-source catalog from \textit{Spitzer} \citep{Spitzer2008}, containing $\sim \!10^6$ objects with 3.6--8.0 $\mu$m photometry, was cross-referenced with SWAG H$_2$O maser detections. The Spitzer catalog \citep{Spitzer2008} was selected because it provides extensive infrared point source coverage in the Galactic center, allowing for systematic cross-matching with SWAG H$_2$O masers. Source classification followed the [8.0] versus [3.6]$-$[8.0] CMD method from \cite{Spitzer2008}, with YSO and ES regions adapted from \cite{Whitney2003,Whitney2004} and \cite{Blum2006}, respectively, and corrected to the Galactic center distance (Figure \ref{fig:all_regions_cmd}).

To determine whether sources lie in the foreground or within the Galactic center, \cite{Spitzer2008} obtained extinction values from various extinction maps \citep{Blum1996, Schultheis1999, Dutra2003} and applied the extinction law from \cite{Indebetouw2005}. Based on the range of extinction values within their survey field, they treated $A_K=1$ as the minimum extinction expected for foreground sources and $A_K=6.5$ as the maximum extinction consistent with Galactic center distances. Because extinction is variable, intermediate values can correspond to either intermediate or Galactic center distances. The potential for contamination and misclassifications, as discussed by \cite{An2011} and \cite{Koepferl2015}, is an important limitation of these photometric classifications. We adopt a more recent extinction law from \cite{Chen2018} and \cite{Wang2019} instead. \cite{Wang2019} extended the extinction law from \cite{Chen2018} to incorporate WISE, Gaia, 2MASS, and additional photometry datasets. While the extinction values used in \cite{Chen2018} and \cite{Wang2019} are expressed in terms of $A_{K_s}$ rather than $A_K$, \cite{Dutra2003} showed the difference is minimal, with $A_K / A_{K_s} \approx\!0.95$.

\begin{figure*}[hbt!]
\includegraphics[width=\linewidth]{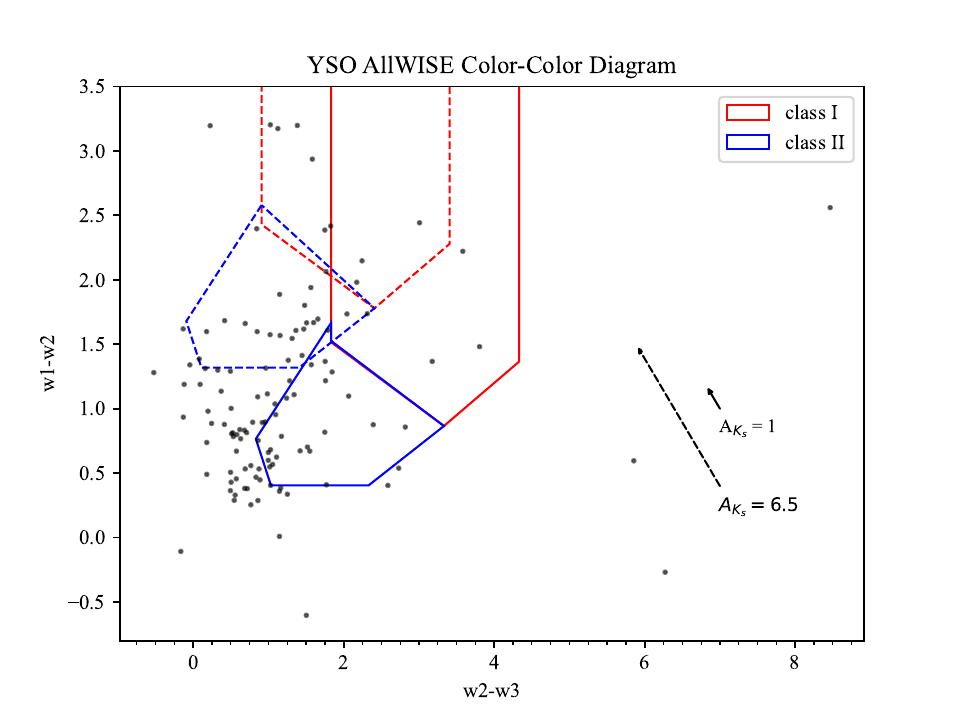}
\caption{AllWISE [3.4]–[4.6] ($w1 - w2$) vs. [4.6]–[12] ($w2-w3$) color–color diagram showing 119 SWAG H$_2$O masers matched to AllWISE sources with [3.4], [4.6] and [12] information. Class I and class II YSO regions are adopted from \cite{Koenig2014}. Arrows represent reddening vectors based on the extinction law from \cite{Chen2018} and \cite{Wang2019}. Solid boundaries indicate an extinction value of $A_{k_s} = 1$, while dotted boundaries represent $A_{k_s} = 6.5$.}
\label{fig:allwise_ccd}
\end{figure*}

Additionally, a MIR CCD was constructed using AllWISE \citep{AllWISE2013} photometry for SWAG H$_2$O masers associated with AllWISE objects. Classification followed \cite{Koenig2014}, where [3.4]$-$[4.6] ($w1 - w2$) versus [4.6]$-$[12] ($w2 - w3$) colors separate class I and class II YSOs (Figure \ref{fig:allwise_ccd}). Reddening vectors were calculated using the extinction laws of \cite{Chen2018} and \cite{Wang2019}.

These combined criteria provided a consistent framework for assigning H$_2$O masers to YSO, ES, or unknown counterpart categories.

\section{Results} \label{sec:results}
\begin{figure*}[hbt!]
\includegraphics[width=\linewidth]{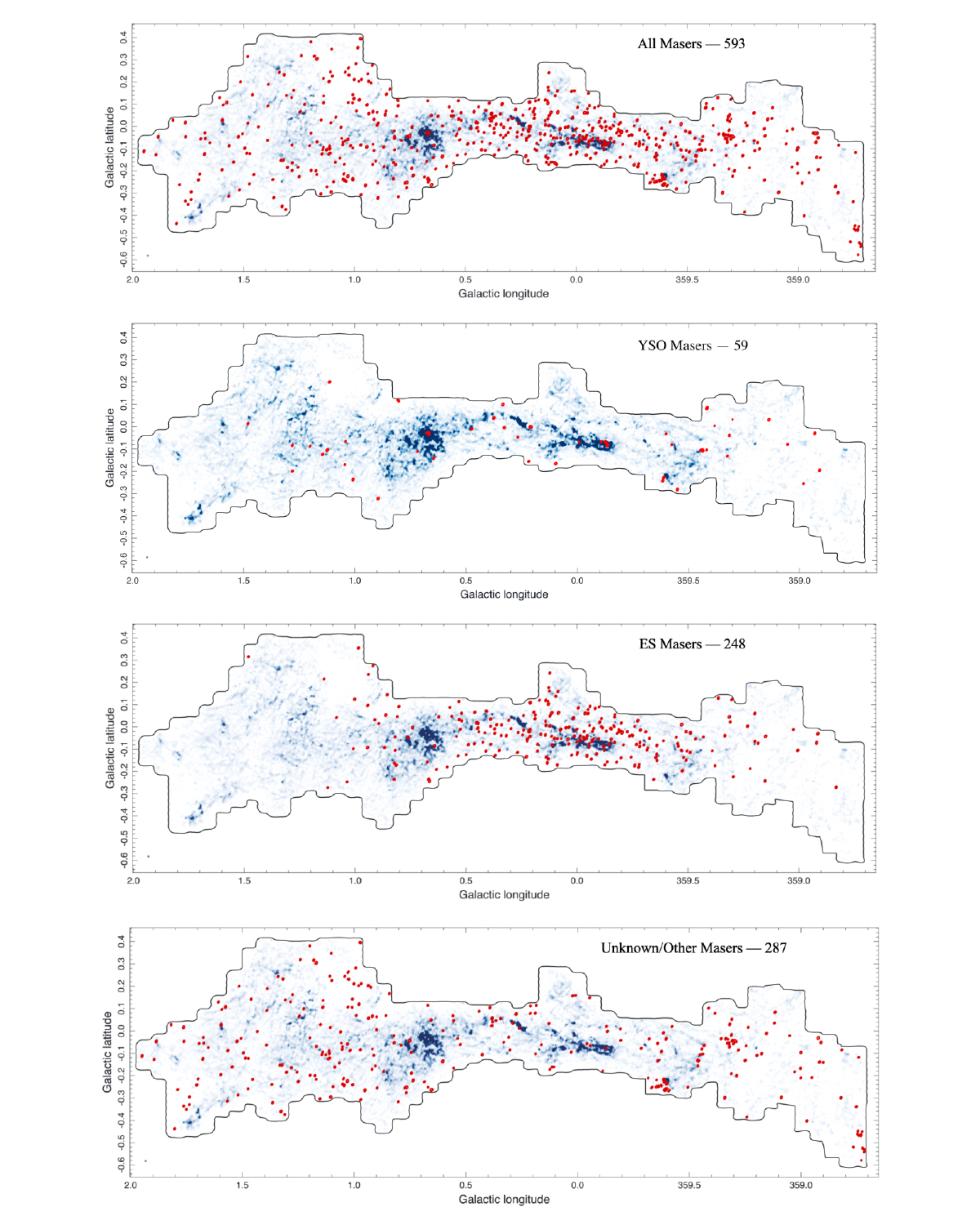}
\caption{SWAG H$_2$O masers overlaid on the NH$_3$ (3,3) integrated intensity map (Candelaria et al. in prep). From top to bottom, the panels show all 593 masers, the 59 masers associated with YSO counterparts, the 248 masers associated with ES counterparts, and the remaining 286 masers.}
\label{fig:map_colored}
\end{figure*}

Each maser was classified according to its most likely stellar counterpart and placed into one of three groups: YSO, ES, or unknown. Out of the total sample, 248 masers are associated with ESs and 59 with YSOs, while the remaining 286 sources are in the unknown group due to their counterparts being unclassified or trace other source types (see Figure \ref{fig:map_colored}). Within the unknown group, 108 have no known counterpart, and the rest correspond to IR (88), MIR (38), submillimeter (20), NH$_3$ gas (13), dense cores (7), molecular clouds (6), stars of unknown evolutionary stage (2) or variable stars (2), supernova remnants (2), X-ray (2) or radio (1) sources. Ambiguous IR (13) or MIR (7) sources were retained as general associations when color criteria or literature references did not yield clear stellar classifications. If a counterpart was not explicitly labeled as a YSO or ES in the literature, then the literature classification was kept and it was put into the unknown group (i.e. dense cores, variable stars, etc.). Table \ref{tab:source_id} lists the associated astrophysical counterparts.

Several masers are associated with well-known CMZ molecular clouds. Nine masers lie in Sgr B2, six in Sgr C, six in Sgr D, seven in the 20 km s$^{-1}$ cloud, and one each in the 50 km s$^{-1}$ cloud and the Brick. All nine Sgr B2 masers are classified as YSO masers, while two YSO masers are found in each of Sgr C, Sgr D, and the 20 km s$^{-1}$ cloud, and one in the 50 km s$^{-1}$ cloud; none are identified in the Brick. Among the non-YSO masers, several are associated with dense cores, including one each in Sgr C and Sgr D, three in the 20 km s$^{-1}$ cloud, and one within 3$''$ of the Brick-associated maser.

\begin{deluxetable*}{ccccc}
\digitalasset
\tabletypesize{\scriptsize}
\tablewidth{0pt} 
\tablecaption{Identifications of the detected SWAG H$_2$O masers. \label{tab:source_id}}
\tablehead{
\colhead{ID} & \colhead{Name} & \colhead{Type} & \colhead{Sep} & \colhead{References}\\
\colhead{} & \colhead{} & \colhead{} & \colhead{(arcsec)} & \colhead{} 
}
\startdata
1 & & U & & \\
2 & & U & & \\
3 & SSTGC 357688 & IR & 2.55 & RAS08 \\
4 & J174419.66-301526.4 & MIR & 0.82 & CWC13 \\
5 & & U & & \\
6 & SSTGC 324001 & IR & 0.32 & RAS08 \\
7 & & U & & \\
8 & & U & & \\
\enddata
\tablecomments{The full version of Table \ref{tab:source_id} in the machine-readable format will be published in the online journal. A small sample of the table is shown here. Column 1 lists the maser ID. Column 2 gives the name of the associated counterpart. Column 3 provides the counterpart type. Column 4 shows the separation between the SWAG maser and the counterpart. Column 5 lists the references, or reasoning, for the identification of the counterpart. \textbf{Key}: IR = Infrared Source, MIR = Mid-Infrared Source, U = Unknown. \textbf{References}: G74 = \cite{Green1974}, B84 = \cite{Benson1984}, C87 = \cite{Chini1987}, L92 = \cite{Lindqvist1992}, LZ92 = \cite{Liszt1992}, S94 = \cite{Slysh1994}, C95 = \cite{Caswell1995}, G95 = \cite{Gaume1995}, C96 = \cite{Caswell1996}, M97 = \cite{Mehringer1997}, S97 = \cite{Sevenster1997}, W97 = \cite{Walsh1997}, S98 = \cite{Sjouwerman1998}, S00 = \cite{Schultheis2000}, V00 = \cite{VES2000}, G01 = \cite{Glass2001}, F02 = \cite{Felli2002}, M02 = \cite{Messineo2002}, C03 = \cite{Cutri2003}, D04 = \cite{Deguchi2004variable}, M06 = \cite{Muno2006}, F08 = \cite{Francesco2008}, Q08 = \cite{Qin2008}, RAS08 = \cite{Spitzer2008}, R08 = \cite{Robitaille2008}, M09 = \cite{Matsunaga2009}, Y09 = \cite{Yusef-Zadeh2009}, C10 = \cite{Caswell2010}, A11 = \cite{An2011}, M12 = \cite{Miettinen2012}, P12 = \cite{Purcell2012}, C13 = \cite{Contreras2013}, CWC13 = \cite{AllWISE2013}, U13 = \cite{Urquhart2011}, Y13 = \cite{Yusef-Zadeh2013}, G14 = \cite{Green2014}, W14 = \cite{Walsh2014}, C16 = \cite{Cotton2016}, I16 = \cite{Immer2016}, C17 = \cite{Csengeri2017}, MD17 = \cite{Miville-Desch2017}, S17 = \cite{Samus2017}, P18 = \cite{Parsons2018}, Q18 = \cite{Qiao2018}, B19 = \cite{Braga2019}, LEA19 = \cite{Lu-Mills2019}, L19 = \cite{Lu2019}, R19 = \cite{Rickert2019}, G20 = \cite{GaiaDR3data2020}, J20 = \cite{Jonsson2020}, L20 = \cite{Lewis2020}, C21 = \cite{Cabral2021}, K21 = \cite{Kuhn2021}, I22 = \cite{Iwanek2022}, G22 = \cite{GaiaDR3variability2022}.}

\end{deluxetable*}

The brightest H$_2$O maser traces a YSO (2MASS J17432557-2939169), determined by association with a class II CH$_3$OH maser \citep{Caswell2010,Rickert2019} and classification by \cite{Kuhn2021}, exhibiting a brightness temperature of approximately 478\,K ($\sim\!98$ Jy). No clear association with a molecular cloud is identified for this source in our analysis, and its local molecular environment is therefore uncertain. Within the ES subset, the brightest maser is nearly an order of magnitude fainter in comparison, with $T_B \approx\! 52$\,K ($\sim\!11$ Jy). Velocity ranges for both groups span the entire surveyed window ($\pm 250$\,km\,s$^{-1}$). The most blueshifted YSO and ES masers have velocity centroids of $-231.6$ and $-230.6$\,km\,s$^{-1}$, while the most redshifted reach $+237.8$ and $+241.5$\,km\,s$^{-1}$, respectively. Masers without clear stellar counterparts include the most redshifted ($+247.5$\,km\,s$^{-1}$) and blueshifted ($-246.9$\,km\,s$^{-1}$) detections. The brightest maser in this group has a brightness temperature of roughly 30\,K ($\sim\!6$ Jy). Although individual H$_2$O maser features in rare protostellar or water fountain sources can reach velocities of several hundreds km\,s$^{-1}$ \citep[e.g. W49N;][]{Morris1976}, such extreme components would fall outside the surveyed window and are not expected to significantly impact the population statistics presented here.

\subsection{Spatial Maser Distribution in the CMZ} \label{sec:distr_cmz}
\begin{figure}[hbt!]
\includegraphics[width=\linewidth]{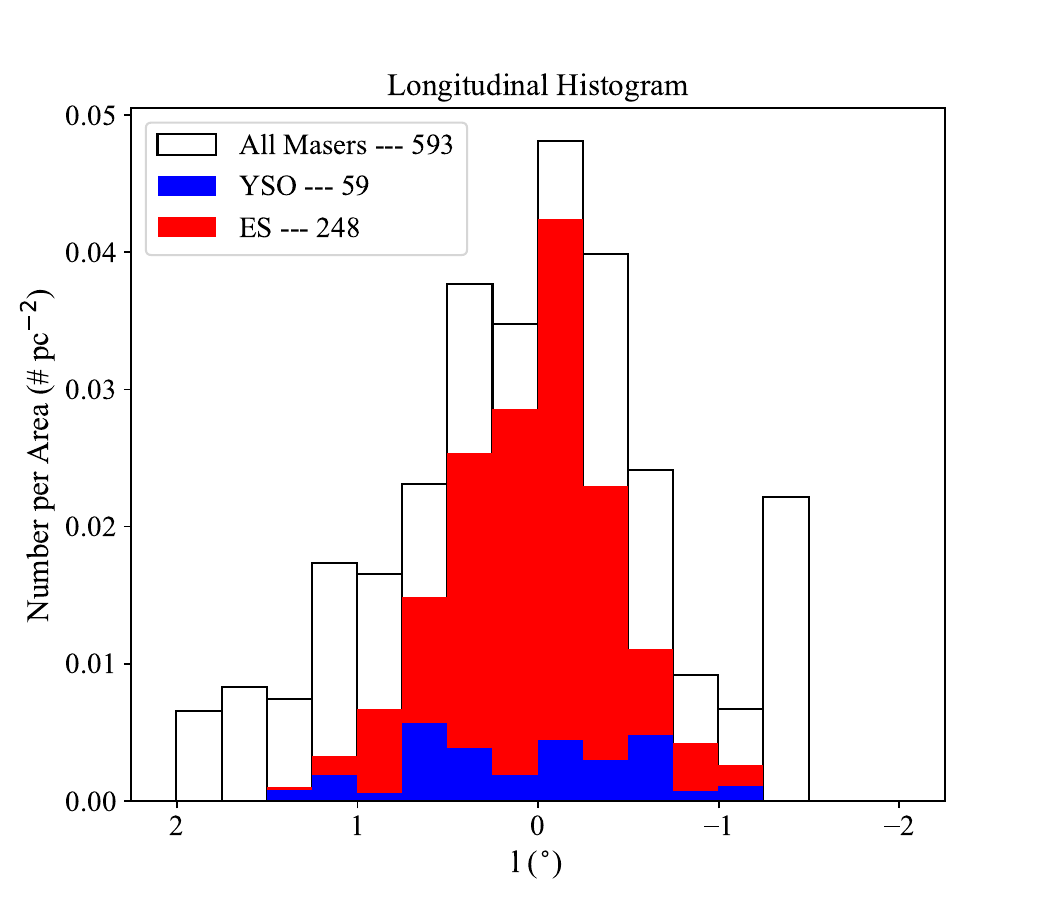}
\caption{The number of masers per area versus Galactic longitude. There are 14 bins, each with a width of $\sim \! 0.25^{\circ}$. All 593 detected SWAG masers are in white, the 59 masers with YSO counterparts are in blue, and the 248 masers with ES counterparts are in red.}
\label{fig:longitude}
\end{figure}

Molecular gas in the CMZ is known to be asymmetrically distributed, with higher concentrations at positive Galactic longitudes \citep{Bally1988}, with the origin of the Galactic coordinate system near Sgr A$^*$. Among the 593 masers, 348 are located at positive longitudes and 245 at negative longitudes. However, the SWAG survey covers a larger area at positive longitudes which naturally increases the number of detected sources and may include regions with lower maser surface density. To account for this, we compare the surface density of masers rather than the raw counts. Figure \ref{fig:longitude} shows the number surface density of H$_2$O masers across 14 longitude bins, each with a bin width of 0.25$^\circ$. The average surface densities are approximately 0.019 masers pc$^{-2}$ at positive longitudes and 0.025 masers pc$^{-2}$ at negative longitudes. A Welch two-sample t-test ($t = 0.76$, $p = 0.466$) indicates this difference is statistically insignificant, meaning no asymmetry is detected, in contrast to the previously reported asymmetry in the molecular gas.

The H$_2$O masers associated with YSOs show 32 at positive and 26 at negative longitudes, with surface densities of 0.0025 pc$^{-2}$ and 0.0028 pc$^{-2}$, respectively. The Welch two-sample t-test ($t = 0.32$, $p=0.758$) shows the difference is insignificant, meaning the distribution is not asymmetric. Similarly, ES masers have 130 located at positive and 118 at negative longitudes. Their mean surfaces densities are 0.011 pc$^{-2}$ and 0.014 pc$^{-2}$, respectively. Statistical testing ($t = 0.36$, $p = 0.726$) confirms the apparent difference is not significant.

These results align with the general uncertainty regarding whether YSOs in the CMZ show any large-scale spatial asymmetry. As summarized by \cite{Henshaw2023}, embedded YSO populations often appear to follow the asymmetric distribution of dense gas and dust traced by outflows and masers \citep{Ginsburg2018,Rickert2019,Lu2019,Lu2020,Lu2021}. However, \cite{Yusef-Zadeh2009} analyzed an infrared selected sample which suggested older, non-embedded YSOs are more concentrated at negative longitudes. Many of those non-embedded YSO candidates were selected using photometric criteria that later studies showed to suffer from contamination by main-sequence and other red stars \citep{An2011,Koepferl2015}. \cite{An2011} used spectroscopic profiles of the 15 $\mu m$ CO$_2$ ice absorption feature and the 15.4 $\mu m$ shoulder to identify 35 YSOs from a list of 107 candidates. There were 17 YSO candidates overlapping with the \cite{Yusef-Zadeh2009} YSO catalog where only 8 of these were confirmed as YSOs. Building on this, \cite{Koepferl2015} combined radiative transfer models to show that reddened main-sequence stars can reproduce the mid-infrared colors of \cite{Yusef-Zadeh2009} candidates and used the resolved sizes of 24 $\mu m$ sources to estimate that a large fraction of the YSOs are more evolved, inferring contamination.

Many of those non-embedded YSO candidates were deemed misidentified red objects by \cite{An2011} and \cite{Koepferl2015}. Three of the \cite{Yusef-Zadeh2009} candidates overlap with SWAG H$_2$O masers, where only one of those has been reclassified due to a confirmed OH/IR star based on OH maser detections \citep{Sjouwerman1998,Walsh2014}. These classification ambiguities underscore the difficulty in constraining the true YSO distribution in the CMZ.

\subsubsection{H$_2$O Maser Association with YSOs and NH$_3$ Gas}
\begin{figure}[hbt!]
\includegraphics[width=\linewidth]{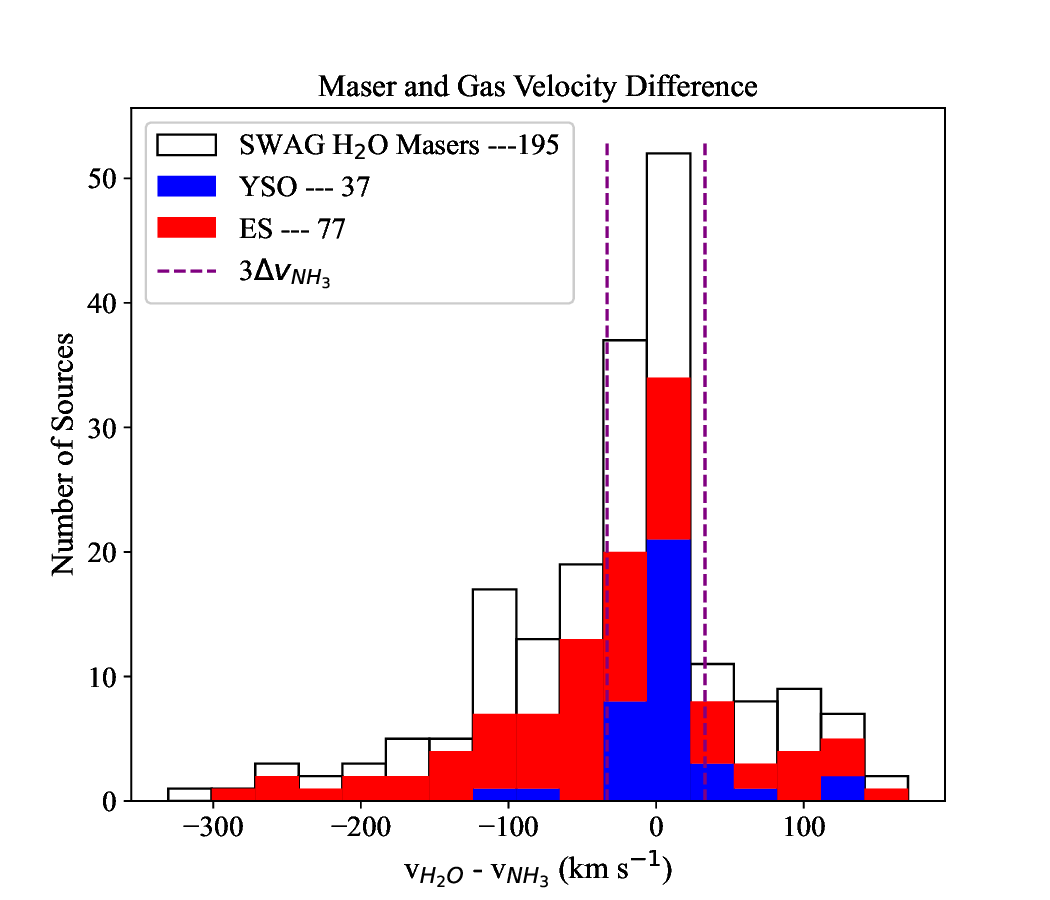}
\caption{The number of SWAG H$_2$O masers with SWAG NH$_3$ gas at the same location versus the velocity difference between H$_2$O and NH$_3$. The maser velocity used was the velocity of the brightest maser peak. The NH$_3$ velocity used was the velocity at the same location of the maser from the NH$_3$ line width map, taken from Candelaria et al (in prep). The difference for all the masers with NH$_3$ gas nearby is in white, the ES masers are in red, and the YSO masers are in blue. The purple dotted lines shows the velocity representing the positive and negative value of three times the average line width of the entire NH$_3$ line width map. All masers within the purple lines are considered to be associated with the NH$_3$ gas.}
\label{fig:ammonia_water}
\end{figure}

To test associations between H$_2$O masers and NH$_3$ gas, maser positions were compared with the SWAPS ammonia dataset. Of the 593 masers, 195 spatially overlap with NH$_3$ emission. A maser was considered kinematically associated if the velocity difference between its brightest component and the NH$_3$ centroid from SWAPS was within $3\overline{\Delta v_{NH_3}}$ ($\sim \! 33$\,km\,s$^{-1}$), where $\overline{\Delta v_{NH_3}}$ is the average FWHM of the SWAPS line width map. A total of 93 masers meet this criterion, 31 of which have YSO counterparts (Figure \ref{fig:ammonia_water}). Thus, roughly half of all YSO masers in SWAG are embedded in molecular gas traced by NH$_3$. Because Sgr B2 is the most active star-forming complex in the CMZ, the masking applied to the H$_2$O maser cube produces localized incompleteness, which reduces the detected number of embedded YSO masers there; the true embedded fraction is therefore likely higher than reported \citep{Budaiev2025}.

The remaining 28 YSO masers lack ammonia emission and likely correspond to more evolved, non-embedded YSOs. Their distribution is symmetric across longitudes (13 negative, 15 positive), each with a surface density of approximately 0.001 pc$^{-2}$, contrary to earlier claims that non-embedded YSOs are concentrated at negative longitudes \citep{Yusef-Zadeh2009}. The non-embedded YSOs therefore show no evidence for an asymmetric distribution across the CMZ.

These results assume that the detected masers are located within the CMZ. However, some sources lie lie in the foreground or background along the line of sight, introducing contamination into the measured spatial distributions and affecting the inferred symmetry.

\subsubsection{NH$_3$ Emission toward Evolved Stars}
Although NH$_3$ emission is typically associated with star-forming regions, it can also be detected in the extended circumstellar envelopes of evolved stars \citep{Betz1979,McLaren1980,Menten1995,Wong2018}. Of the 93 H$_2$O masers spatially and kinematically associated with NH$_3$ gas, 26 have ES counterparts ($\sim\!10\%$ of all ES masers). However, such detections are unlikely to originate directly from their envelopes. Taking into account the location of NH$_3$ observed around IK Tau and IRC +10420 \citep{Menten1995,Wong2018} with the approximate size of these stars \citep{SHofner2018}, reveals the emission would be comparable to the noise of SWAG. Therefore, ES NH$_3$ emission is likely due to line-of-sight overlap with molecular gas in the CMZ rather than intrinsic circumstellar emission.

\subsection{SWAG Spectral Components}
\begin{figure}[hbt!]
\includegraphics[width=\linewidth]{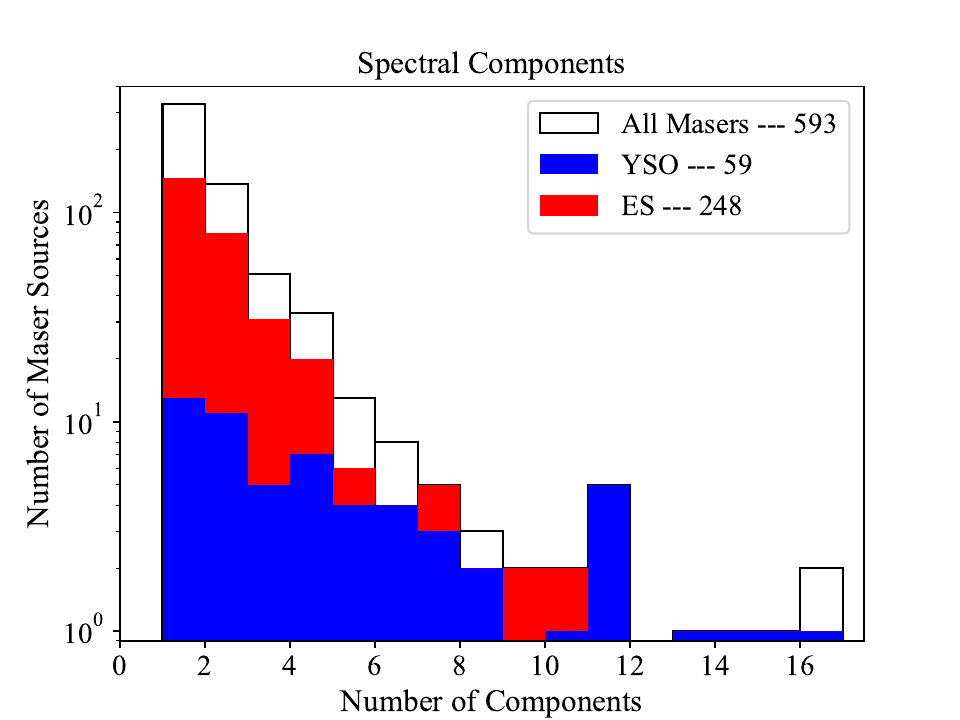}
\caption{Histogram that shows the number of spectral components for SWAG H$_2$O masers. The masers with YSO counterparts are in blue, the evolved star counterparts are in red, and remaining masers are in white.}
\label{fig:spec_comp}
\end{figure}

The spectral characteristics of SWAG H$_2$O masers offer additional insight to the physical environments in which they originate. Figure \ref{fig:spec_comp} shows the number of components per maser, showing a decline in maser counts with increasing spectral complexity. Of the total sample, 329 exhibit a single spectral component, 137 show two, and 127 display three or more. Only two masers contain as many as 16 components; one is associated with the Sgr B2 region (Source 399) and the other (Source 532) has a MIR counterpart with no clear stellar association.

When separated into the YSO and ES subsets, the distributions show distinct patterns. Among ES masers, 133 display a single component, 69 have double-peaked profiles, and 46 show more than two. The masers associated with YSOs have 13 with one component, 11 with two, and 35 exhibiting more than two. YSO masers exhibit a higher fraction of complex spectral profiles, consistent with the more dynamic environments expected in active star-forming regions.

\begin{figure}[hbt!]
\includegraphics[width=\linewidth]{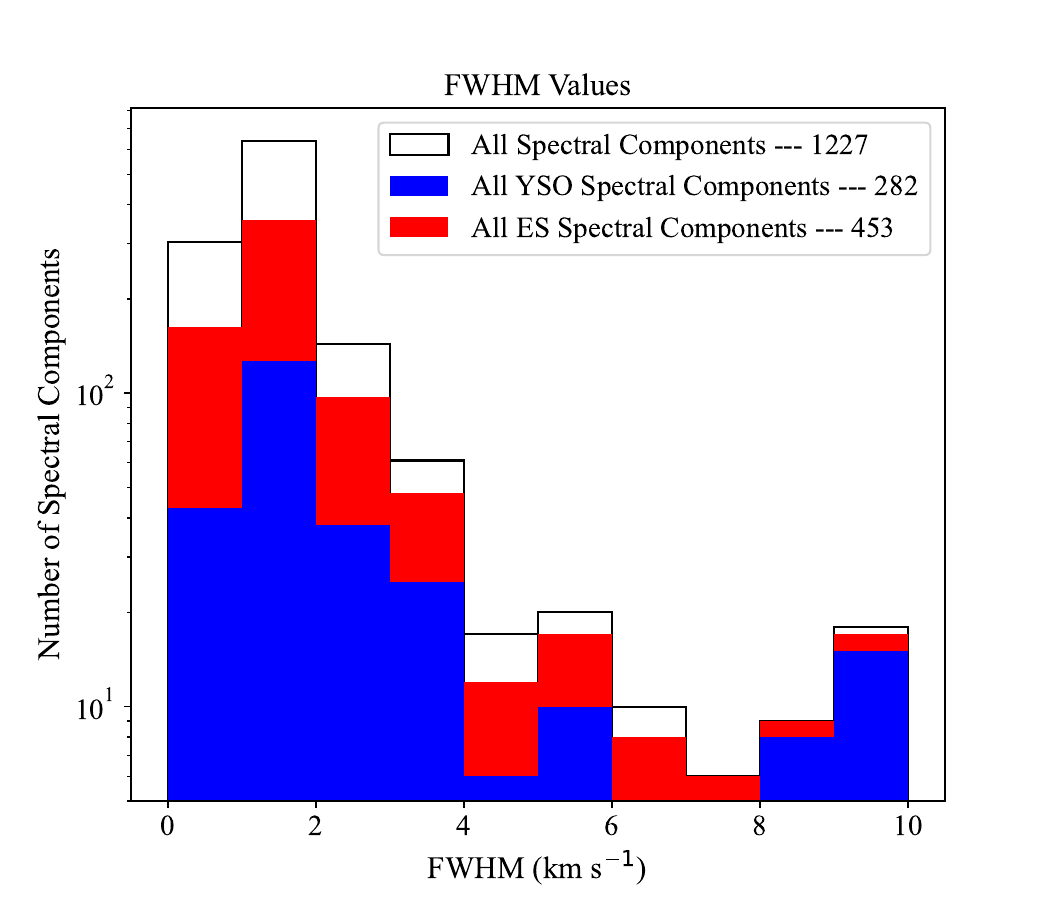}
\caption{All the FHWM values for each maser spectral component. All masers are shown in white, YSO counterparts are in blue, and ES counterparts are in red.}
\label{fig:water_fwhm}
\end{figure}

Figure \ref{fig:water_fwhm} presents the FWHM distribution of all maser spectral components using 1\,km\,s$^{-1}$
bin widths. The YSO masers account for 23\% of the components, the ES counterparts attribute to 37\% components, and the rest are sources with no clear stellar association. Overall, 52\% of all maser components fall between 1--2\,km\,s$^{-1}$, with fewer broader features above 2\,km\,s$^{-1}$ (23\%) or narrower lines below 1\,km\,s$^{-1}$ (25\%). For YSO masers, 15.5\% components have FWHM $< 1$\,km\,s$^{-1}$, 44.2\% lie between 1--2\,km\,s$^{-1}$, and 40.3\% exceed 2\,km\,s$^{-1}$. In contrast, the ES population shows 26.5\% of components in the narrowest bin, 51\% between 1--2\,km\,s$^{-1}$, and 22.5\% above 2\,km\,s$^{-1}$.

The upper limit of 10\,km\,s$^{-1}$ set during Gaussian fitting (Section \ref{sec:extraction}) restricts the measurable line width, meaning some of the broadest components may be intrinsically wider. Broad maser lines can result from thermal or turbulent motions in the masing gas \citep{Vlemmings2005}, but more commonly from blending of several narrow unresolved features within a single beam \citep{Goldreich_linewidth1974}. Higher-resolution H$_2$O maser observations, such as those presented by \cite{Lu2019} and \cite{Budaiev2025}, could be smoothed to the SWAG beam and compared with the SWAG spectra to investigate the extent to which spatially distinct maser features contribute to the observed spectral complexity and broad line widths. Such an analysis is beyond the scope of the present work and is left for future study.

Within the 9--10\,km\,s$^{-1}$ line width range, 15 spectral components correspond to nine YSO maser sources, all of which exhibit highly complex spectra containing 8--16 components each. Only one of these sources lies outside the Sgr B2 complex; it is the H$_2$O maser with the brightest spectral peak and is associated with the high-mass YSO 2MASS J17432557$-$2939169. Two ES masers also fall within this bin, both showing 9--10 components. Additionally, one maser with an unknown stellar counterpart is in this bin, though it displays only five components due to sidelobe masking, which likely underrepresents its true spectral complexity. Broad lines therefore tend to occur in spectra exhibiting many components, suggesting a correlation between spectral complexity and line widths.

\subsection{The Maser Luminosity Function}
\begin{figure}[hbt!]
\includegraphics[width=\linewidth]{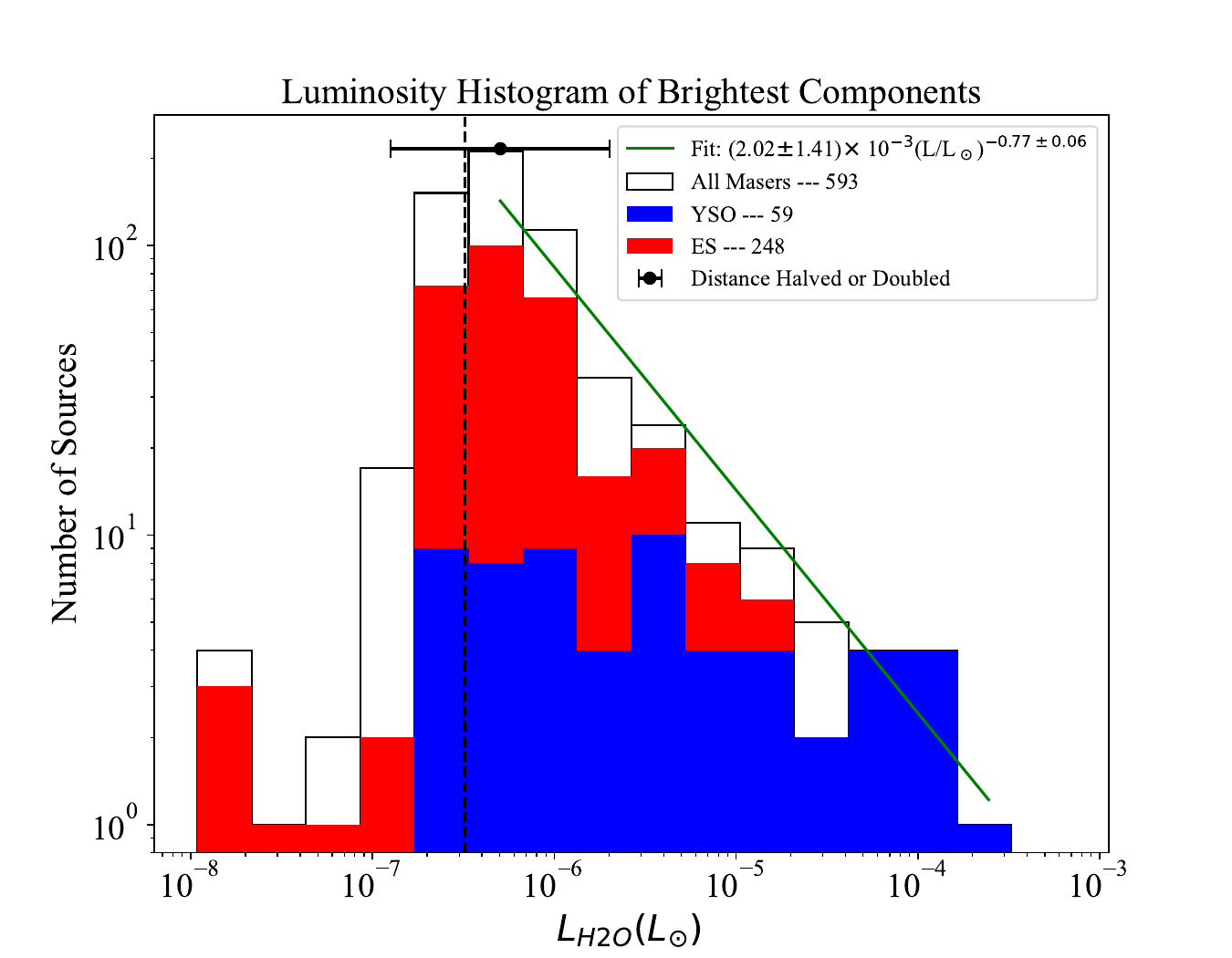}
\caption{Luminosity distribution of the brightest maser component in each SWAG maser spectrum assuming the masers are located at a Galactic center distance of 8.2 kpc, except for a few ES sources with a Gaia parallax. All masers are seen in white, while the masers associated with ES and YSO counterparts are in red and blue, respectively. The black dotted line represents the completeness limit. A power law for the overall distribution is seen for the bins above the completeness limit in the range of $\sim\!5\times10^{-7}$ to $\sim\!2.5\times10^{-4}$ L$_{\odot}$.}
\label{fig:max_lum_histo}
\end{figure}

A luminosity histogram was then constructed using only the brightest component per SWAG maser source, which can be used to analyze the Galactic H$_2$O masers luminosity function \citep{Palagi1993}. The histogram presents 16 equally spaced logarithmic bins (Figure \ref{fig:max_lum_histo}). Distances of 8.2 kpc were assumed for sources in the Galactic center \citep{GravityCollab2019}, except for six masers with ES counterparts whose Gaia parallaxes clearly identified them as foreground objects, with parallax uncertainties under 50\%. Because strong extinction in the CMZ causes unreliable Gaia distances, parallax information was only used when being clearly consistent with a foreground ES. Parallax measurements for YSO counterparts were not used, as extinction from the surrounding gas prevents Gaia from obtaining accurate distances.

\begin{figure*}[hbt!]
\includegraphics[width=\linewidth]{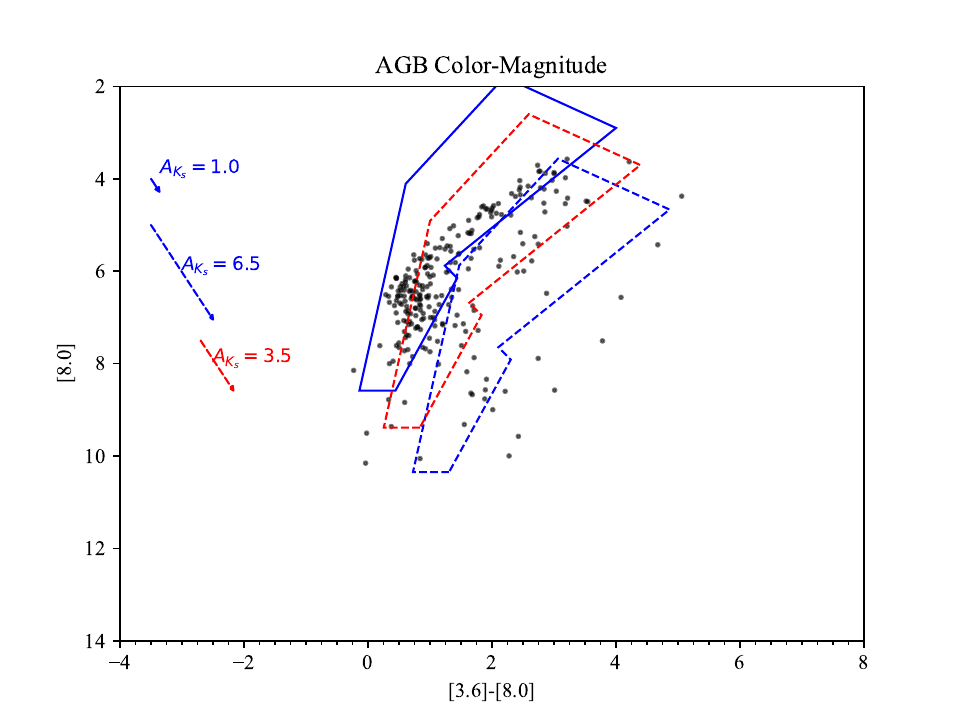}
\caption{[8.0] vs. [3.6]$-$[8.0] color-magnitude diagram showing \textit{Spitzer} counterparts of SWAG H$_2$O masers. Regions shown are locations of AGB stars, adopted from \cite{Blum2006}. Arrows indicate reddening vectors based on the extinction law from \cite{Chen2018} and \cite{Wang2019}. The solid blue region corresponds to an extinction value of $A_{k_s}=1$, where the dotted blue region shows $A_{k_s}=6.5$. The red region indicates $A_{k_s}=3.5$ and emphasizes the uncertainty in distinguishing foreground and Galactic center sources.}
\label{fig:color-mag-agb-3.5}
\end{figure*}

Foreground sources appearing in the CMD or CCDs but lacking parallax information were assumed to lie at the Galactic center distance of 8.2 kpc \citep{GravityCollab2019}. This decision accounts for the uncertain and spatially variable extinction in the CMZ and for small differences from using different extinction laws in the literature. For example, an extinction value of $A_{K_s} = 3.5$ mag may correspond to Galactic center conditions rather than a true foreground source \citep{Dutra2003}. Figure \ref{fig:color-mag-agb-3.5} illustrates this ambiguity by comparing AGB star regions at $A_{k_s} = 1$, 3.5, and 6.5 mag. The overlap between these contours highlights that sources appearing foreground under one assumption can appear in the Galactic center under a differing, but also logical, assumption.

If some masers were at a distance that significantly differs from the Galactic center distance, their inferred luminosities would be systematically biased. Because maser luminosity scales with the square of distance, a source located at half the Galactic center distance ($\sim \! 4$ kpc) would have its luminosity overestimated by a factor of four, while at twice the distance ($\sim \! 16$\,kpc) the source would have its luminosity underestimated by the same factor. A representative error bar for this is shown. We therefore caution that distance uncertainties provide additional systemic uncertainty on the luminosity function.

A decline is observed at the faint end of the luminosity function (Figure \ref{fig:max_lum_histo}), but this decline is a result of the completeness of the survey. The dotted black line marks the estimated sensitivity limit, derived by combining five times the mean rms with the mean maser FWHM to obtain a minimum detectable luminosity of $3.2\times10^{-7}$ L$_\odot$. Using minimum or maximum rms values instead gives limits of $1.7 \times 10^{-7}$ and $7.3 \times 10^{-7}$ L$_\odot$, respectively. The varying rms introduces uncertainty, so the mean value was adopted as a representative value. The sharp decrease below this level primarily reflects sensitivity effects rather than a physical cutoff.

\begin{figure}[hbt!]
\includegraphics[width=\linewidth]{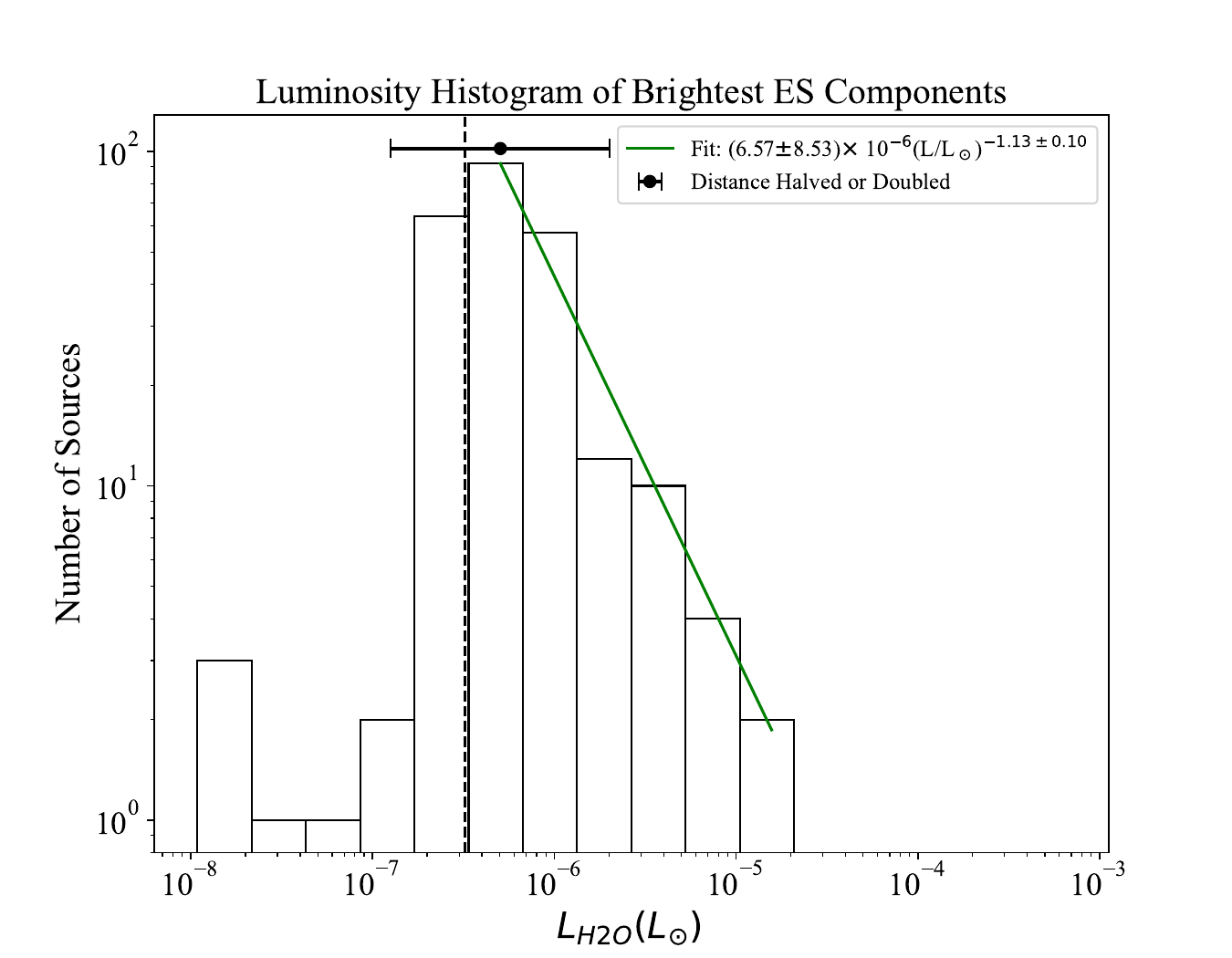}
\caption{Luminosity distribution of the brightest maser component in each SWAG maser associated with an ES counterpart, assuming the masers are located at a Galactic center distance of 8.2 kpc, except for a few ES sources with a Gaia parallax. The black dotted line represents the completeness limit. A power law for the overall distribution is seen for the bins above the completeness limit.}
\label{fig:max_es_lum_histo}
\end{figure}

\begin{figure}[hbt!]
\includegraphics[width=\linewidth]{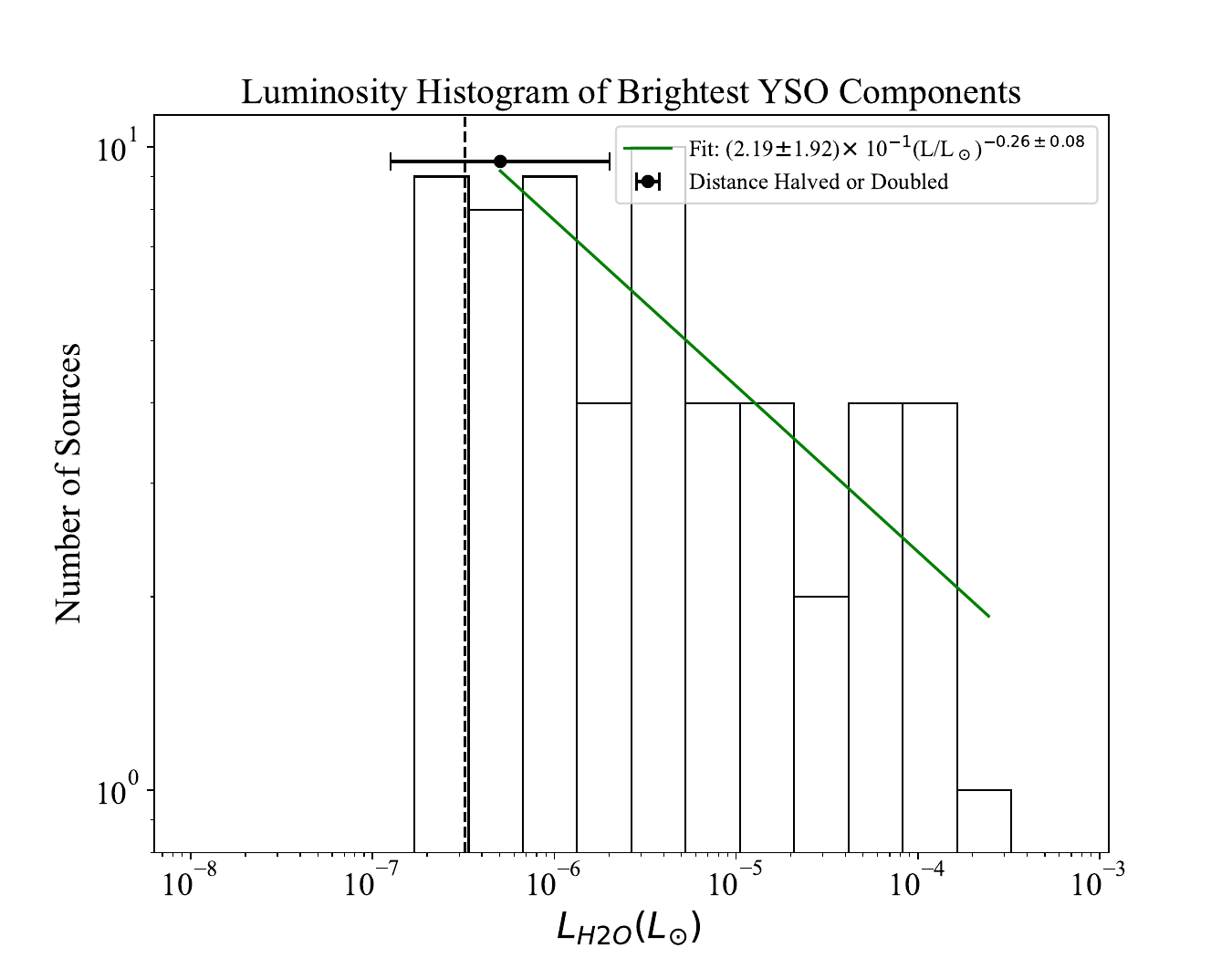}
\caption{Luminosity distribution of the brightest maser component in each SWAG maser associated with a YSO counterpart, assuming the masers are located at a Galactic center distance of 8.2 kpc. The black dotted line represents the completeness limit. A power law for the overall distribution is seen for the bins above the completeness limit.}
\label{fig:max_yso_lum_histo}
\end{figure}

\begin{figure}[hbt!]
\includegraphics[width=\linewidth]{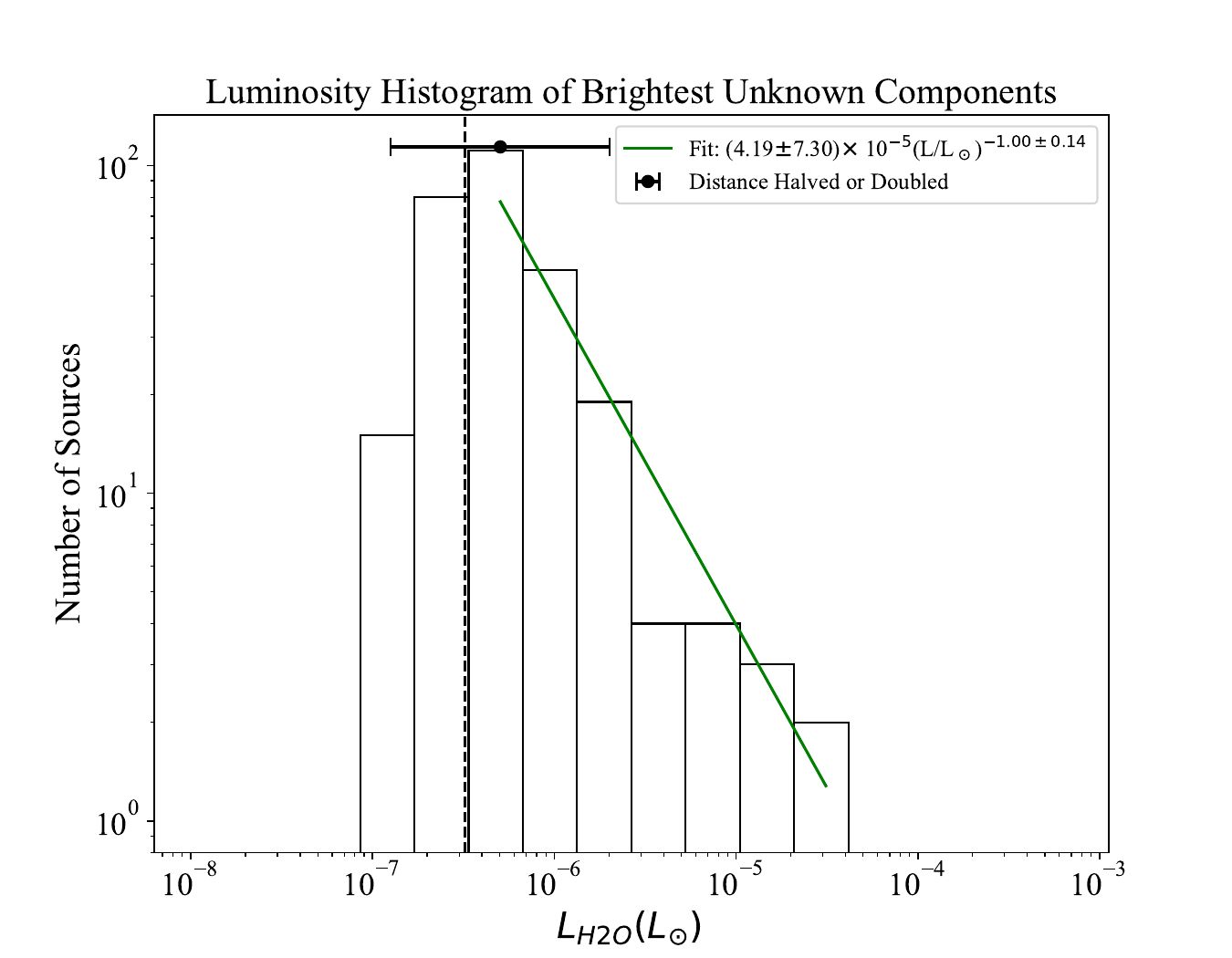}
\caption{Luminosity distribution of the brightest maser component in each SWAG maser associated with a counterpart of unknown stellar type, assuming the masers are located at a Galactic center distance of 8.2 kpc. The black dotted line represents the completeness limit. A power law for the overall distribution is seen for the bins above the completeness limit.}
\label{fig:max_un_lum_histo}
\end{figure}

The overall SWAG luminosity distribution declines above $\sim \! 5\times10^{-7}$ L$_\odot$ and follows a power law with a slope of $-0.77\pm0.06$ ($p \approx \!1.3\times10^{-6}$). The ES maser subset (Figure \ref{fig:max_es_lum_histo}) exhibits a steeper slope of $-1.13\pm0.10$ ($p\approx \!3.6\times10^{-4}$), while the YSO subset (Figure \ref{fig:max_yso_lum_histo}) shows a relatively flat slope of $-0.26\pm0.08$ ($p\approx \! 0.01$, indicating a weaker statistical significance). Masers with unknown stellar counterparts (Figure \ref{fig:max_un_lum_histo}) follow a power law with a slope closely matching the ES distribution ($-1.0\pm0.14$, $p\approx \! 8.4\times10^{-4}$). This similarity implies that most of the unclassified masers likely trace ESs. Among 307 identified stellar counterparts, about 81\% (248) are ES associated masers. Extrapolating this ratio to the unknown stellar counterparts suggests that about 232 of the 286 are ES masers, with the remainder (54) potentially tracing YSOs.

The SWAG luminosity function reveals a decline in the number of masers with increasing luminosity, consistent with the Galactic study of \cite{Palagi1993}. That work is based on a compilation of previously known Galactic masers, dominated by sources in the Galactic disk rather than the CMZ. Their ES H$_2$O maser luminosity distribution follows a slope of $-1.2$ and begins to decline above 10$^{-7}$ L$_\odot$, in close agreement with SWAG. Their masers associated with star-forming regions exhibit a shallower slope of $-0.48$, while the observed distribution decreases above 10$^{-5}$ L$_\odot$. The flatter YSO slope observed in the CMZ by SWAG may arise from differences in detection sensitivity or from the extreme conditions in the CMZ, which may influence maser excitation.

\subsection{Star Formation Rate Inferred from H$_2$O Masers}
H$_2$O masers are valuable indicators of active star formation, as they trace early stages of accretion and outflow activity in YSOs \citep{Rodriguez1980,Elitzur1992,Torrelles1997}. Since H$_2$O masers trace both low- and high-mass YSOs, they can be used to estimate a star formation rate (SFR). By estimating the number of YSOs associated with H$_2$O maser emission and accounting for maser lifetime, a SFR can be derived. To relate H$_2$O masers to the total stellar populations, an initial mass function (IMF) is assumed. An IMF describes the distribution of stellar masses at the time of formation \citep{Kroupa2021}.

This analysis uses the Kroupa and Jerabkova IMF \citep{Kroupa2021}, which is defined as:
\begin{equation}
    \xi(M) = 
    \begin{cases}
        \frac{k}{M_{\odot}}(\frac{M}{0.07M_{\odot}})^{-1.3\pm0.3}, \\
        \frac{k}{M_{\odot}}(\frac{0.5}{0.07})^{-1.3\pm0.3}(\frac{M}{0.5M_{\odot}})^{-2.3\pm0.36},
    \end{cases}
    \label{eq:imf}
\end{equation}
where the first and second expressions apply for $0.07M_{\odot} < M \leq 0.5 M_{\odot}$ and $0.5 M_{\odot} < M \leq 150 M_{\odot}$, respectively, and where $k$ is a normalization constant set by the total number of stars, $N_{\star_{\text{tot}}}$. The Kroupa and Jerabkova IMF shows a non-uniform stellar mass distribution where the slope is shallower at lower masses and steeper for higher-mass stars. Stars with mass lower than 0.07 M$_\odot$ describe brown dwarfs. This mass range has been excluded because brown dwarfs contribute very little to the total stellar mass calculation \citep{Kroupa2021} and H$_2$O masers are not detected toward these objects \citep{Gomez2017}. From this, the number of stars can be written as,
\begin{equation}
\begin{split}
    &N_{\star_{total}}  = \frac{k}{M_\odot} \bigl(\int_{0.07M_{\odot}}^{0.5 M_{\odot}} (\frac{M}{A})^{-1.3\pm0.3}dM\\ &+ B^{-1.3\pm0.3}\int_{0.5 M_{\odot}}^{150M_{\odot}}(\frac{M}{C})^{-2.3\pm0.36} dM \bigr),
    \label{eq:num}
\end{split}
\end{equation}
where $A = \frac{1}{0.07\,M_\odot}$, $B=\frac{0.05}{0.07}$, and $C = \frac{1}{0.05\,M_\odot}$.

After evaluating the integrals in Equation \ref{eq:num}, the result is
\begin{equation}
    N_{\star_{total}} \approx (0.134 \pm 0.046) ~k.
    \label{eq:num_result}
\end{equation}

\subsubsection{Using Literature Detection Rates}
When observing high-mass YSOs, H$_2$O maser emission is not always detected. For example, \cite{Titmarsh2016} searched for H$_2$O maser emission towards class II CH$_3$OH masers detected in the Methanol Multibeam (MMB) survey and found a detection rate of 50\%. Similarly, \cite{Szymczak2005} targeted high-mass protostellar objects, which exhibited class II CH$_3$OH emission, in search of H$_2$O maser emission. The search resulted in a detection rate of 52\%. \cite{Cyganowski2013} conducted a search towards GLIMPSE extended green objects, which are thought to be associated with high-mass YSOs, and found H$_2$O maser emission towards 68\% of them. The average detection rate for H$_2$O masers towards high-mass YSOs from these studies is 57\%, assuming each rate is equally weighted. Assuming this rate is consistent for conditions in the Galactic center, it can be applied to the 11 SWAG sources with high-mass YSO counterparts to estimate the total number of high-mass YSOs that may be present.

In contrast to high-mass YSOs ($M \gtrsim 5$\,M$_\odot$), low-mass YSOs exhibit a much lower H$_2$O maser detection rate. \cite{Furuya2001} studied a sample of 30 class 0, 33 class I, and 9 class II YSOs selected based on four conditions: (1) a well-defined $T_{bol}$, (2) luminosity $L < 100$ L$_{\odot}$, (3) evidence of CO outflows and/or radio jets reported in the literature, and (4) H$_2$O maser observations conducted more than twice with at least a two week interval between observations. From this, \cite{Furuya2001} reported detection rates of approximately 40\% for class 0, 4\% for class I, and 0\% for class II YSOs. If the relative fractions of class 0, I, and II sources in the Galactic center are comparable to those in their sample, the overall detection fraction can be estimated using a weighted average over all source classes. Using the class populations in their sample (30 class 0, 33 class I, and 9 class II YSOs), this yields a sample-averaged detection rate of $\sim \! 18.5\%$ for low-mass YSOs.

With these detection rates, a relationship between the number of masers and number of stars, separated by high- and low-mass, needs to be determined. It is important to note that we assume that the scaled number of YSOs from the detection rates provide the number of YSOs at the evolutionary stage to produce H$_2$O masers. We assume the detection rate accounts for masers that are not detected due to variability and sensitivity complications. We will discuss how this assumption affects our results in Section \ref{sec:sfr_discussion}. The identification analysis resulted in 59 SWAG H$_2$O masers with directly identified YSO counterparts. Of these 59, there are 14 of them that have class II CH$_3$OH maser counterparts, which are known to trace high-mass YSOs \citep{Ellingsen2005}. Therefore, these 14 masers are assumed to have high-mass YSO counterparts. The other 45 masers are assumed to have low-mass YSO counterparts.

Accounting for the detection rates of H$_2$O masers towards high- and low-mass YSOs, Equation \ref{eq:num_result} becomes:
\begin{equation}
\begin{split}
    N_\star &= \frac{1}{f_{HM}} N_{HM_{H_2O}} + \frac{1}{f_{LM}} N_{LM_{H_2O}} \\ &\approx (0.134 \pm 0.046)k,
    \label{eq:num_factors}
\end{split}
\end{equation}
where $f_{HM} = 0.57$ is the H$_2$O maser detection rate for high-mass YSOs (derived by averaging detection rates reported by \cite{Titmarsh2016}, \cite{Cyganowski2013}, and \cite{Szymczak2005}), and $f_{LM} = 0.185$ is the corresponding detection rate for low-mass YSOs (derived from the class-weighted detection rates reported by \cite{Furuya2001}). The total stellar mass can be calculated by integrating the IMF multiplied by the mass:
\begin{equation}
\begin{split}
    &M_{tot}  = \frac{k}{M_\odot}\bigl(A^{-1.3\pm0.3}\int_{0.07M_{\odot}}^{0.5 M_{\odot}} M^{-(0.3\pm0.3)} dM \\  &+ B^{-1.3\pm0.3}C^{-2.3\pm0.36} \int_{0.5 M_{\odot}}^{150M_{\odot}}M^{-(1.3\pm0.36)} dM \bigr),
    \label{eq:stellar_mass}
\end{split}
\end{equation}
where $A = \frac{1}{0.07\,M_\odot}$, $B=\frac{0.05}{0.07}$, and $C = \frac{1}{0.05\,M_\odot}$.

By dividing M$_{tot}$ by a characteristic timescale, a SFR estimate can be obtained. According to \cite{Billington2020}, the statistical lifetime for H$_2$O masers from high-mass YSOs is around $16,000\pm1,600$ yr. \cite{Breen2010time} estimated the statistical lifetime to be around $30,000 \pm 10,500$ yr, where the lifetime and uncertainty was extrapolated from \cite{van_der_Walt2005}. Although the 16,000–-30,000 yr timescale is derived from high-mass YSO populations \citep{Breen2010time, Billington2020}, this range is adopted as an estimate for all H$_2$O masers with YSO counterparts. \cite{Claussen1996} found that H$_2$O maser emission toward low-mass YSOs occurs during approximately one-third of the embedded protostellar phase, which typically lasts around 10$^4$--10$^5$ years for class 0 and class I objects \citep{Wilking1989,Greene1994,Vorobyov2010}. Similarly, \cite{Furuya2001} observed significantly higher maser detection rates in class 0 sources compared to those of class I, indicating that maser emission mostly occurs early in the embedded phase and is short-lived. This is roughly consistent with the 16,000--30,000 yr timescale. Here we will use this time range for the purpose of estimating the star formation rate in the CMZ.

The choice of timescale introduces an additional uncertainty into the SFR estimate. The $16,000$--$30,000$ yr timescale adopted here represents the statistical lifetime of detectable H$_2$O maser emission, rather than the lifetime of the associated YSO or the time elapsed since the onset of star formation. We adopt this timescale under the assumption that the H$_2$O maser detection rates represent the fraction of YSOs that are currently in an evolutionary phase capable of producing H$_2$O maser emission. Under this interpretation, the number of YSOs inferred from the detection rates represents the population currently associated with the maser-producing phase.

If instead the detection rates represent the fraction of the overall YSO population that produces H$_2$O masers at some point during its evolution, then a longer YSO evolutionary timescale would be appropriate. In this case, using the H$_2$O maser lifetime would overestimate the SFR because the same inferred stellar population would be divided by a shorter timescale. For example, adopting a YSO lifetime comparable to that used by \cite{Yusef-Zadeh2009} (0.1 Myr) would result in a substantially lower SFR. Thus, the SFR derived below should be interpreted as conditional on the assumption that the detection rates primarily trace YSOs in the H$_2$O maser-producing phase.

From this timescale, the calculated SFR range is about $0.005 \pm 0.005$ M$_\odot$ yr$^{-1}$ to $0.009 \pm 0.008$ M$_{\odot}$ yr$^{-1}$, where the spread in values reflects the spread in lifetime estimates. This estimate is lower by a factor of roughly 8--14 compared to the average SFR in the CMZ, derived from several different methods including source counting and integrated light measurements, 0.07$^{+0.08}_{-0.02}$ M$_{\odot}$ yr$^{-1}$ \citep{Henshaw2023}; the large uncertainty in the average CMZ value form the literature arises from different definitions of the CMZ area, but it roughly corresponds to $\abs{l} < 1.5^\circ$, $\abs{b} < 0.5^\circ$ \citep{Henshaw2023}.

\subsubsection{Using Estimated Detection Rate from SWAG H$_2$O Masers}
Within the region overlapping the \cite{Yusef-Zadeh2009} infrared YSO catalog, SWAG detects 51 H$_2$O masers associated with YSO counterparts. Assuming this is the true number of YSOs in this region, at the evolutionary stage to produce H$_2$O masers, this yields a detection rate of 14.2\%. Applying this detection fraction to the entire SWAG field, which contains 59 masers identified as having YSO counterparts, results in a SFR range between $0.008 \pm 0.007$ to $0.014 \pm 0.012$ M$_\odot$ yr$^{-1}$. Compared to the average SFR in the CMZ of 0.07$^{+0.08}_{-0.02}$, this result is around six to nine times smaller.

\subsubsection{Star Formation Rate from the 23 GHz Continuum}
Star formation can also be estimated from SWAG's 23 GHz continuum emission \citep{Condon1992,Turner1994}. While \cite{Condon1992} suggests a global synchrotron-to-free-free ratio of $\sim \! 2$ at this frequency, this average over entire galaxies may not accurately reflect conditions in specific star-forming environments like the CMZ. Observations of extragalactic star-forming regions indicate a much smaller fraction. \cite{Linden2020} found a median thermal fraction of $\sim \! 92$-93\%, and \cite{Murphy2011} demonstrated NGC 6946 is dominated by free-free emission in star-forming regions, both at 33 GHz. These results justify the use of thermal-based SFR calculations at frequencies near 23 GHz.

To estimate the SFR of the entire CMZ, the 23 GHz SWAG continuum map was converted into a SFR map under the assumption that all emission is thermal, using Equation 23 of \cite{Condon1992}:
\begin{equation}
    SFR_{HM} \sim \frac{L_T} {5.5\times10^{20} \nu^{-0.1}},
    \label{eq:condon_thermal_sfr}
\end{equation}
where $SFR_{HM}$ is the SFR of stars more massive than 5 M$_\odot$, $L_T$ is the thermal luminosity in W Hz$^{-1}$, and $\nu$ is the observed frequency in GHz. Accounting for the full stellar mass range of 0.07--150 M$_\odot$, a scaling factor of $Q=3.6$ was applied based on Equation 16 of \cite{Haarsma2000}:
\begin{equation}
    Q = \frac{\int_{0.07 M_\odot}^{150 M_\odot}M \xi(M)dM}{\int_{{5 M_\odot}}^{150 M_\odot} M \xi(M)dM},
    \label{eq:haarsma_q}
\end{equation}
assuming the Kroupa and Jerabkvova IMF \citep{Kroupa2021}. The map is in terms of SFR per synthesized beam. Thus, multiplying the mean by the number of independent beam elements across the observed SWAG field yields the SFR of the entire CMZ. This results in a SFR of 0.018 M$_{\odot}$ yr$^{-1}$, a factor of four lower than the average literature value for the CMZ. For comparison, \cite{Longmore2013} estimated a SFR of $\sim\!0.012$--$0.018~$M$_{\odot}$ yr$^{-1}$ for the CMZ using free-free emission and the free-free-to-SFR conversion of \cite{Murray2010}. Our thermal-only estimate is therefore consistent with the free-free-based estimate of \cite{Longmore2013}.

Because Equation \ref{eq:condon_thermal_sfr} assumes that all 23 GHz emission is thermal, it is useful to consider the case in which both free-free and synchrotron emission contribute to the SFR. In that scenario, Equation 15 from \cite{Haarsma2000} can be used instead:
\begin{equation}
SFR_{HM} \sim \frac{L_T + L_{NT}} {5.3\times10^{21} \nu^{-0.8} + 5.5\times10^{20} \nu^{-0.1}},
\label{eq:condon_total_sfr}
\end{equation}
which is the sum of the thermal and non-thermal luminosities and assumes a synchrotron spectral index of 0.8 \citep{Condon1992,Haarsma2000}. Because synchrotron radiation produces more radio power per unit star formation than free-free emission, this relation yields a smaller SFR than the thermal-only estimate for the same observed luminosity. Applying this to the SWAG 23 GHz continuum yields a total SFR of $\sim \! 0.0089$ M$_\odot$ yr$^{-1}$, about a factor of two lower than the thermal-only estimate. As mentioned above, star formation at this frequency is expected to be dominated by free-free emission. Thus, the purely thermal calculation is likely more appropriate.

These results illustrate the challenges of estimating the SFR in the CMZ from individual tracers. Maser-based estimates are sensitive to assumptions about detection efficiency, source classification, and maser lifetimes, while continuum-derived SFRs may miss extended emission. Rather than providing a single definitive value, combining these independent estimates highlights the potential and limitations of different methods for tracing star formation in the CMZ.

\subsection{Evolved Star Maser Wind Analysis}
H$_2$O masers are associated not only with sites of star-formation but also with circumstellar envelopes of evolved stars. To characterize properties of these evolved star (ES) masers in the CMZ, we cross-matched the SWAG H$_2$O maser catalog with the ACES SiO maser survey after smoothing the ACES fields to the SWAG beam. This search yielded 60 overlaps between H$_2$O and SiO emission, which were divided into three groups based on their spectral morphology: \textit{wind}, \textit{offset}, and \textit{complex}.

The difference in angular resolution between ACES and SWAG introduces ambiguity for some associations. Although the ACES data were smoothed to the SWAG beam before cross-matching, multiple spatially distinct ACES SiO masers can fall within a single SWAG beam. Consequently, a single SWAG H$_2$O maser source may be spatially coincident with multiple evolved star candidates, and the H$_2$O emission cannot always be uniquely assigned to an individual SiO source. A more complete assessment of these cases will be possible once a finalized ACES SiO maser catalog is available.

The \textit{wind} category includes sources exhibiting approximately symmetric blue- and redshifted H$_2$O maser peaks relative to the SiO velocity centroid, consistent with a bipolar outflow or an expanding shell. The \textit{offset} group contains masers that display only redshifted or only blueshifted H$_2$O components compared to the SiO emission. The \textit{complex} group contains SiO sources with multiple peaks or blended profiles where clear associations between SiO and H$_2$O components cannot be confidently established.

\begin{figure}[hbt!]
\includegraphics[width=\linewidth]{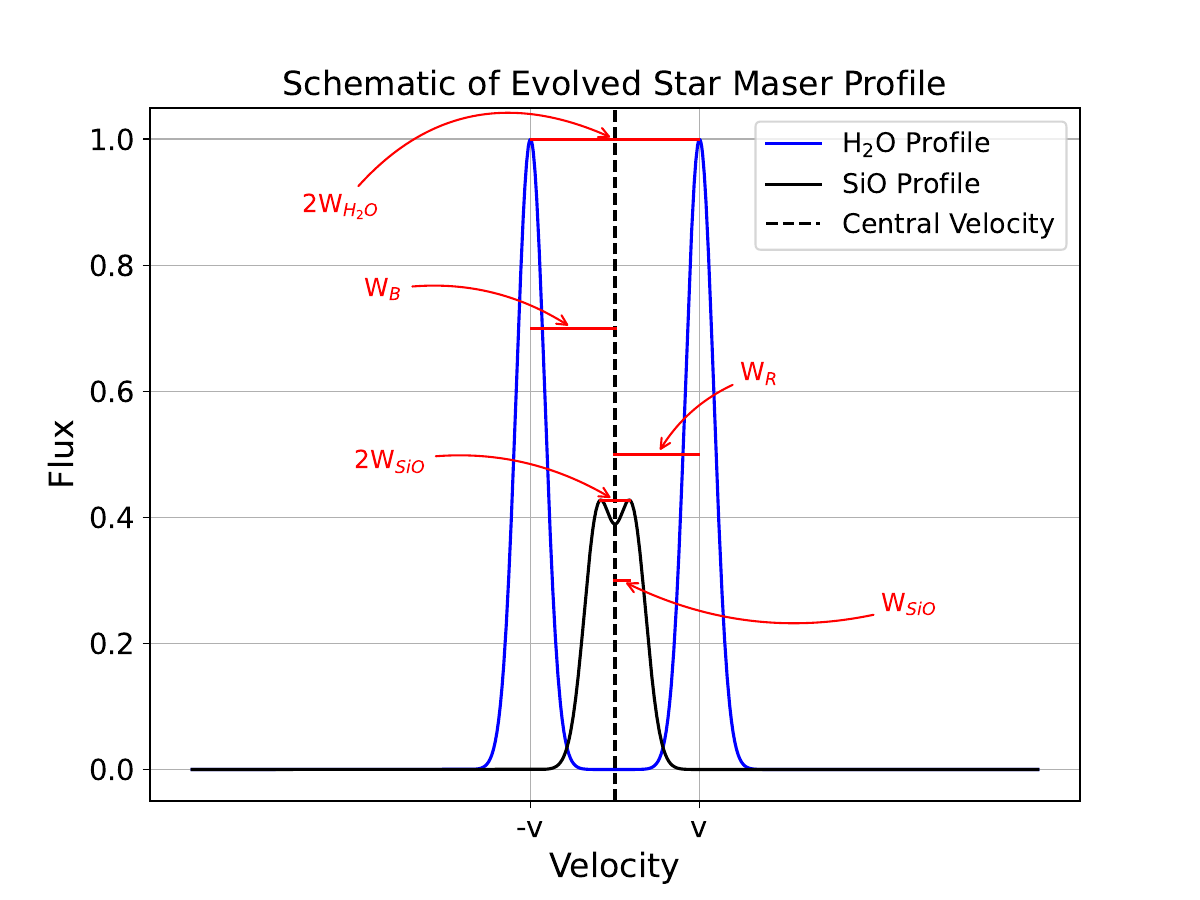}
\caption{Schematic illustration of wind speed estimates derived from H$_2$O (blue) and SiO (red) maser spectra for an evolved star. For sources with double-peaked emission, the H$_2$O wind speed $W_{H_2O}$ is estimated as half the velocity separation between both H$_2$O peaks. Additional wind speed estimates are obtained from the velocity offsets between the SiO centroid and the blueshifted ($W_B$) and redshifted ($W_R$) H$_2$O centroids. The SiO wind speed $W_{SiO}$ is estimated either from the SiO half-width at half-maximum or, when two peaks are present, using the same double-peaked method. Arrows and horizontal markers indicate the velocity differences used to compute each wind speed estimate.}
\label{fig:wind_calc}
\end{figure}

Wind speeds were derived using several approaches, where Figure \ref{fig:wind_calc} illustrates the methodology of each approach. For the \textit{wind} group, the H$_2$O wind velocity ($W_{H_2O}$) was estimated by
\begin{equation}
    |v_1 - v_2| = 2W_{H_2O},
    \label{eq:double_peak_winds}
\end{equation}
where $v_1$ is either the red- or blueshifted peak compared to SiO and $v_2$ is the complement. Because SiO masers are located closer to the stellar photosphere, where the wind is near the start of the accelerating zone and the H$_2$O masers are within the acceleration zone and near terminal velocity \citep{Gomez1990,Diamond1994,Hofner2008}, two additional estimates were computed: the velocity difference between the blueshifted H$_2$O centroid and the SiO centroid ($W_B$), and between the redshifted H$_2$O centroid and the SiO centroid ($W_R$). For the \textit{offset} sources, the wind velocity was measured as the difference between the most extreme blue- or redshifted H$_2$O centroid and the SiO centroid. The SiO wind speed ($W_{SiO}$) was estimated either from the SiO half-width at half-maximum (HWHM) or, when two SiO peaks were present, by applying Equation \ref{eq:double_peak_winds}. Wind speeds for the sources in the \textit{complex} group were not estimated due to their ambiguous spectral profile. The resulting wind speed estimates are displayed in Table \ref{tab:sio_water_winds}.

\begin{deluxetable*}{ccccccccccc}
\digitalasset
\tabletypesize{\scriptsize}
\tablewidth{0pt} 
\tablecaption{SWAG H$_2$O and ACES SiO Wind Speeds. \label{tab:sio_water_winds}}
\tablehead{
\colhead{ID} & \colhead{n(SiO\_Peaks)} & \colhead{W$_{H_2O}$} & \colhead{$\sigma_{W_{H_2O}}$} & \colhead{W$_B$} & \colhead{$\sigma_{W_B}$} & \colhead{W$_R$} & \colhead{$\sigma_{W_R}$} & \colhead{W$_{SiO}$} & \colhead{$\sigma_{W_{SiO}}$} & \colhead{Group} \\
\colhead{} & \colhead{} & \colhead{$\rm km~s^{-1}$} & \colhead{$\rm km~s^{-1}$} & \colhead{$\rm km~s^{-1}$} & \colhead{$\rm km~s^{-1}$} & \colhead{$\rm km~s^{-1}$} & \colhead{$\rm km~s^{-1}$} & \colhead{$\rm km~s^{-1}$} & \colhead{$\rm km~s^{-1}$} & \colhead{}
}
\startdata
102 & 1 &  &  & 1.18 & 0.26 &  &  & 1.55 & 0.07 & offset \\
104 & 2 &  &  &  &  & 4.45 & 0.08 & 4.5 & 0.15 & offset \\
106 & 2 & 15.0 & 0.12 & 13.24 & 0.09 & 16.75 & 0.22 & $<$0.85 &  & wind \\
108 & 1 & 7.61 & 0.10 & 7.19 & 0.03 & 8.02 & 0.03 & 3.47 & 0.03 & wind \\
110 & 1 & 5.96 & 0.12 & 2.49 & 0.19 & 9.42 & 0.21 & 4.54 & 0.21 & wind \\
111 & 1 &  &  & 16.32 & 0.12 &  &  & 2.12 & 0.08 & offset \\
112 & 2 &  &  & 2.78 & 0.12 &  &  & 1.55 & 0.24 & offset \\
115 & 2 &  &  & 16.75 & 0.19 &  &  & 4.89 & 0.19 & offset \\
\enddata
\tablecomments{The full version of Table \ref{tab:sio_water_winds} in the machine-readable format will be published in the online journal. A small sample of the table is shown here. Wind speed calculations for SWAG H$_2$O masers with ACES SiO maser counterparts. Column 1 lists the SWAG H$_2$O maser source number. Column 2 reports the number of spectral components in the SiO emission. Column 3 provides the H$_2$O wind speed results from using Equation \ref{eq:double_peak_winds}, which is only populated for sources in the wind group, and the uncertainty is shown in Column 4. Columns 5 provides the H$_2$O wind speed estimates from the blueshifted component with Column 6 displaying the uncertainty. Column 7 gives the H$_2$O wind speed estimate from the redshifted component with Column 8 giving the uncertainty. Column 9 shows the SiO wind speed estimate from the SiO maser peaks using Equation \ref{eq:double_peak_winds}, or by taking the half-width-at-half-maximum (HWHM) value if only a single peak is present. If the HWHM is used and the value is less than the ACES channel width (0.85 km s$^{1-}$), then a limit is shown. Column 10 lists the uncertainties for Column 10. Column 11 reports the group assigned to the maser.}
\end{deluxetable*}

\begin{figure*}[hbt!]
\includegraphics[width=\linewidth]{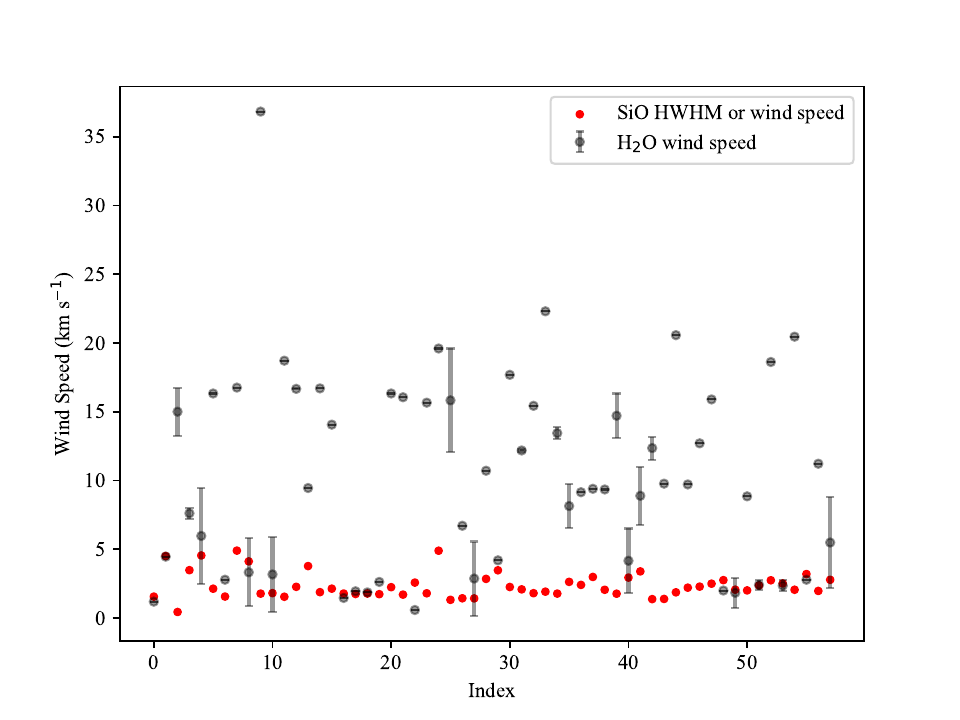}
\caption{A representation of the wind speed calculations. The gray dots are values calculated from the SWAG H$_2$O masers, with the ``error bars'' showing the maximum and minimum wind speed calculated for the wind group masers. The red dots are the wind speed values calculated from the ACES SiO masers.}
\label{fig:sio_winds}
\end{figure*}

Figure \ref{fig:sio_winds} shows the derived wind speeds in the H$_2$O maser zone (gray points) and the SiO maser zone (red points). As expected, the SiO velocities are smaller, reflecting their origin closer to the star. There are a few sources where the H$_2$O wind speed are comparable to the SiO wind speed, indicating H$_2$O maser emission within the SiO maser zone. However, most of the H$_2$O maser wind speed estimates are larger, with speeds reaching up to $\sim \! 30$\,km\,s$^{-1}$. The SiO wind speeds are typically below 5\,km\,s$^{-1}$. Ten of the 58 estimated SiO wind speeds fall below the 1.7\,km\,s$^{-1}$ spectral resolution of the ACES data (0.85\,km\,s$^{-1}$ channel width), indicating that these estimates are dominated by instrumental limitations rather than intrinsic line width. Four sources were excluded due to being grouped in the \textit{complex} group, and a few sources exhibit complex or overlapping features (e.g., Sources 260, 374, and 375) that require individual treatment and are described below.

Source 260 (OH 000.072$-$00.011) falls into the \textit{wind} category, but there is one H$_2$O feature near 15\,km\,s$^{-1}$, which lies $\sim \! 80$\,km\,s$^{-1}$ from the SiO counterpart. This H$_2$O component was excluded as it likely arises from a separate source. Sources 374 (SSTGC 703688) and 375 (SSTGC 705765) each display two distinct SiO peaks separated by $\sim \! 80$\,km\,s$^{-1}$, with nearby H$_2$O emission at both velocities. Both are therefore treated as two independent ES counterparts, each with its own entry in Table \ref{tab:sio_water_winds}.

\begin{figure}[hbt!]
\includegraphics[width=\linewidth]{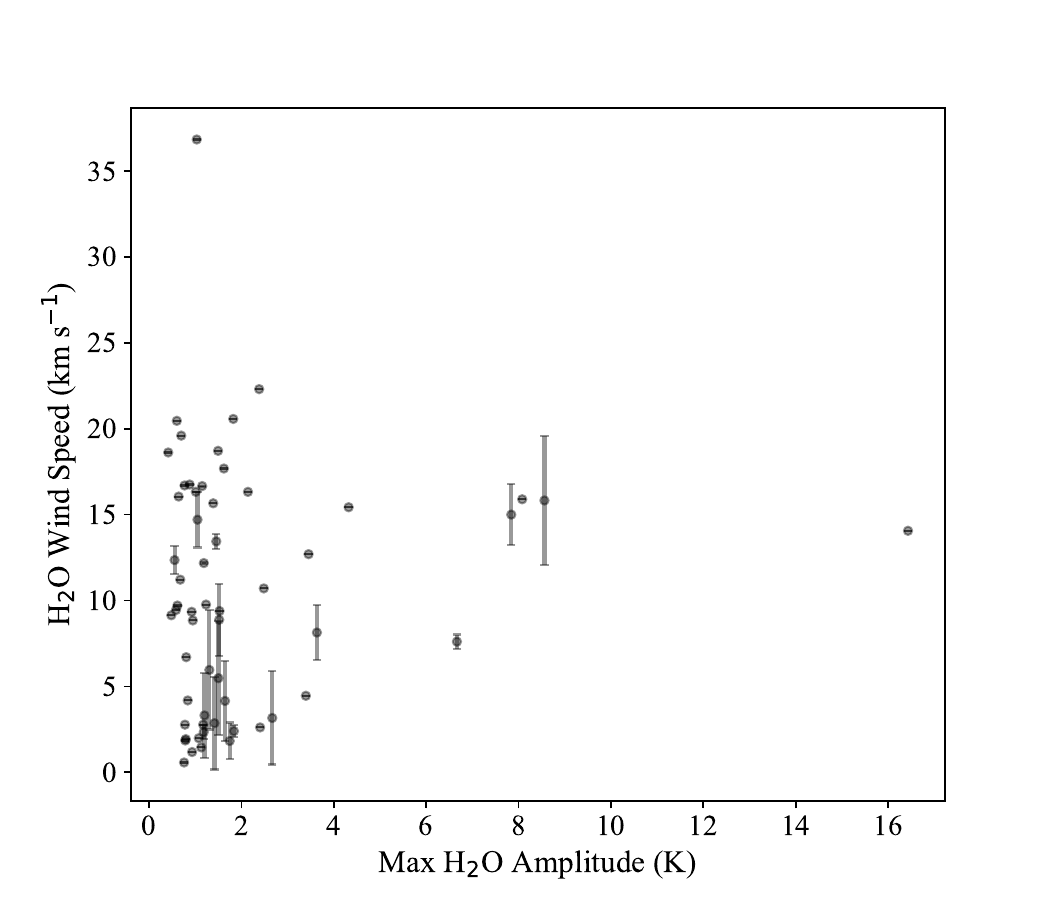}
\caption{The calculated H$_2$O wind speed versus the maximum amplitude in the H$_2$O maser spectrum for each source with an SiO maser counterpart. The ``error bars'' represent the range of the wind speed for the sources that were placed in the wind group.}
\label{fig:wind_amp}
\end{figure}

\begin{figure}[hbt!]
\includegraphics[width=\linewidth]{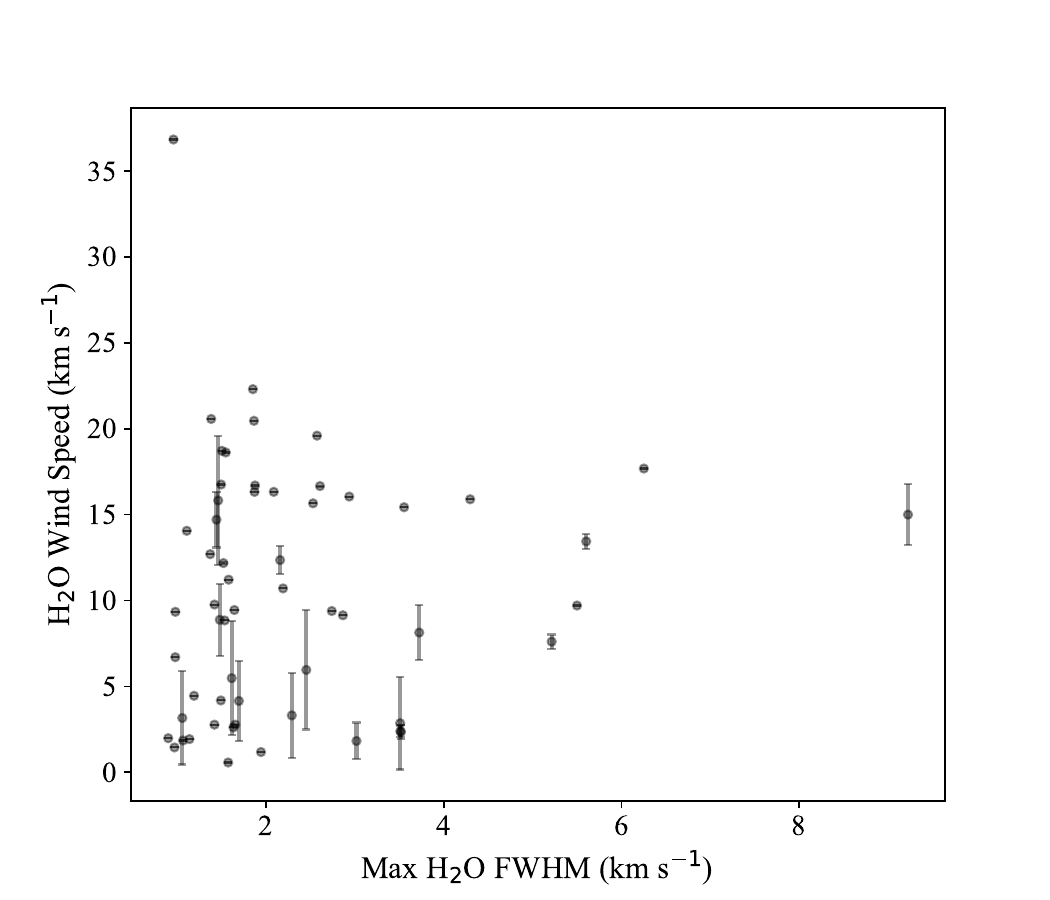}
\caption{The calculated H$_2$O wind speed versus the maximum FWHM value in the H$_2$O maser spectrum for each source with an SiO maser counterpart. The ``error bars'' represent the range of the wind speed for the sources that were placed in the wind group.}
\label{fig:wind_fwhm}
\end{figure}

\begin{figure}[hbt!]
\includegraphics[width=\linewidth]{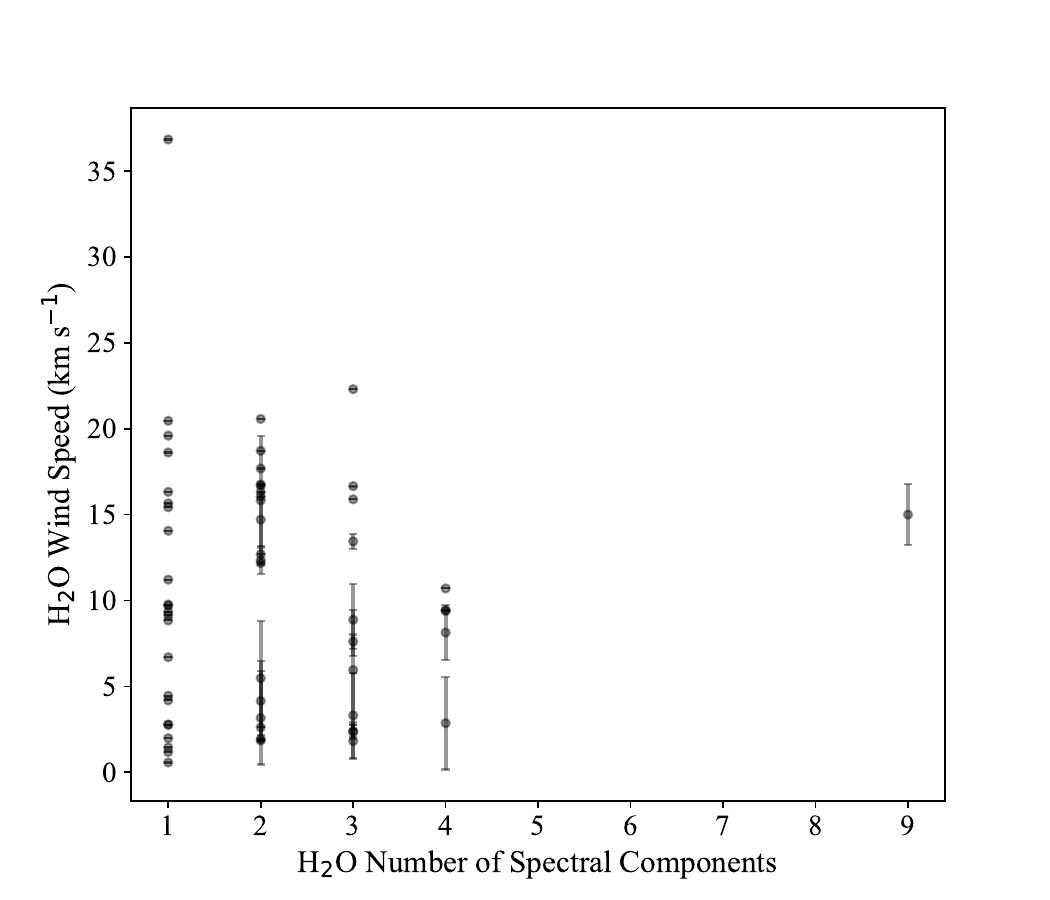}
\caption{The calculated H$_2$O wind speed versus the number of spectral components in the H$_2$O maser spectrum for each source with an SiO maser counterpart. The ``error bars'' represent the range of the wind speed for the sources that were placed in the wind group.}
\label{fig:wind_spec}
\end{figure}

To explore possible relationships between H$_2$O wind speed and H$_2$O maser properties, the calculated wind speeds were compared with three observables: the maximum H$_2$O amplitude (Figure \ref{fig:wind_amp}), maximum FWHM (Figure \ref{fig:wind_fwhm}), and the number of spectral components (Figure \ref{fig:wind_spec}). No clear trends are apparent. Sources with faster winds do not consistently exhibit stronger or broader H$_2$O emission, nor do they show a more complex spectrum. The lack of correlation with FWHM suggests that line broadening is likely driven by local turbulence or velocity gradients within the masing region rather than global outflow speed. Similarly, the number of maser components appears unrelated to wind speed, implying that maser complexity is primarily controlled by localized circumstellar structure rather than overall wind energetics. This interpretation is consistent with interferometric studies of SiO masers, which show highly-clumped and phase-dependent emission driven by local density and shock conditions rather than global wind properties \citep{Kemball2009}.

\begin{figure*}[hbt!]
\includegraphics[width=\linewidth]{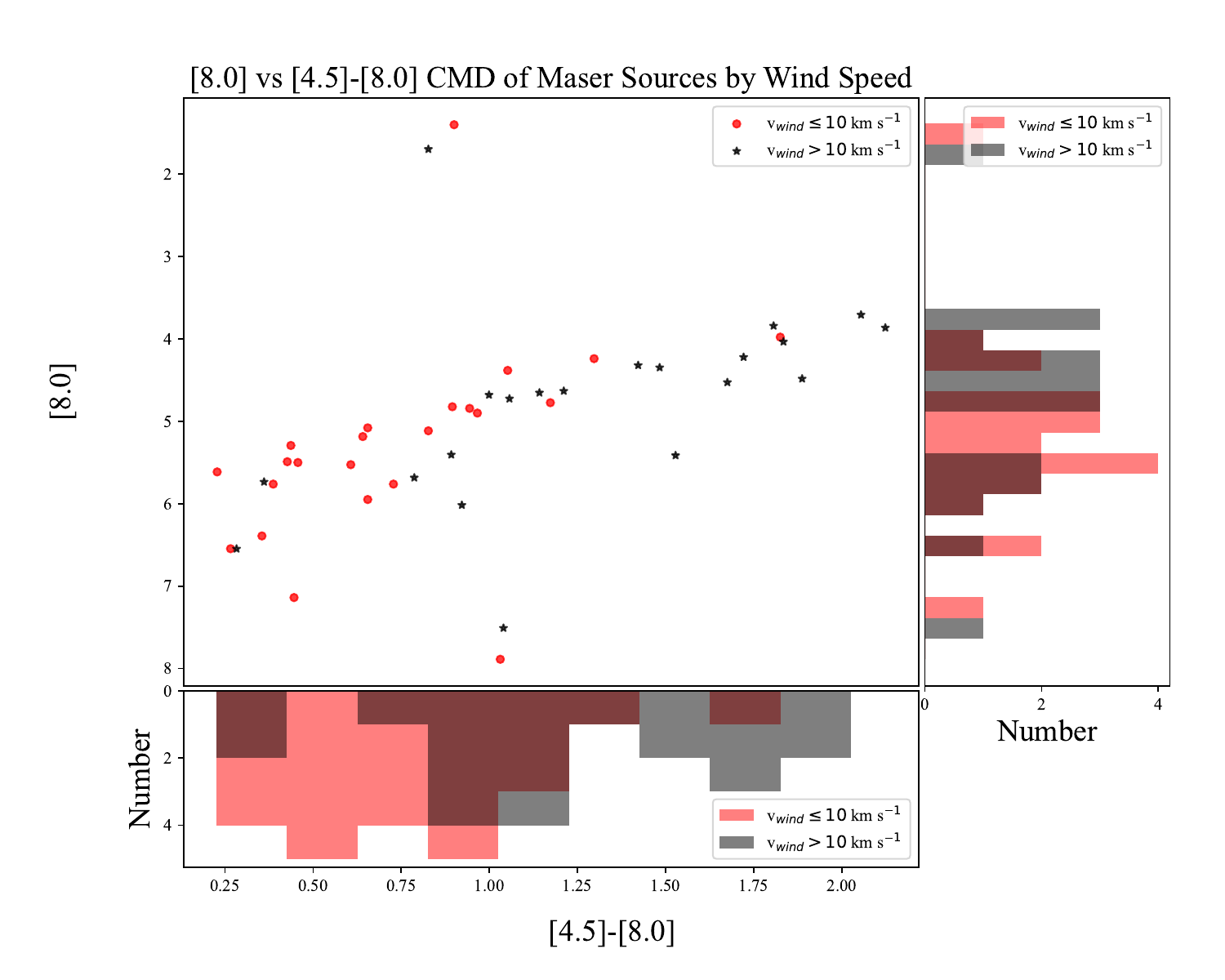}
\caption{A color-magnitude diagram (CMD) to explore any correlation between the wind speed and magnitude or color. The histogram on the right has the same vertical axis as the color diagram, separated into bins with a width of 0.25. The histogram on the bottom shares the same horizontal axis as the color diagram, with bin widths of 0.2. The low wind speed is pink and the higher wind speed is gray in the histograms. Overlaps between the two separations are presented as a dark red color.}
\label{fig:color_mag_speed}
\end{figure*}

\begin{figure*}[hbt!]
\includegraphics[width=\linewidth]{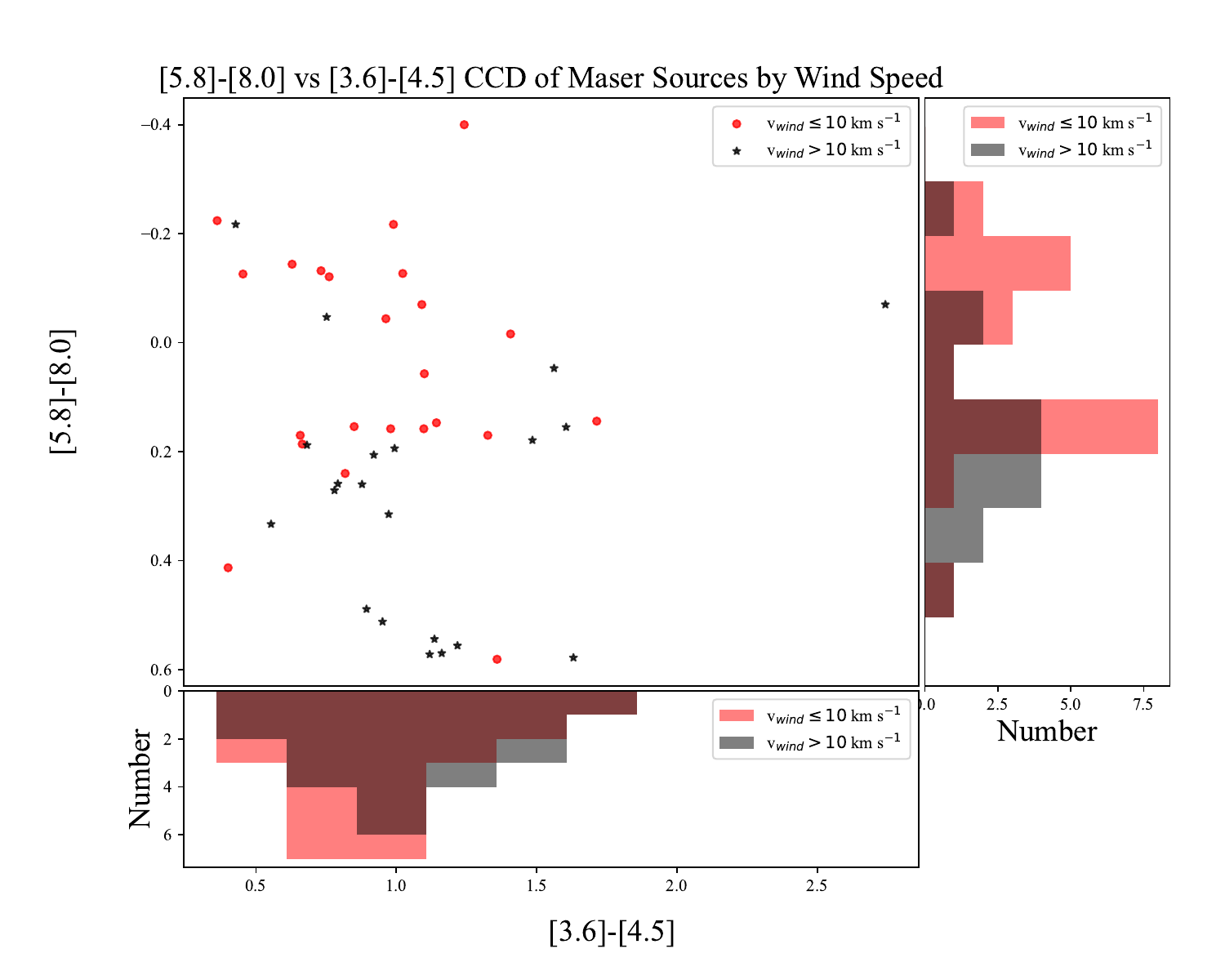}
\caption{A color-color diagram (CCD) to explore any correlation between the wind speed and magnitude or color. The histogram on the right has the same vertical axis as the color diagram, separated into bins with a width of 0.1. The histogram on the bottom shares the same horizontal axis as the color diagram, with bin widths of 0.25. The low wind speed is pink and the higher wind speed is gray in the histograms. Overlaps between the two separations are presented as a dark red color.}
\label{fig:color_color_speed}
\end{figure*}

To assess potential correlations between wind speed and stellar properties, H$_2$O maser sources were separated by ``low'' ($\leq 10$\,km\,s$^{-1}$) and ``high'' ($>10$\,km\,s$^{-1}$) wind speeds. Sources with Spitzer counterparts were then plotted on a CMD and CCD (Figures \ref{fig:color_mag_speed} and \ref{fig:color_color_speed}, respectively), with corresponding histograms showing the number of sources in each bin. A Hotellling T$^2$ test on the CMD ([8.0] vs. [4.5]$-$[8.0]) yields $T^2 = 15.73$ ($p=0.001$), demonstrating that low and high wind speed groups are statistically distinct. Correlation tests show a negative monotonic relationship between wind speed and [8.0] magnitude (Pearson $r=-0.17$, $p=0.25$; Spearman $\rho=-0.37$, $p=0.01$), indicating that faster winds tend to correspond to brighter [8.0] emission. The relationship between wind speed and [4.5]$-$[8.0] color reveals a positive monotonic relationship (Pearson $r=0.39$, $p=0.001$; Spearman $\rho = 0.54$, $p=0.0002$), suggesting redder mid-IR colors for higher wind sources.

Applying a Hotelling T$^2$ test on the CCD ([5.8]$-$[8.0] vs. [3.6]$-$[4.5]) also shows a statistically distinct separation ($T^2=13.52$, $p=0.003$). No correlation is found between wind speed and [3.6]$-$[4.5] color (Pearson $r=0.07$, $p=0.67$; Spearman $\rho=0.13$, $p=0.41$), but [5.8]$-$[8.0] color increases with the wind speed (Pearson $r=0.33$, $p=0.028$; Spearman $\rho=0.51$, $p=0.0004$). This trend indicates that sources with higher outflow velocities generally display redder [5.8]$-$[8.0] colors.

Overall, ES masers with faster winds exhibit distinct mid-IR properties relative to slower wind counterparts. In color-magnitude space, higher velocity sources are brighter at [8.0] while in color-color space they are redder in [4.5]$-$[8.0] and [5.8]$-$[8.0]. These patterns suggest that enhanced wind speeds are associated with more dust-rich circumstellar environments, leading to increased reddening in the mid-IR. These findings provide observational evidence linking wind speed, circumstellar dust content, and mid-IR color in evolved stars emitting both SiO and H$_2$O masers.

\subsection{Variability}
Water masers exhibit variability on timescales ranging from hours to several years. In star-forming regions, the maser amplitude variations can be dramatic, while velocity shifts typically remain within a few\,km\,s$^{-1}$. Observational studies have reported typical flux density changes by factors of around 2--20 over timescales ranging from months to years \citep{Brand2007, Felli2007, Burns2016, Hirota2021, Vorster2024}. Even more extreme changes of factors exceeding 100 \citep{Shimoikura2005} or even approaching 1000 \citep{Brand2007} have been reported over timescales of years. Masers associated with more luminous star-forming regions tend to show more stable spectra \citep{Brand2007,Felli2007}. Highly variable masers are often associated with unsaturated amplification conditions \citep{Ladeyschikov2022} or an accretion burst \citep{Hirota2021}.

While 22 GHz H$_2$O masers are associated with shocks, their variability during during accretion bursts is often attributed to radiative feedback. In this scenario, photons from the infrared outburst escape along outflow cavities and terminate at pre-existing bow shocks, leading to changes in the observed maser emission \citep{Gray2016,Brogan2018,Hirota2021,Vorster2024}.

While variability in star-forming regions is often associated with accretion bursts or unsaturated amplification, masers in ESs vary due to pulsation-driven shocks and changes in the circumstellar environment. These environments can cause fluctuations in H$_2$O maser flux densities by factors of around 2--20 over timescales from months to years \citep{Berulis1994, Lekht2001, Brand2018, Brand2024}.

To investigate variability within the SWAG maser catalog, we compared each maser source to previously reported detections in \cite{Walsh2014} and \cite{Lu2019}. Table \ref{tab:vary} summarizes 21 SWAG masers with matching H$_2$O masers at previous epochs. For eight of these sources, the velocity component closest to the previously reported peak was not the brightest in the current SWAG spectrum. In these cases, an additional entry was included to compare both components. One source (Source 92) overlaps with both previous surveys \citep{Walsh2014,Lu2019}, with the SWAG brightest peak matching the brightest component in both previous detections, resulting in two entries in the table. 

For components detected in previous surveys but not recovered in the SWAG ironclad catalog, the $5\sigma$ detection threshold provides an upper limit on their SWAG flux densities. However, some of these components may still be present below the conservative $5\sigma$ threshold. The ``maybe'' catalog, described in Section~\ref{sec:maybe_cat}, identifies additional candidate masers using a $4\sigma$ threshold and may therefore provide useful information for assessing such cases. Because these candidates have not been Gaussian fitted and have lower reliability, they are not included in the quantitative variability analysis presented here. A detailed comparison of these lower-significance candidates with previous surveys is left for future work.

\begin{figure}[hbt!]
\includegraphics[width=\linewidth]{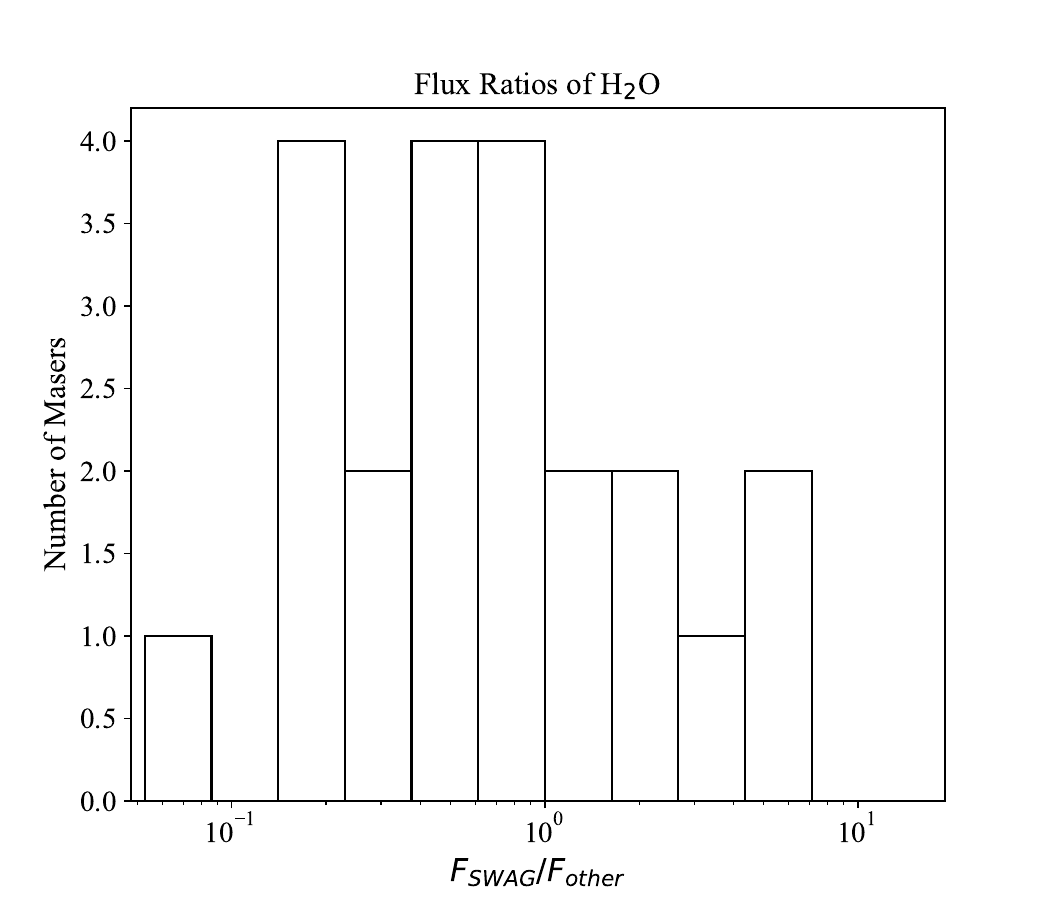}
\caption{The flux ratios between SWAG masers and H$_2$O masers detected at the same location at different epochs. This only shows 22 entries from Table \ref{tab:vary} to avoid double-counting. However, Source 92 is counted twice because it has been detected in SWAG and in two separate surveys, both at different epochs.}
\label{fig:vary_histo}
\end{figure}

Figure \ref{fig:vary_histo} shows the distribution of flux density ratios between SWAG and earlier detections, excluding entries with unmatched velocity centroids, as these likely correspond to distinct maser components rather than variability of the same feature. However, Source 92 is shown twice because it was independently detected in two previous surveys. Out of the 22 comparisons, approximately 68\% show a ratio less than one (flux density decreased), showing that many masers have faded since their earlier detections. A smaller subset shows brightening, consistent with ongoing or recent variability events.

Including all 30 entries (with duplicates), about one-third exhibit higher flux densities than before. The most extreme increase occurs in Source 95, with an increase by a factor of roughly 20.4. However, this involves different velocity components as the brightest peak shifted between epochs. Considering only the same velocity component, the largest increase is seen in Source 386, by a factor of 19.5. The lowest ratio, around 0.05 (Source 138), represents a significant fading event. Several masers changed their brightest spectral peak between epochs, suggesting episodic excitation or changes in localized conditions.

Velocity shifts between epochs further illustrate the dynamic nature of these sources. The largest change in velocity of the brightest peak was about 7.6\,km\,s$^{-1}$ (Source 95). When considering only cases where both epoch's brightest peaks align, the largest offset is approximately 1.7\,km\,s$^{-1}$, excluding two sources (Source 202 and Source 334) with unusually large shifts exceeding 10\,km\,s$^{-1}$. Such large shifts indicate the highly variable nature of these masers, with different components dominating at different epochs. Overall, the comparison reveals that H$_2$O masers within the CMZ can undergo substantial changes in flux density, and notable velocity shifts.

\begin{deluxetable*}{ccccccc}
\tabletypesize{\scriptsize}
\tablewidth{0pt} 
\tablecaption{Variability information of detected SWAG masers at the location of previously detected H$_2$O masers. \label{tab:vary}}
\tablehead{
\colhead{ID} & \colhead{$F_{SWAG}$} & \colhead{$v_{peak}$} & \colhead{Other ID} & \colhead{$F_{other}$} & \colhead{$v_{peak}$} & \colhead{$F_{SWAG} / F_{other}$} \\
\colhead{} & \colhead{(Jy)} & \colhead{($\rm km~s^{-1}$)} & \colhead{} & \colhead{(Jy)} & \colhead{($\rm km~s^{-1}$)} & \colhead{}
}
\startdata
60 & 1.35 & 1.05 & G359.301+0.033 & 7.5 & 0.0 & 0.2 \\
88 & 0.96 & $-$88.09 & G359.418+0.083 & 1.2 & $-$88.0 & 0.8 \\
89 & 1.11 & $-$0.48 & [LZK2019] Sgr C W16 & 2.075 & $-$0.5 &  0.5\\
 & 1.22 & 0.87 &  & 2.075 & $-$0.5 & 0.6 \\
92 & 4.81 & $-$61.89 & G359.435$-$0.108 & 1.1 & $-$62.2 & 4.4\\
92 & 4.81 & $-$61.89 & [LZK2019] Sgr C W15 & 8.179 & $-$61.6 & 0.6 \\
95 & 0.12 & $-$48.68 & [LZK2019] Sgr C W9 & 0.088 & $-$50.9 & 1.4\\
 & 1.79 & $-$58.49 &  & 0.088 & $-$50.9 & 20.4 \\
96 & 0.97 & $-$52.44 & [LZK2019] Sgr C W7 & 5.341 & $-$53.0 & 0.2\\
 & 1.37 & $-$55.93 &  & 5.341 & $-$53.0 & 0.3 \\
138 & 6.34 & 21.25 & G359.615$-$0.243 & 120.0 & 22.4 & 0.1\\
 & 9.8 & 27.79 &  & 17.0 & 26.6 & 0.6 \\
199 & 2.72 & 6.13 & [LZK2015] W11 & 0.919 & 4.4 & 3.0 \\
202 & 0.1 & 39.69 & [LZK2015] W7 & 0.274 & 51.0 & 0.4 \\
205 & 0.11 & 1.12 & [LZK2015] W4 & 0.686 & 2.4 & 0.2 \\
213 & 1.44 & 25.32 & [LZK2015] W3 & 1.568 & 28.0 &  0.9 \\
 & 14.9 & 25.32 &  & 1.568 & 28.0 & 9.5 \\
216 & 0.38 & $-$30.21 & [LZK2019] 20 km s$-$1 W0 & 0.493 & $-$29.7 & 0.8 \\
223 & 10.62 & $-$19.56 & G359.936$-$0.145 & 18.0 & $-$19.1 & 0.6 \\
242 & 0.17 & 37.93 & [LZK2019] 50 km s$-$1 W2 & 0.034 & 37.6 & 5.0\\
321 & 0.1 & 26.38 & [LZK2019] G0.253+0.016 W3 & 0.267 & 28.4 & 0.4 \\
 & 0.11 & 25.81 &  & 0.267 & 28.4 & 0.4 \\
334 & 0.78 & 11.62 & G0.335+0.1 & 3.8 & 0.3 & 0.2 \\
344 & 8.66 & 39.24 & G0.376+0.04 & 12.0 & 40.4 & 0.7 \\
352 & 0.37 & $-$75.32 & G0.39+0.035 & 0.2 & $-$74.3 & 1.9 \\
386 & 1.92 & 17.60 & G0.603+0.001 & 7.2 & 18.1 & 0.3 \\
 & 3.89 & 12.43 &  & 0.2 & 10.9 & 19.5 \\
472 & 0.67 & 0.55 & G1.008$-$0.237 & 0.41 & 1.1 & 1.6 \\
481 & 0.85 & $-$35.33 & G1.042$-$0.065 & 0.38 & $-$36.0 & 2.2 \\
 & 2.96 & $-$37.05 &  & 0.38 & $-$36.0 & 7.8 \\
\enddata
\tablecomments{Each entry displays information for each SWAG H$_2$O maser at the same spatial location as a previously detected H$_2$O maser either from HOPS \citep{Walsh2014} or \cite{Lu2019}. The literature maser component corresponds to the brightest peak reported in those studies, while the listed SWAG component is the one closest in velocity space to that literature detection (with SWAG fit uncertainties shown). If the closest SWAG component is not the brightest in the spectrum, the brightest SWAG component is shown as a separate entry, with the literature component closest in velocity space also shown for comparison. Columns 1 and 4 are only populated when listing a new maser source, with Source 92 being an exception because it is detected in SWAG, HOPS, and \cite{Lu2019}. SWAG has an absolute flux density uncertainty of 15\% \citep{Krieger2017}. The HOPS \citep{Walsh2014} source IDs all start with `G' and we assume their uncertainty is comparable to SWAG, as both surveys used the ATCA. The other source IDs are from \cite{Lu2019} where they mention their uncertainties in flux densities are $<10\%$.}
\end{deluxetable*}

\section{Discussion} \label{sec:discussion}
\subsection{Maser Counterpart Identifications}
The identifications of H$_2$O maser counterparts in SWAG reveals a clear difference relative to earlier surveys. For instance, the HOPS survey \citep{Walsh2011} used the Mopra 22 m telescope (beam $\sim \! 2.2'$) to search for H$_2$O masers across $-70^{\circ} \leq l \leq 30^{\circ}$ and $\abs{b} \leq 0.5^{\circ}$ \citep{Walsh2011}. An ATCA follow-up was conducted at multiple epochs, achieving beam sizes ranging from $0.55'' \times 0.35''$ and $14.0'' \times 10.2''$ and sensitivities between 15 and 167 mJy for 90\% of detections \citep{Walsh2014}. HOPS identified 433 masers associated with star-forming regions, 121 ES masers, and 77 with unknown counterparts. Within the same field of view as SWAG, HOPS reported 23 masers: one associated with an ES, 19 tracing star-forming regions, and three with uncertain counterparts. While most masers in HOPS trace star-forming regions, SWAG reveals a substantially larger fraction of masers associated with ESs.

An untargeted ATCA survey by \cite{Caswell2011} covered $\abs{l} < 0.4^\circ$ and $\abs{b} < 0.4^\circ $ with a uniform sensitivity of $\sim$0.1 Jy, detecting 27 masers: three associated with ES counterparts and 24 with YSOs. In comparison, SWAG, with an average sensitivity of $\sim 30$ mJy, detected 231 masers within the same region. Of these, 154 were classified as ES masers and 14 as YSO masers.

The substantial number of ES masers detected in SWAG suggests that previous surveys were biased toward the brightest, high-luminosity star-forming masers, while the greater sensitivity and resolution of SWAG reveal a much larger population of weaker ES masers that were previously undetected. This difference indicates the importance of survey depth, resolution, and classification methodology on the inferred maser population in the CMZ.

It is also likely that some SWAG sources have been misclassified due to photometric color overlap or unresolved blending, which can be a direct result of the crowded environment and extinction toward the CMZ. Reliable counterpart identification requires more than color-based criteria. Incorporating additional maser transitions, multi-wavelength data, and high-resolution imaging will be crucial to refine classifications and understand the true distribution of masing environments in the Galactic center.

The SWAG masers lacking clear stellar counterparts (286) reinforce the need to search for strong ES and YSO tracers, such as SiO and CH$_3$OH masers. The SiO masers are almost exclusively associated with ESs \citep{Gomez1990, Diamond1994,Gray2012book}, while CH$_3$OH masers are indicators of active star-forming regions \citep{Cragg1992,Ellingsen2005,Gray2012book}. Identifying these additional maser species toward SWAG H$_2$O masers will help constrain the nature of the unclassified sources and increase the robustness of the catalog.

\subsubsection{Small YSO H$_2$O Maser Fraction}
While SWAG detects 59 H$_2$O masers associated with YSO candidates, IR surveys report far larger numbers of YSOs in the CMZ. \cite{Yusef-Zadeh2009} reported 360 YSO candidates and \cite{Immer2012} identified over 1000 high-mass YSO candidates and H\,{\sc ii} regions. Several factors may explain this discrepancy.

First, the H$_2$O maser phase represents only a short window of the evolutionary stage within the YSO lifetime. Studies such as \cite{Breen2010time} and \cite{Billington2020} suggest that 22 GHz masers trace a narrow time window of a YSOs lifetime, corresponding to an active outflow phase during accretion. Water maser activity typically follows class II CH$_3$OH masers and precedes OH masers \citep{Ellingsen2007,Breen2010time}, with limited temporal overlap between phases. Thus, many YSOs detected in IR surveys may lie outside the brief period when H$_2$O masers are excited or may produce emission below SWAG's sensitivity threshold.

Second, the spatial resolution of SWAG causes uncertainty. Several YSOs could fall within a single $\sim\!30''$ beam, yet be treated as a single counterpart. Even if each of the 265 spectral components associated with the 59 YSO masers represents an individual YSO, the inferred number remains well below that of the IR-selected catalogs. Higher resolution follow-up observations and the search for other maser species are therefore needed to resolve distinct maser sites to refine counterpart identifications.

Third, misclassifications in IR-selected YSO catalogs may inflate the reported number of YSO candidates in the CMZ. As discussed in Section \ref{sec:distr_cmz}, \cite{An2011} and \cite{Koepferl2015} demonstrated that a subset of sources classified as YSOs in \cite{Yusef-Zadeh2009} are more consistent with main-sequence or non-YSO objects. As a result, the total number of YSOs in \cite{Yusef-Zadeh2009} and similar IR-based surveys may be overestimated, further contributing to the apparent discrepancy between the number of IR-identified YSOs and those traced by H$_2$O maser emission.

\subsection{Spatial Distribution of H$_2$O Masers in CMZ}
The symmetric distribution of H$_2$O masers across Galactic longitude contrasts to the gas distribution, where the majority of the molecular gas resides at positive longitudes \citep{Bally1988}. The distribution of the YSO and ES subsets also do not reflect this asymmetry. The symmetric distribution of YSO masers may indicate that a portion of the YSO population is located in the foreground or background of the CMZ. Unlike masers physically associated with the CMZ, which may be expected to reflect the asymmetric molecular gas distribution, foreground and background masers sample the line of sight through multiple Galactic arms and can produce a more symmetric distribution. Thus, the observed symmetry should not necessarily be interpreted as evidence that star formation is intrinsically symmetric within the CMZ. This indicates that the current maser population does not simply trace the present-day distribution of molecular gas and that H$_2$O masers are detected toward YSOs even in regions where NH$_3$ emission is weak or undetected.

The symmetric distribution of ES masers indicates that the evolved stellar population is well mixed along the line of sight toward the CMZ. Because the observations penetrate the entire inner Galaxy, many of the detected ES masers may be located not only in the CMZ but also in the foreground and background of the Galactic disk. These maser counterparts were likely formed around 10$^8$--10$^9$ years ago \citep{Persson1983,Frogel1990}.

According to \cite{Sormani2020}, as stars orbit the Galactic center, they move more slowly near their apocenters, temporarily enhancing local densities; over time, orbital precession and phase mixing redistribute stars along their orbits, smoothing out initial asymmetries. The ES masers therefore 
reflect the dynamical evolution of stars over hundreds of millions of years.

The NH$_3$ association analysis provides further insight on the SWAG YSO masers. Roughly half of the YSO masers are associated with NH$_3$, indicating they are actively accreting, embedded protostars. The remaining YSO masers lack NH$_3$ association, which could reflect a more evolved YSO that have dispersed their envelopes, sources that are not physically located in the CMZ but instead lie along the foreground or background line-of-sight, or incorrect YSO classifications. Even excluding the YSOs without NH$_3$ association, the spatial distribution remains symmetric. Thus, while foreground and background sources may contribute to the observed symmetry, the NH$_3$ association analysis alone cannot determine the fraction of YSO masers that are physically located within the CMZ. The absence of NH$_3$ toward some masers further highlights the importance of considering line-of-sight contamination when interpreting maser populations in this crowded environment.

\subsection{Maser Luminosity Function}
The H$_2$O maser luminosity function provides a statistical measure of how frequently maser emission occurs at different luminosities and is influenced by both the physical conditions capable of producing maser emission and the populations hosting the masers. The different luminosity distributions of the YSO and ES populations suggest that the mechanisms producing H$_2$O maser emission in these two populations do not produce the same range of maser luminosities. In particular, the flatter YSO distribution and greater representation of YSO masers at high luminosities are consistent with the stronger shocks and higher-energy outflows associated with star formation producing more luminous maser emission \citep{Felli1992} than the circumstellar environments of evolved stars whose slower winds create weaker masers \citep{Engels1986}. However, the luminosity of an individual H$_2$O maser should not be interpreted as a direct measure of either the mass of its associated star or the energy of its outflow, since maser emission depends sensitively on local density, temperature, velocity coherence, geometry, and pumping conditions.

The SWAG luminosity function is broadly consistent with the Galactic H$_2$O maser luminosity function reported by \cite{Palagi1993}, particularly for ES masers. The ES luminosity function has a slope of $-1.13 \pm 0.10$, close to the slope of $-1.2$ reported by \cite{Palagi1993} for masers associated with evolved stars in the Galactic disk. The SWAG YSO luminosity function has a shallower slope of $-0.26 \pm 0.08$ compared with a slope of $-0.48$ reported by \cite{Palagi1993} for masers associated with star-forming regions. These differences may reflect variations in the underlying maser populations, and environmental conditions. However, the comparison should be interpreted with caution because the surveys differ in their spatial coverage, sensitivity, and source classification methods.

Surveys targeting high-mass star-forming regions, such as \cite{Urquhart2011} and \cite{Cyganowski2013}, typically find most H$_2$O masers above $L_{H_2O} \sim \! 10^{-6}$ L$_\odot$, a value often used to identify massive YSOs. Within SWAG, 128 masers exceed this threshold, including 33 identified as YSOs. Only 11 of these are also associated with class II CH$_3$OH masers, which are known to trace high-mass star-forming regions \citep{Ellingsen2005}. Nine of these 11 H$_2$O masers lie above the $10^{-6}$ L$_\odot$ limit. The large number of luminous H$_2$O masers compared to the relatively small number associated with class II CH$_3$OH masers suggests that luminosity alone may overestimate the number of massive YSOs in the CMZ. No SWAG masers exceed $\sim \! 10^{-4}$ L$_\odot$, which may reflect the intrinsic rarity of such extreme maser events in the CMZ and the possibility that short-lived luminous outbursts were missed in this single-epoch survey. The masking applied to the crowded Sgr B2 region further increases the likelihood that some of the higher luminosity masers were not detected. Environmental conditions such as gas density, temperature, velocity coherence, and magnetic fields can also influence maser amplification, potentially allowing YSOs of different masses to produce a wide range of maser luminosities.

Reliable identifications of high-mass YSOs, or star-forming regions, in this environment requires complementary tracers including cross-matching with other maser species.

At the low-luminosity end, the SWAG maser distribution for masers with no clear stellar counterparts and for ES counterparts shows signs of flattening or turnover. While this could represent an intrinsic cutoff, it is more likely a consequence of observational limitations. The varying rms across the SWAG maps means the effective detection threshold is not uniform; faint masers located in the noisiest regions are therefore more easily missed, contributing to the apparent cutoff. Variability further amplifies this effect, as masers that were detectable at one epoch may fall below the local noise level at another, a common behavior among both YSO and ES masers \citep{Lekht2001, Felli2007}. Regions that intrinsically produce faint masers may yield sources that remain undetected, reinforcing the low-luminosity deficit.

Masers associated with YSOs typically have complex spectra and higher luminosities, while ES masers are usually fainter and display single- or double-peaked spectra, consistent emission driven by circumstellar winds. A subset of ES masers show multi-peaked, or complex, spectral profiles, which could result from blending of unresolved sources within the SWAG beam, asymmetric outflows, or variable mass loss. Multiple velocity components may also indicate energetic or spatially extended masing regions.

The interpretation of the luminosity function is also limited by the strong variability of H$_2$O masers. The luminosities used here are derived from a single SWAG epoch and therefore represent instantaneous measurements rather than time-averaged maser luminosities. Individual masers can vary substantially in flux density, meaning that a source may move between luminosity bins over time and that the observed luminosity distribution may not directly represent the time-averaged distribution of maser emission. This effect is particularly important near the completeness limit, where variability can cause a maser to move above or below the detection threshold. The overall difference between the YSO and ES luminosity distributions may nevertheless provide useful statistical information, but the precise slopes and high-luminosity tail should be interpreted with caution.

Future follow-up surveys with greater sensitivity, improved resolution, and multi-epoch coverage will help determine the extent to which variability, spatial blending, and incompleteness shape the observed luminosity function. Such observations would provide better constraints on the relationship between maser luminosity, outflow properties, and the evolutionary state of the associated object.

\subsection{Star Formation Rate} \label{sec:sfr_discussion}
One assumption in the maser-based SFR calculation is that each of the 59 maser sources trace a single YSO. However, it is possible that multiple protostars may be blended within a single SWAG beam. Thus, we can estimate an upper limit for our SFR calculations by assuming each spectral component traces a distinct YSO counterpart. The 59 YSO masers contain a total of 282 spectral components. The 14 YSO masers considered to trace high-mass YSOs based on the class II CH$_3$OH association correspond to 85 spectral components. Using the same methodology reveals a SFR range of $0.022 \pm 0.02$ M$_\odot$ yr$^{-1}$ to $0.042\pm 0.035$ M$_\odot$ yr$^{-1}$, when adopting the 57\% and 18.5\% detection rates for high- and low-mass YSOs, respectively. This is about a factor of 2--3 smaller than previous estimates of the average SFR in the CMZ. When adopting the 14.2\% detection rate, the estimated range becomes $0.034 \pm 0.031$ to $0.064 \pm 0.054$, closer to the previous estimates.

\cite{Lu-Mills2019} estimated a SFR of $\sim\!0.025~M_\odot$ yr$^{-1}$ using high-mass star formation indicators, including class II CH$3$OH masers, in the inner CMZ. Their estimate is comparable to our component-based SFR range of $0.022$--$0.041~M\odot$ yr$^{-1}$ when adopting the 57\% and 18.5\% H$_2$O maser detection rates. However, the two estimates use different methods: \cite{Lu2019} assumes that each unique high-mass star formation indicator traces a high-mass protostar and adopts a characteristic timescale of 0.3 Myr, whereas our estimate is based on H$_2$O maser detection rates and an assumed maser lifetime.

Our SFR calculation assumes that the detection rate represents the fraction of YSOs currently capable of producing H$_2$O maser emission, and that variability and sensitivity effects are accounted for. If instead the detection rates reflect the overall YSO population, regardless of whether they are in the evolutionary phase to produce masers, then the appropriate timescale would be the full YSO lifetime ($\sim \! 10$ times longer than the maser lifetime). In that case, the inferred SFR would decrease by roughly an order of magnitude. This highlights the need for better constraints on maser detection rates across YSO masses and environments.

Several additional assumptions could also influence the derived maser-based SFR. The adopted IMF may not apply to the CMZ star formation, potentially requiring a more bottom-heavy distribution to account for masers tracing low-mass YSOs, which is inconsistent with the expected IMF changes in the CMZ. A bottom-heavy distribution would increase the inferred total stellar mass without dramatically rising the predicted number of H$_2$O masers, yielding a higher SFR. Misclassifications between YSO and ES maser counterparts could bias the result in either direction. Counterparts tracing YSOs may be misidentified as ES counterparts, reducing the inferred SFR. Finally, uncertainties in the assumed maser lifetime contribute to additional systematic error. If H$_2$O masers persist for longer or shorter than $\sim \! 10^4$ yr, the SFR would scale inversely.

The results support growing evidence that the CMZ forms stars inefficiently \citep{Kruijssen2014,Hatchfield2020}. Despite the presence of dense molecular gas, star formation remains suppressed, likely due to to several factors: strong turbulence, magnetic field strength, stellar feedback or episodic star formation \citep{Kruijssen2013,Kruijssen2014,Barnes2017}. Even when using outflow indicators like H$_2$O masers, the inferred SFR remains low. Nevertheless, masers provide a valuable probe of early-stage star formation that is often obscured at infrared wavelengths. Extending maser-based analyses to the centers of other galaxies could provide important insights on star formation activity in similar extreme environments. The Survey of Water and Ammonia in Nearby galaxies \citep[SWAN;][]{Gorski2017,Gorski2018} is designed to do this by mapping H$_2$O masers and NH$_3$ in nearby galaxy centers, enabling comparisons to the CMZ conditions.

\subsection{Evolved Star Winds}
The correlation between higher H$_2$O maser wind speeds and redder mid-IR colors implies that circumstellar environments hosting both SiO and H$_2$O masers are dust-rich. As described by \cite{Hofner2008}, strong stellar pulsations in AGB stars lift gas to cooler atmospheric layers where dust can condense. Once dust grains form, radiation pressure on the grains transfers momentum to the surrounding gas, driving the wind outward. Stars with greater dust content therefore experience more efficient radiative acceleration and develop faster winds, while dust-poor stars exhibit slower outflows. The observed trends between wind speed and [4.5]$-$[8.0] and [5.8]$-$[8.0] colors are consistent with this pulsation-enhanced, dust-driven wind model.

The trend between color and wind speed also may reflect metallicity differences. Lower-metallicity stars tend to have less dust, producing slower outflows \citep{Goldman2017}. These objects are bluer in the mid-IR \citep{DellAgli2016}. In contrast, higher-metallicity stars, expected in a high metallicity environment like the Galactic center, with abundant dust exhibit redder colors and faster winds, consistent with the behavior observed in the SWAG H$_2$O maser counterparts which are also associated with ACES SiO masers. These findings suggest that maser emission can serve as an indirect probe of mass-loss physics toward dusty circumstellar envelopes. The combination of SiO and H$_2$O masers provides a spatially resolved view of the acceleration region, with SiO tracing gas within a few stellar radii \citep{Gomez1990}, while H$_2$O masers trace the accelerating region farther out \citep{Benson1996,Hofner2008}, approaching the terminal wind velocity observed in OH masers \citep{Bowers1983,Lane1987}. Expanding this analysis to include OH masers would offer a complete picture of the wind acceleration and dynamics in these stars.

\subsection{Additional Maser Candidate Sources from a Less Conservative Extraction: Maybe Catalog} \label{sec:maybe_cat}
To explore the effect of extraction thresholds on the detected maser population, a secondary ``maybe'' catalog was generated using slightly less conservative criteria. This catalog is intended to illustrate the potential number of H$_2$O masers that might be missed under the conservative thresholds adopted in the main (ironclad) catalog. The $5\sigma$ detection threshold has been lowered to $4\sigma$. Because the threshold was lowered, all the sources from the ironclad catalog should be re-detected along with new detections. Therefore, the repeated detections will be ignored such that the ``maybe'' catalog only shows new (potential) sources. 

A total of 324 additional candidate sources were identified, though these sources have not been Gaussian fitted and their reliability is lower than the ironclad catalog. The information gathered from \texttt{astrodendro} is summarized in Table \ref{tab:maybe_astrodendro}, with all their spectra shown in Appendix \ref{sec:maybe_appendix}. The main purpose of the ``maybe'' catalog is to show how small changes in detection criteria can increase the number of candidate masers, providing context for completeness and sensitivity limitations; this also provides the reader with potential H$_2$O maser sources if there is a disagreement from the criteria that was set in the ironclad catalog. While these sources are not included in the quantitative analyses presented here, this may be useful for future follow-up studies and for comparison with prior Galactic H$_2$O maser surveys that overlap with the SWAG field. 

\begin{deluxetable*}{cccccccc}
\digitalasset
\tabletypesize{\scriptsize}
\tablewidth{0pt} 
\tablecaption{Information obtained from Astrodendro with a 4$\sigma$ detection threshold \label{tab:maybe_astrodendro}}
\tablehead{
\colhead{ID} & \colhead{GLON} & \colhead{GLAT}  & \colhead{PA} & \colhead{MajAxis} & \colhead{MinAxis} & \colhead{ClumpArea} & \colhead{EllipseArea} \\
\colhead{} & \colhead{(deg)} & \colhead{(deg)} & \colhead{(deg)} & \colhead{(arcsec)} & \colhead{(arcsec)} & \colhead{(arcsec2)} & \colhead{(arcsec2)}
}
\startdata
1 & 358.714 & $-$0.199 & 3.73 & 23.36 & 13.46 & 792 & 247 \\
2 & 358.714 & $-$0.18 & $-$23.84 & 16.21 & 10.62 & 495 & 135 \\
3 & 358.715 & $-$0.082 & $-$30.97 & 24.5 & 9.62 & 675 & 185 \\
4 & 358.718 & $-$0.191 & 39.49 & 14.46 & 11.42 & 396 & 130 \\
5 & 358.718 & $-$0.574 & 76.6 & 20.97 & 17.72 & 918 & 292 \\
6 & 358.719 & $-$0.417 & $-$25.45 & 17.86 & 11.29 & 486 & 158 \\
7 & 358.721 & $-$0.579 & $-$32.29 & 18.57 & 8.55 & 387 & 125 \\
8 & 358.721 & $-$0.347 & $-$34.49 & 13.67 & 9.88 & 333 & 106 \\
\enddata
\tablecomments{The full version of Table \ref{tab:maybe_astrodendro} in the machine-readable formate will be published in the online journal. A small sample is shown here. Column 1: Maybe ID.  Columns 2 and 3: Galactic longitude and latitude given by Astrodendro, respectively. Column 4: Position angle of the clump found by Astrodendro. Columns 5 and 6: Major and minor axes of the clump. Column 7: The total area of the clump. Column 8: The area of the clump if it were estimated to be an ellipse. }
\end{deluxetable*}

\section{Conclusion} \label{sec:conclusion}
We have conducted an H$_2$O maser survey across the entire CMZ using SWAG. The 593 detections represent the most complete sample across the entire CMZ. Cross-referencing the maser sources with previous multi-wavelength catalogs show 248 are associated with ESs, 59 trace YSOs or star-forming regions, and the rest are associated with counterparts of an unknown stellar classification. This mixture demonstrates that 22 GHz H$_2$O masers trace both late and early stages of stellar evolution within the complex CMZ environment.

The symmetric spatial distribution in Galactic longitude of both YSO and ES masers contrasts with the asymmetric molecular gas distribution.

This symmetry may partly reflect the fact that many of them could be foreground or background objects located elsewhere along the Galactic disk rather than the CMZ itself. The derived ES maser luminosity function follows a power law, consistent with Galactic plane studies, indicating that the underlying excitation conditions are similar despite the relatively extreme environment of the CMZ. Variability comparisons reveal that many masers exhibit flux and velocity changes over a timescale of several years, consistent with episodic accretion or pulsation-driven shocks.

Maser-based estimates of the CMZ star formation rate indicate relatively low efficiency, consistent with previous studies of this region. Using H$_2$O masers associated with YSOs and accounting for maser lifetimes and detection biases, the inferred SFR ranges from $\sim \! 0.008$-0.069 M$_\odot$ yr$^{-1}$, depending on assumptions about source multiplicity. Continuum-based estimates provide a rate of $\sim \!0.018$ M$_\odot$ yr$^{-1}$, likely underestimated due to resolved out extended emission. These results reveal the challenges and value of using masers as tracers of early-stage star formation. Because they trace a small evolutionary window, H$_2$O masers reveal stages of star formation that are otherwise difficult to observe, providing also more general insight into star formation under conditions similar to the CMZ.

The subset of sources with both H$_2$O and SiO maser emission provides new constraints on wind acceleration in evolved stars. Correlations between wind speed and mid-IR color support a pulsation-enhanced, dust-driven outflow mechanism, where higher dust content leads to more efficient radiative acceleration. These findings show that masers can probe both the feedback from evolved stars and the ongoing star formation processes that sustain the CMZ's stellar population.

SWAG establishes a robust catalog for studying maser activity in the Galactic center. The combination of sensitivity and spatial coverage provides a foundation for future investigations of maser variability, kinematics, and multi-species comparisons (e.g., CH$_3$OH, OH, and SiO). Continued monitoring and higher-resolution follow-up will refine our counterpart identifications, and improve our understanding of mass-loss, episodic accretion, and star formation in the CMZ.

\begin{acknowledgements}
    We thank Nico Krieger for the data reduction and calibration work of the SWAG data and we thank Farhad Yusef-Zadeh for useful comments.

    This research made use of \texttt{astrodendro}, a Python package to compute dendrograms of Astronomical data (\url{http://www.dendrograms.org/}).

    The Australia Telescope Compact Array is part of the Australia Telescope National Facility (\url{https://ror.org/05qajvd42}) which is funded by the Australian Government for operation as a National Facility managed by CSIRO. We acknowledge the Gomeroi people as the Traditional Owners of the Observatory site.

    Support for this work was provided by the NSF through the Grote Reber Fellowship Program administered by Associated Universities, Inc./National Radio Astronomy Observatory.

\end{acknowledgements}

\bibliography{bib}{}

\begin{thebibliography}{}
\expandafter\ifx\csname natexlab\endcsname\relax\def\natexlab#1{#1}\fi
\providecommand{\url}[1]{\href{#1}{#1}}
\providecommand{\dodoi}[1]{doi:~\href{http://doi.org/#1}{\nolinkurl{#1}}}
\providecommand{\doeprint}[1]{\href{http://ascl.net/#1}{\nolinkurl{http://ascl.net/#1}}}
\providecommand{\doarXiv}[1]{\href{https://arxiv.org/abs/#1}{\nolinkurl{https://arxiv.org/abs/#1}}}

\bibitem[{D. {An} {et~al.}(2011){An}, {Ram{\'\i}rez}, {Sellgren}, {Arendt}, {Adwin Boogert}, {Robitaille}, {Schultheis}, {Cotera}, {Smith}, \& {Stolovy}}]{An2011}
{An}, D., {Ram{\'\i}rez}, S.~V., {Sellgren}, K., {et~al.} 2011, \bibinfo{title}{{Massive Young Stellar Objects in the Galactic Center. I. Spectroscopic Identification from Spitzer Infrared Spectrograph Observations},} \apj, 736, 133, \dodoi{10.1088/0004-637X/736/2/133}

\bibitem[{Y. {Ao} {et~al.}(2013){Ao}, {Henkel}, {Menten}, {Requena-Torres}, {Stanke}, {Mauersberger}, {Aalto}, {M{\"u}hle}, \& {Mangum}}]{Ao2013}
{Ao}, Y., {Henkel}, C., {Menten}, K.~M., {et~al.} 2013, \bibinfo{title}{{The thermal state of molecular clouds in the Galactic center: evidence for non-photon-driven heating},} \aap, 550, A135, \dodoi{10.1051/0004-6361/201220096}

\bibitem[{L. {Armillotta} {et~al.}(2019){Armillotta}, {Krumholz}, {Di Teodoro}, \& {McClure-Griffiths}}]{Armillotta2019}
{Armillotta}, L., {Krumholz}, M.~R., {Di Teodoro}, E.~M., \& {McClure-Griffiths}, N.~M. 2019, \bibinfo{title}{{The life cycle of the Central Molecular Zone - I. Inflow, star formation, and winds},} \mnras, 490, 4401, \dodoi{10.1093/mnras/stz2880}

\bibitem[{N. {Babkovskaia} \& J. {Poutanen}(2006){Babkovskaia} \& {Poutanen}}]{Babkovskaia2006}
{Babkovskaia}, N., \& {Poutanen}, J. 2006, \bibinfo{title}{{A self-consistent model of a 22 GHz water maser in a dusty environment near late-type stars},} \aap, 447, 949, \dodoi{10.1051/0004-6361:20053609}

\bibitem[{J. {Bally} {et~al.}(1988){Bally}, {Stark}, {Wilson}, \& {Henkel}}]{Bally1988}
{Bally}, J., {Stark}, A.~A., {Wilson}, R.~W., \& {Henkel}, C. 1988, \bibinfo{title}{{Galactic Center Molecular Clouds. II. Distribution and Kinematics},} \apj, 324, 223, \dodoi{10.1086/165891}

\bibitem[{A.~T. {Barnes} {et~al.}(2017){Barnes}, {Longmore}, {Battersby}, {Bally}, {Kruijssen}, {Henshaw}, \& {Walker}}]{Barnes2017}
{Barnes}, A.~T., {Longmore}, S.~N., {Battersby}, C., {et~al.} 2017, \bibinfo{title}{{Star formation rates and efficiencies in the Galactic Centre},} \mnras, 469, 2263, \dodoi{10.1093/mnras/stx941}

\bibitem[{J.~M. {Benson} \& K.~J. {Johnston}(1984){Benson} \& {Johnston}}]{Benson1984}
{Benson}, J.~M., \& {Johnston}, K.~J. 1984, \bibinfo{title}{{Arc second resolution maps of the compact sources in Sagittarius B2 and G 34.3+0.2},} \apj, 277, 181, \dodoi{10.1086/161680}

\bibitem[{P.~J. {Benson} \& I.~R. {Little-Marenin}(1996){Benson} \& {Little-Marenin}}]{Benson1996}
{Benson}, P.~J., \& {Little-Marenin}, I.~R. 1996, \bibinfo{title}{{Water Masers Associated with Circumstellar Shells},} \apjs, 106, 579, \dodoi{10.1086/192349}

\bibitem[{I.~I. {Berulis} {et~al.}(1994){Berulis}, {Lekht}, \& {Pashchenko}}]{Berulis1994}
{Berulis}, I.~I., {Lekht}, E.~E., \& {Pashchenko}, M.~I. 1994, \bibinfo{title}{{Long-term monitoring of the long-period variable star U Ori in the 1.35-cm water-vapor line},} Astronomy Letters, 20, 115

\bibitem[{A.~L. {Betz} {et~al.}(1979){Betz}, {McLaren}, \& {Spears}}]{Betz1979}
{Betz}, A.~L., {McLaren}, R.~A., \& {Spears}, D.~L. 1979, \bibinfo{title}{{NH$_{3}$ in IRC +10216.},} \apjl, 229, L97, \dodoi{10.1086/182937}

\bibitem[{S.~J. {Billington} {et~al.}(2020){Billington}, {Urquhart}, {K{\"o}nig}, {Beuther}, {Breen}, {Menten}, {Campbell-White}, {Ellingsen}, {Thompson}, {Moore}, {Eden}, {Kim}, \& {Leurini}}]{Billington2020}
{Billington}, S.~J., {Urquhart}, J.~S., {K{\"o}nig}, C., {et~al.} 2020, \bibinfo{title}{{ATLASGAL - relationship between dense star-forming clumps and interstellar masers},} \mnras, 499, 2744, \dodoi{10.1093/mnras/staa2936}

\bibitem[{J. {Binney} {et~al.}(1991){Binney}, {Gerhard}, {Stark}, {Bally}, \& {Uchida}}]{Binney1991}
{Binney}, J., {Gerhard}, O.~E., {Stark}, A.~A., {Bally}, J., \& {Uchida}, K.~I. 1991, \bibinfo{title}{{Understanding the kinematics of Galactic Centre gas.},} \mnras, 252, 210, \dodoi{10.1093/mnras/252.2.210}

\bibitem[{R.~D. {Blum} {et~al.}(1996){Blum}, {Sellgren}, \& {Depoy}}]{Blum1996}
{Blum}, R.~D., {Sellgren}, K., \& {Depoy}, D.~L. 1996, \bibinfo{title}{{JHKL Photometry and the K-Band Luminosity Function at the Galactic Center},} \apj, 470, 864, \dodoi{10.1086/177917}

\bibitem[{R.~D. {Blum} {et~al.}(2006){Blum}, {Mould}, {Olsen}, {Frogel}, {Werner}, {Meixner}, {Markwick-Kemper}, {Indebetouw}, {Whitney}, {Meade}, {Babler}, {Churchwell}, {Gordon}, {Engelbracht}, {For}, {Misselt}, {Vijh}, {Leitherer}, {Volk}, {Points}, {Reach}, {Hora}, {Bernard}, {Boulanger}, {Bracker}, {Cohen}, {Fukui}, {Gallagher}, {Gorjian}, {Harris}, {Kelly}, {Kawamura}, {Latter}, {Madden}, {Mizuno}, {Mizuno}, {Nota}, {Oey}, {Onishi}, {Paladini}, {Panagia}, {Perez-Gonzalez}, {Shibai}, {Sato}, {Smith}, {Staveley-Smith}, {Tielens}, {Ueta}, {Van Dyk}, \& {Zaritsky}}]{Blum2006}
{Blum}, R.~D., {Mould}, J.~R., {Olsen}, K.~A., {et~al.} 2006, \bibinfo{title}{{Spitzer SAGE Survey of the Large Magellanic Cloud. II. Evolved Stars and Infrared Color-Magnitude Diagrams},} \aj, 132, 2034, \dodoi{10.1086/508227}

\bibitem[{P.~F. {Bowers} {et~al.}(1983){Bowers}, {Johnston}, \& {Spencer}}]{Bowers1983}
{Bowers}, P.~F., {Johnston}, K.~J., \& {Spencer}, J.~H. 1983, \bibinfo{title}{{Circumstellar envelope structure of late-type stars.},} \apj, 274, 733, \dodoi{10.1086/161485}

\bibitem[{V.~F. {Braga} {et~al.}(2019){Braga}, {Contreras Ramos}, {Minniti}, {Ferreira Lopes}, {Catelan}, {Minniti}, {Nikzat}, \& {Zoccali}}]{Braga2019}
{Braga}, V.~F., {Contreras Ramos}, R., {Minniti}, D., {et~al.} 2019, \bibinfo{title}{{New type II Cepheids from VVV data towards the Galactic center},} \aap, 625, A151, \dodoi{10.1051/0004-6361/201935103}

\bibitem[{J. {Brand} {et~al.}(2018){Brand}, {Engels}, \& {Winnberg}}]{Brand2018}
{Brand}, J., {Engels}, D., \& {Winnberg}, A. 2018, in IAU Symposium, Vol. 336, Astrophysical Masers: Unlocking the Mysteries of the Universe, ed. A.~{Tarchi}, M.~J. {Reid}, \& P.~{Castangia}, 393--394, \dodoi{10.1017/S1743921317009450}

\bibitem[{J. {Brand} {et~al.}(2024){Brand}, {Engels}, \& {Winnberg}}]{Brand2024}
{Brand}, J., {Engels}, D., \& {Winnberg}, A. 2024, in IAU Symposium, Vol. 380, Cosmic Masers: Proper Motion Toward the Next-Generation Large Projects, ed. T.~{Hirota}, H.~{Imai}, K.~{Menten}, \& Y.~{Pihlstr{\"o}m}, 319--323, \dodoi{10.1017/S1743921323002144}

\bibitem[{J. {Brand} {et~al.}(2007){Brand}, {Felli}, {Cesaroni}, {Codella}, {Comoretto}, {Di Franco}, {Massi}, {Moscadelli}, {Nesti}, {Olmi}, {Palagi}, {Palla}, {Panella}, \& {Valdettaro}}]{Brand2007}
{Brand}, J., {Felli}, M., {Cesaroni}, R., {et~al.} 2007, in IAU Symposium, Vol. 242, Astrophysical Masers and their Environments, ed. J.~M. {Chapman} \& W.~A. {Baan}, 223--227, \dodoi{10.1017/S1743921307013014}

\bibitem[{S.~L. {Breen} {et~al.}(2010){Breen}, {Ellingsen}, {Caswell}, \& {Lewis}}]{Breen2010time}
{Breen}, S.~L., {Ellingsen}, S.~P., {Caswell}, J.~L., \& {Lewis}, B.~E. 2010, \bibinfo{title}{{12.2-GHz methanol masers towards 1.2-mm dust clumps: quantifying high-mass star formation evolutionary schemes},} \mnras, 401, 2219, \dodoi{10.1111/j.1365-2966.2009.15831.x}

\bibitem[{C.~L. {Brogan} {et~al.}(2018){Brogan}, {Hunter}, {Cyganowski}, {Chibueze}, {Friesen}, {Hirota}, {MacLeod}, {McGuire}, \& {Sobolev}}]{Brogan2018}
{Brogan}, C.~L., {Hunter}, T.~R., {Cyganowski}, C.~J., {et~al.} 2018, \bibinfo{title}{{The Extraordinary Outburst in the Massive Protostellar System NGC 6334I-MM1: Flaring of the Water Masers in a North-South Bipolar Outflow Driven by MM1B},} \apj, 866, 87, \dodoi{10.3847/1538-4357/aae151}

\bibitem[{A. Bryant \& A. Krabbe(2021)Bryant \& Krabbe}]{BRYANT2021}
Bryant, A., \& Krabbe, A. 2021, \bibinfo{title}{The episodic and multiscale Galactic Centre,} New Astronomy Reviews, 93, 101630, \dodoi{https://doi.org/10.1016/j.newar.2021.101630}

\bibitem[{N. {Budaiev} {et~al.}(2025){Budaiev}, {Ginsburg}, {Goddi}, {S{\'a}nchez-Monge}, {Schmiedeke}, {Jeff}, {Schilke}, \& {De Pree}}]{Budaiev2025}
{Budaiev}, N., {Ginsburg}, A., {Goddi}, C., {et~al.} 2025, \bibinfo{title}{{Properties of H$_{2}$O Masers and Their Associated Sources in Sagittarius B2},} \apj, 989, 52, \dodoi{10.3847/1538-4357/adea3b}

\bibitem[{D. {Buhl} {et~al.}(1969){Buhl}, {Snyder}, {Schwartz}, \& {Barrett}}]{Buhl1969}
{Buhl}, D., {Snyder}, L.~E., {Schwartz}, P.~R., \& {Barrett}, A.~H. 1969, \bibinfo{title}{{An Investigation of the Spectra and Time Variations of Galactic Water-Vapor Sources.},} \apjl, 158, L97, \dodoi{10.1086/180440}

\bibitem[{R.~A. {Burns} {et~al.}(2016){Burns}, {Handa}, {Nagayama}, {Sunada}, \& {Omodaka}}]{Burns2016}
{Burns}, R.~A., {Handa}, T., {Nagayama}, T., {Sunada}, K., \& {Omodaka}, T. 2016, \bibinfo{title}{{H$_{2}$O masers in a jet-driven bow shock: episodic ejection from a massive young stellar object},} \mnras, 460, 283, \dodoi{10.1093/mnras/stw958}

\bibitem[{T.~M. {Candelaria} {et~al.}(2023){Candelaria}, {Mills}, {Meier}, {Ott}, \& {Butterfield}}]{Candelaria2023}
{Candelaria}, T.~M., {Mills}, E.~A.~C., {Meier}, D.~S., {Ott}, J., \& {Butterfield}, N. 2023, \bibinfo{title}{{Widespread Hot Ammonia in the Central Kiloparsec of the Milky Way},} arXiv e-prints, arXiv:2303.11222, \dodoi{10.48550/arXiv.2303.11222}

\bibitem[{J.~L. {Caswell}(1996{\natexlab{a}}){Caswell}}]{Caswell1996-meth}
{Caswell}, J.~L. 1996{\natexlab{a}}, \bibinfo{title}{{A Galactic Centre survey for 6.6-GHz methanol masers.},} \mnras, 283, 606, \dodoi{10.1093/mnras/283.2.606}

\bibitem[{J.~L. {Caswell}(1996{\natexlab{b}}){Caswell}}]{Caswell1996}
{Caswell}, J.~L. 1996{\natexlab{b}}, in Astronomical Society of the Pacific Conference Series, Vol. 102, The Galactic Center, ed. R.~{Gredel}, 247

\bibitem[{J.~L. {Caswell} {et~al.}(2011){Caswell}, {Breen}, \& {Ellingsen}}]{Caswell2011}
{Caswell}, J.~L., {Breen}, S.~L., \& {Ellingsen}, S.~P. 2011, \bibinfo{title}{{A water maser survey towards the Galactic Centre},} \mnras, 410, 1283, \dodoi{10.1111/j.1365-2966.2010.17520.x}

\bibitem[{J.~L. {Caswell} {et~al.}(1995){Caswell}, {Vaile}, {Ellingsen}, {Whiteoak}, \& {Norris}}]{Caswell1995}
{Caswell}, J.~L., {Vaile}, R.~A., {Ellingsen}, S.~P., {Whiteoak}, J.~B., \& {Norris}, R.~P. 1995, \bibinfo{title}{{Galactic methanol masers at 6.6 GHz},} \mnras, 272, 96, \dodoi{10.1093/mnras/272.1.96}

\bibitem[{J.~L. {Caswell} {et~al.}(2010){Caswell}, {Fuller}, {Green}, {Avison}, {Breen}, {Brooks}, {Burton}, {Chrysostomou}, {Cox}, {Diamond}, {Ellingsen}, {Gray}, {Hoare}, {Masheder}, {McClure-Griffiths}, {Pestalozzi}, {Phillips}, {Quinn}, {Thompson}, {Voronkov}, {Walsh}, {Ward-Thompson}, {Wong-McSweeney}, {Yates}, \& {Cohen}}]{Caswell2010}
{Caswell}, J.~L., {Fuller}, G.~A., {Green}, J.~A., {et~al.} 2010, \bibinfo{title}{{The 6-GHz methanol multibeam maser catalogue - I. Galactic Centre region, longitudes 345{\textdegree} to 6{\textdegree}},} \mnras, 404, 1029, \dodoi{10.1111/j.1365-2966.2010.16339.x}

\bibitem[{X. {Chen} {et~al.}(2018){Chen}, {Wang}, {Deng}, \& {de Grijs}}]{Chen2018}
{Chen}, X., {Wang}, S., {Deng}, L., \& {de Grijs}, R. 2018, \bibinfo{title}{{An Extremely Low Mid-infrared Extinction Law toward the Galactic Center and 4\% Distance Precision to 55 Classical Cepheids},} \apj, 859, 137, \dodoi{10.3847/1538-4357/aabfbc}

\bibitem[{A.~C. {Cheung} {et~al.}(1969){Cheung}, {Rank}, {Townes}, {Thornton}, \& {Welch}}]{Cheung1969}
{Cheung}, A.~C., {Rank}, D.~M., {Townes}, C.~H., {Thornton}, D.~D., \& {Welch}, W.~J. 1969, \bibinfo{title}{{Detection of Water in Interstellar Regions by its Microwave Radiation},} \nat, 221, 626, \dodoi{10.1038/221626a0}

\bibitem[{R. {Chini} {et~al.}(1987){Chini}, {Kruegel}, \& {Wargau}}]{Chini1987}
{Chini}, R., {Kruegel}, E., \& {Wargau}, W. 1987, \bibinfo{title}{{Dust emission and star formation in compact HII regions.},} \aap, 181, 378

\bibitem[{S.-H. {Cho} {et~al.}(1996){Cho}, {Kaifu}, \& {Ukita}}]{Cho1996}
{Cho}, S.-H., {Kaifu}, N., \& {Ukita}, N. 1996, \bibinfo{title}{{SiO maser survey of late-type stars. I. Simultaneous observations of six transitions of \^28\^SiO and \^29\^SiO.},} \aaps, 115, 117

\bibitem[{M.~J. {Claussen} {et~al.}(2007){Claussen}, {Sahai}, \& {Morris}}]{Claussen2007}
{Claussen}, M.~J., {Sahai}, R., \& {Morris}, M. 2007, in Asymmetrical Planetary Nebulae IV, ed. R.~L. {Corradi}, A.~{Manchado}, \& {Soker}, 48

\bibitem[{M.~J. {Claussen} {et~al.}(1996){Claussen}, {Wilking}, {Benson}, {Wootten}, {Myers}, \& {Terebey}}]{Claussen1996}
{Claussen}, M.~J., {Wilking}, B.~A., {Benson}, P.~J., {et~al.} 1996, \bibinfo{title}{{A Monthly Survey of Water Masers Associated with Low-Mass Stars},} \apjs, 106, 111, \dodoi{10.1086/192330}

\bibitem[{J.~J. {Condon}(1992){Condon}}]{Condon1992}
{Condon}, J.~J. 1992, \bibinfo{title}{{Radio emission from normal galaxies.},} \araa, 30, 575, \dodoi{10.1146/annurev.aa.30.090192.003043}

\bibitem[{Y. {Contreras} {et~al.}(2013){Contreras}, {Schuller}, {Urquhart}, {Csengeri}, {Wyrowski}, {Beuther}, {Bontemps}, {Bronfman}, {Henning}, {Menten}, {Schilke}, {Walmsley}, {Wienen}, {Tackenberg}, \& {Linz}}]{Contreras2013}
{Contreras}, Y., {Schuller}, F., {Urquhart}, J.~S., {et~al.} 2013, \bibinfo{title}{{ATLASGAL - compact source catalogue: 330{\textdegree} < {\ensuremath{\ell}} < 21{\textdegree}},} \aap, 549, A45, \dodoi{10.1051/0004-6361/201220155}

\bibitem[{W.~D. {Cotton} \& F. {Yusef-Zadeh}(2016){Cotton} \& {Yusef-Zadeh}}]{Cotton2016}
{Cotton}, W.~D., \& {Yusef-Zadeh}, F. 2016, \bibinfo{title}{{A Large-scale Spectroscopic Survey of Methanol and OH Line Emission from the Galactic Center: Observations and Data},} \apjs, 227, 10, \dodoi{10.3847/0067-0049/227/1/10}

\bibitem[{D.~M. {Cragg} {et~al.}(1992){Cragg}, {Johns}, {Godfrey}, \& {Brown}}]{Cragg1992}
{Cragg}, D.~M., {Johns}, K.~P., {Godfrey}, P.~D., \& {Brown}, R.~D. 1992, \bibinfo{title}{{Pumping the interstellar methanol masers},} \mnras, 259, 203, \dodoi{10.1093/mnras/259.1.203}

\bibitem[{T. {Csengeri} {et~al.}(2017){Csengeri}, {Bontemps}, {Wyrowski}, {Megeath}, {Motte}, {Sanna}, {Wienen}, \& {Menten}}]{Csengeri2017}
{Csengeri}, T., {Bontemps}, S., {Wyrowski}, F., {et~al.} 2017, \bibinfo{title}{{The ATLASGAL survey: The sample of young massive cluster progenitors},} \aap, 601, A60, \dodoi{10.1051/0004-6361/201628254}

\bibitem[{R.~M. {Cutri} {et~al.}(2003){Cutri}, {Skrutskie}, {van Dyk}, {Beichman}, {Carpenter}, {Chester}, {Cambresy}, {Evans}, {Fowler}, {Gizis}, {Howard}, {Huchra}, {Jarrett}, {Kopan}, {Kirkpatrick}, {Light}, {Marsh}, {McCallon}, {Schneider}, {Stiening}, {Sykes}, {Weinberg}, {Wheaton}, {Wheelock}, \& {Zacarias}}]{Cutri2003}
{Cutri}, R.~M., {Skrutskie}, M.~F., {van Dyk}, S., {et~al.} 2003, \bibinfo{title}{{VizieR Online Data Catalog: 2MASS All-Sky Catalog of Point Sources (Cutri+ 2003)},}, VizieR On-line Data Catalog: II/246. Originally published in: University of Massachusetts and Infrared Processing and Analysis Center, (IPAC/California Institute of Technology) (2003) \url{http://wise2.ipac.caltech.edu/docs/release/allwise/expsup/index.html}

\bibitem[{R.~M. {Cutri} {et~al.}(2013){Cutri}, {Wright}, {Conrow}, {Fowler}, {Eisenhardt}, {Grillmair}, {Kirkpatrick}, {Masci}, {McCallon}, {Wheelock}, {Fajardo-Acosta}, {Yan}, {Benford}, {Harbut}, {Jarrett}, {Lake}, {Leisawitz}, {Ressler}, {Stanford}, {Tsai}, {Liu}, {Helou}, {Mainzer}, {Gettings}, {Gonzalez}, {Hoffman}, {Marsh}, {Padgett}, {Skrutskie}, {Beck}, {Papin}, \& {Wittman}}]{AllWISE2013}
{Cutri}, R.~M., {Wright}, E.~L., {Conrow}, T., {et~al.} 2013, \bibinfo{title}{{Explanatory Supplement to the AllWISE Data Release Products},}, Explanatory Supplement to the AllWISE Data Release Products, by R. M. Cutri et al.

\bibitem[{C.~J. {Cyganowski} {et~al.}(2013){Cyganowski}, {Koda}, {Rosolowsky}, {Towers}, {Donovan Meyer}, {Egusa}, {Momose}, \& {Robitaille}}]{Cyganowski2013}
{Cyganowski}, C.~J., {Koda}, J., {Rosolowsky}, E., {et~al.} 2013, \bibinfo{title}{{A Water Maser and NH$_{3}$ Survey of GLIMPSE Extended Green Objects},} \apj, 764, 61, \dodoi{10.1088/0004-637X/764/1/61}

\bibitem[{G. {Dahmen} {et~al.}(1998){Dahmen}, {Huttemeister}, {Wilson}, \& {Mauersberger}}]{Dahmen1998}
{Dahmen}, G., {Huttemeister}, S., {Wilson}, T.~L., \& {Mauersberger}, R. 1998, \bibinfo{title}{{Molecular gas in the Galactic center region. II. Gas mass and N\_, = H\_2/I\_\^(12)CO conversion based on a C\^(18)O(J = 1 -> 0) survey},} \aap, 331, 959, \dodoi{10.48550/arXiv.astro-ph/9711117}

\bibitem[{S. {Deguchi} {et~al.}(2004{\natexlab{a}}){Deguchi}, {Fujii}, {Glass}, {Imai}, {Ita}, {Izumiura}, {Kameya}, {Miyazaki}, {Nakada}, \& {Nakashima}}]{Deguchi2004}
{Deguchi}, S., {Fujii}, T., {Glass}, I.~S., {et~al.} 2004{\natexlab{a}}, \bibinfo{title}{{SiO Maser Survey of IRAS Sources in the Inner Galactic Disk},} \pasj, 56, 765, \dodoi{10.1093/pasj/56.5.765}

\bibitem[{S. {Deguchi} {et~al.}(2004{\natexlab{b}}){Deguchi}, {Imai}, {Fujii}, {Glass}, {Ita}, {Izumiura}, {Kameya}, {Miyazaki}, {Nakada}, \& {Nakashima}}]{Deguchi2004variable}
{Deguchi}, S., {Imai}, H., {Fujii}, T., {et~al.} 2004{\natexlab{b}}, \bibinfo{title}{{SiO Maser Survey of the Large-Amplitude Variables in the Galactic Center},} \pasj, 56, 261, \dodoi{10.1093/pasj/56.2.261}

\bibitem[{F. {Dell'Agli} {et~al.}(2016){Dell'Agli}, {Di Criscienzo}, {Boyer}, \& {Garc{\'\i}a-Hern{\'a}ndez}}]{DellAgli2016}
{Dell'Agli}, F., {Di Criscienzo}, M., {Boyer}, M.~L., \& {Garc{\'\i}a-Hern{\'a}ndez}, D.~A. 2016, \bibinfo{title}{{Evolved stars in the Local Group galaxies - I. AGB evolution and dust production in IC 1613},} \mnras, 460, 4230, \dodoi{10.1093/mnras/stw1276}

\bibitem[{J. {Di Francesco} {et~al.}(2008){Di Francesco}, {Johnstone}, {Kirk}, {MacKenzie}, \& {Ledwosinska}}]{Francesco2008}
{Di Francesco}, J., {Johnstone}, D., {Kirk}, H., {MacKenzie}, T., \& {Ledwosinska}, E. 2008, \bibinfo{title}{{The SCUBA Legacy Catalogues: Submillimeter-Continuum Objects Detected by SCUBA},} \apjs, 175, 277, \dodoi{10.1086/523645}

\bibitem[{P.~J. {Diamond} {et~al.}(1994){Diamond}, {Kemball}, {Junor}, {Zensus}, {Benson}, \& {Dhawan}}]{Diamond1994}
{Diamond}, P.~J., {Kemball}, A.~J., {Junor}, W., {et~al.} 1994, \bibinfo{title}{{Observation of a Ring Structure in SiO Maser Emission from Late-Type Stars},} \apjl, 430, L61, \dodoi{10.1086/187438}

\bibitem[{A. {Duarte-Cabral} {et~al.}(2021){Duarte-Cabral}, {Colombo}, {Urquhart}, {Ginsburg}, {Russeil}, {Schuller}, {Anderson}, {Barnes}, {Beltr{\'a}n}, {Beuther}, {Bontemps}, {Bronfman}, {Csengeri}, {Dobbs}, {Eden}, {Giannetti}, {Kauffmann}, {Mattern}, {Medina}, {Menten}, {Lee}, {Pettitt}, {Riener}, {Rigby}, {Traficante}, {Veena}, {Wienen}, {Wyrowski}, {Agurto}, {Azagra}, {Cesaroni}, {Finger}, {Gonzalez}, {Henning}, {Hernandez}, {Kainulainen}, {Leurini}, {Lopez}, {Mac-Auliffe}, {Mazumdar}, {Molinari}, {Motte}, {Muller}, {Nguyen-Luong}, {Parra}, {Perez-Beaupuits}, {Montenegro-Montes}, {Moore}, {Ragan}, {S{\'a}nchez-Monge}, {Sanna}, {Schilke}, {Schisano}, {Schneider}, {Suri}, {Testi}, {Torstensson}, {Venegas}, {Wang}, \& {Zavagno}}]{Cabral2021}
{Duarte-Cabral}, A., {Colombo}, D., {Urquhart}, J.~S., {et~al.} 2021, \bibinfo{title}{{The SEDIGISM survey: molecular clouds in the inner Galaxy},} OUP, \dodoi{10.1093/mnras/staa2480}

\bibitem[{C.~M. {Dutra} {et~al.}(2003){Dutra}, {Santiago}, {Bica}, \& {Barbuy}}]{Dutra2003}
{Dutra}, C.~M., {Santiago}, B.~X., {Bica}, E.~L.~D., \& {Barbuy}, B. 2003, \bibinfo{title}{{Extinction within 10{\textdegree} of the Galactic centre using 2MASS},} \mnras, 338, 253, \dodoi{10.1046/j.1365-8711.2003.06049.x}

\bibitem[{M. {Elitzur}(1979){Elitzur}}]{Elitzur1979}
{Elitzur}, M. 1979, \bibinfo{title}{{A dynamical explanation for the high water abundance detected in Orion.},} \apj, 229, 560, \dodoi{10.1086/156989}

\bibitem[{M. {Elitzur}(1992){Elitzur}}]{Elitzur1992}
{Elitzur}, M. 1992, \bibinfo{title}{{Astronomical masers.},} \araa, 30, 75, \dodoi{10.1146/annurev.aa.30.090192.000451}

\bibitem[{M. {Elitzur} {et~al.}(1989){Elitzur}, {Hollenbach}, \& {McKee}}]{Elitzur1989}
{Elitzur}, M., {Hollenbach}, D.~J., \& {McKee}, C.~F. 1989, \bibinfo{title}{{H 2O Masers in Star-forming Regions},} \apj, 346, 983, \dodoi{10.1086/168080}

\bibitem[{S.~P. {Ellingsen}(2005){Ellingsen}}]{Ellingsen2005}
{Ellingsen}, S.~P. 2005, \bibinfo{title}{{The relationship between class I and class II methanol masers},} \mnras, 359, 1498, \dodoi{10.1111/j.1365-2966.2005.09010.x}

\bibitem[{S.~P. {Ellingsen} {et~al.}(2007){Ellingsen}, {Voronkov}, {Cragg}, {Sobolev}, {Breen}, \& {Godfrey}}]{Ellingsen2007}
{Ellingsen}, S.~P., {Voronkov}, M.~A., {Cragg}, D.~M., {et~al.} 2007, in Astrophysical Masers and their Environments, ed. J.~M. {Chapman} \& W.~A. {Baan}, Vol. 242, 213--217, \dodoi{10.1017/S1743921307012999}

\bibitem[{D. {Engels} {et~al.}(1986){Engels}, {Schmid-Burgk}, \& {Walmsley}}]{Engels1986}
{Engels}, D., {Schmid-Burgk}, J., \& {Walmsley}, C.~M. 1986, \bibinfo{title}{{Water maser emission from OH/IR stars.},} \aap, 167, 129

\bibitem[{M. {Felli} {et~al.}(1992){Felli}, {Palagi}, \& {Tofani}}]{Felli1992}
{Felli}, M., {Palagi}, F., \& {Tofani}, G. 1992, \bibinfo{title}{{Molecular outflows and H2 O masers : what type of connection ?},} \aap, 255, 293

\bibitem[{M. {Felli} {et~al.}(2002){Felli}, {Testi}, {Schuller}, \& {Omont}}]{Felli2002}
{Felli}, M., {Testi}, L., {Schuller}, F., \& {Omont}, A. 2002, \bibinfo{title}{{Young massive stars in the ISOGAL survey. II. The catalogue of bright YSO candidates},} \aap, 392, 971, \dodoi{10.1051/0004-6361:20020973}

\bibitem[{M. {Felli} {et~al.}(2007){Felli}, {Brand}, {Cesaroni}, {Codella}, {Comoretto}, {Di Franco}, {Massi}, {Moscadelli}, {Nesti}, {Olmi}, {Palagi}, {Panella}, \& {Valdettaro}}]{Felli2007}
{Felli}, M., {Brand}, J., {Cesaroni}, R., {et~al.} 2007, \bibinfo{title}{{Water maser variability over 20 years in a large sample of star-forming regions: the complete database},} \aap, 476, 373, \dodoi{10.1051/0004-6361:20077804}

\bibitem[{J.~A. {Frogel} {et~al.}(1990){Frogel}, {Mould}, \& {Blanco}}]{Frogel1990}
{Frogel}, J.~A., {Mould}, J., \& {Blanco}, V.~M. 1990, \bibinfo{title}{{The Asymptotic Giant Branch of Magellanic Cloud Clusters},} \apj, 352, 96, \dodoi{10.1086/168518}

\bibitem[{R.~S. {Furuya} {et~al.}(2001){Furuya}, {Kitamura}, {Wootten}, {Claussen}, \& {Kawabe}}]{Furuya2001}
{Furuya}, R.~S., {Kitamura}, Y., {Wootten}, H.~A., {Claussen}, M.~J., \& {Kawabe}, R. 2001, \bibinfo{title}{{Water Maser Survey toward Low-Mass Young Stellar Objects in the Northern Sky: Observational Constraints on Maser Excitation Conditions},} \apjl, 559, L143, \dodoi{10.1086/324012}

\bibitem[{ {Gaia Collaboration}(2020){Gaia Collaboration}}]{GaiaDR3data2020}
{Gaia Collaboration}. 2020, \bibinfo{title}{{VizieR Online Data Catalog: Gaia EDR3 (Gaia Collaboration, 2020)},}, VizieR On-line Data Catalog: I/350. Originally published in: 2021A\&A...649A...1G; doi:10.5270/esa-1ug \dodoi{10.26093/cds/vizier.1350}

\bibitem[{ {Gaia Collaboration}(2022){Gaia Collaboration}}]{GaiaDR3variability2022}
{Gaia Collaboration}. 2022, \bibinfo{title}{{VizieR Online Data Catalog: Gaia DR3 Part 4. Variability (Gaia Collaboration, 2022)},}, VizieR On-line Data Catalog: I/358. Originally published in: Astron. Astrophys., in prep. (2022)

\bibitem[{R.~A. {Gaume} {et~al.}(1995){Gaume}, {Claussen}, {de Pree}, {Goss}, \& {Mehringer}}]{Gaume1995}
{Gaume}, R.~A., {Claussen}, M.~J., {de Pree}, C.~G., {Goss}, W.~M., \& {Mehringer}, D.~M. 1995, \bibinfo{title}{{The Sagittarius B2 Star-forming Region. I. Sensitive 1.3 Centimeter Continuum Observations},} \apj, 449, 663, \dodoi{10.1086/176087}

\bibitem[{A. {Ginsburg} {et~al.}(2015){Ginsburg}, {Walsh}, {Henkel}, {Jones}, {Cunningham}, {Kauffmann}, {Pillai}, {Mills}, {Ott}, {Kruijssen}, {Menten}, {Battersby}, {Rathborne}, {Contreras}, {Longmore}, {Walker}, {Dawson}, \& {Lopez}}]{Ginsburg2015}
{Ginsburg}, A., {Walsh}, A., {Henkel}, C., {et~al.} 2015, \bibinfo{title}{{High-mass star-forming cloud G0.38+0.04 in the Galactic center dust ridge contains H$_{2}$CO and SiO masers},} \aap, 584, L7, \dodoi{10.1051/0004-6361/201527452}

\bibitem[{A. {Ginsburg} {et~al.}(2016){Ginsburg}, {Henkel}, {Ao}, {Riquelme}, {Kauffmann}, {Pillai}, {Mills}, {Requena-Torres}, {Immer}, {Testi}, {Ott}, {Bally}, {Battersby}, {Darling}, {Aalto}, {Stanke}, {Kendrew}, {Kruijssen}, {Longmore}, {Dale}, {Guesten}, \& {Menten}}]{Ginsburg2016}
{Ginsburg}, A., {Henkel}, C., {Ao}, Y., {et~al.} 2016, \bibinfo{title}{{Dense gas in the Galactic central molecular zone is warm and heated by turbulence},} \aap, 586, A50, \dodoi{10.1051/0004-6361/201526100}

\bibitem[{A. {Ginsburg} {et~al.}(2018){Ginsburg}, {Bally}, {Barnes}, {Bastian}, {Battersby}, {Beuther}, {Brogan}, {Contreras}, {Corby}, {Darling}, {De Pree}, {Galv{\'a}n-Madrid}, {Garay}, {Henshaw}, {Hunter}, {Kruijssen}, {Longmore}, {Lu}, {Meng}, {Mills}, {Ott}, {Pineda}, {S{\'a}nchez-Monge}, {Schilke}, {Schmiedeke}, {Walker}, \& {Wilner}}]{Ginsburg2018}
{Ginsburg}, A., {Bally}, J., {Barnes}, A., {et~al.} 2018, \bibinfo{title}{{Distributed Star Formation throughout the Galactic Center Cloud Sgr B2},} \apj, 853, 171, \dodoi{10.3847/1538-4357/aaa6d4}

\bibitem[{A. {Ginsburg} {et~al.}(2026){Ginsburg}, {Walker}, {Barnes}, {Lu}, {S{\'a}nchez-Monge}, {Pineda}, {Pound}, {Hsieh}, {Immer}, {Zhang}, {Budaiev}, {Gramze}, {Jeff}, {Cook}, {Bulatek}, {Mills}, {Bally}, {Colzi}, {Garc{\'\i}a}, {Henshaw}, {Jim{\'e}nez-Serra}, {Klessen}, {Dicker}, {Longmore}, {Nogueras-Lara}, {Rivilla}, {Santa-Maria}, {Wang}, {Xu}, {Battersby}, {Ho}, {Kruijssen}, {Petkova}, {Sormani}, {Tress}, {Wallace}, {Armijos-Abenda{\~n}o}, {Armillotta}, {Bijas}, {Buddhacharya}, {Busch}, {Butterfield}, {Chevance}, {Crowe}, {D{\'\i}az-Rodr{\'\i}guez}, {Dutkowska}, {Fedriani}, {Federrath}, {Glover}, {Gu}, {Houghton}, {Hu}, {Issac}, {Karoly}, {Krumholz}, {Liang}, {Mart{\'\i}n}, {Mazoochi}, {Pan}, {Par{\'e}}, {Pillai}, {Riquelme-V{\'a}squez}, {Schmiedeke}, {Sofue}, {Tolls}, {Williams}, {Zhang}, {Moravec}, {Romero}, {Mason}, {Orlowski-Scherer}, \& {Hatchfield}}]{Ginsburg2026}
{Ginsburg}, A., {Walker}, D.~L., {Barnes}, A.~T., {et~al.} 2026, \bibinfo{title}{{ALMA Central Molecular Zone Exploration Survey (ACES) II: 3mm continuum images},} \mnras, in press, \dodoi{10.48550/arXiv.2602.20240}

\bibitem[{I.~S. {Glass} {et~al.}(2001){Glass}, {Matsumoto}, {Carter}, \& {Sekiguchi}}]{Glass2001}
{Glass}, I.~S., {Matsumoto}, S., {Carter}, B.~S., \& {Sekiguchi}, K. 2001, \bibinfo{title}{{Large-amplitude variables near the Galactic Centre},} \mnras, 321, 77, \dodoi{10.1046/j.1365-8711.2001.03971.x}

\bibitem[{S.~R. {Goldman} {et~al.}(2017){Goldman}, {van Loon}, {Zijlstra}, {Green}, {Wood}, {Nanni}, {Imai}, {Whitelock}, {Matsuura}, {Groenewegen}, \& {G{\'o}mez}}]{Goldman2017}
{Goldman}, S.~R., {van Loon}, J.~T., {Zijlstra}, A.~A., {et~al.} 2017, \bibinfo{title}{{The wind speeds, dust content, and mass-loss rates of evolved AGB and RSG stars at varying metallicity},} \mnras, 465, 403, \dodoi{10.1093/mnras/stw2708}

\bibitem[{P. {Goldreich} \& J. {Kwan}(1974){Goldreich} \& {Kwan}}]{Goldreich_linewidth1974}
{Goldreich}, P., \& {Kwan}, J. 1974, \bibinfo{title}{{Astrophysical Masers.IV. Line Widths},} \apj, 190, 27, \dodoi{10.1086/152843}

\bibitem[{J.~F. {G{\'o}mez} {et~al.}(2017){G{\'o}mez}, {Palau}, {Uscanga}, {Manjarrez}, \& {Barrado}}]{Gomez2017}
{G{\'o}mez}, J.~F., {Palau}, A., {Uscanga}, L., {Manjarrez}, G., \& {Barrado}, D. 2017, \bibinfo{title}{{A Search for Water Maser Emission from Brown Dwarfs and Low-luminosity Young Stellar Objects},} \aj, 153, 221, \dodoi{10.3847/1538-3881/aa6622}

\bibitem[{Y. {G{\'o}mez} {et~al.}(1990){G{\'o}mez}, {Moran}, \& {Rodr{\'\i}guez}}]{Gomez1990}
{G{\'o}mez}, Y., {Moran}, J.~M., \& {Rodr{\'\i}guez}, L.~F. 1990, \bibinfo{title}{{H$_{2}$O and SiO maser emission in OH/IR stars.},} \rmxaa, 20, 55

\bibitem[{M. {Gorski} {et~al.}(2017){Gorski}, {Ott}, {Rand}, {Meier}, {Momjian}, \& {Schinnerer}}]{Gorski2017}
{Gorski}, M., {Ott}, J., {Rand}, R., {et~al.} 2017, \bibinfo{title}{{Survey of Water and Ammonia in Nearby Galaxies (SWAN): Resolved Ammonia Thermometry, and Water and Methanol Masers in the Nuclear Starburst of NGC 253},} \apj, 842, 124, \dodoi{10.3847/1538-4357/aa74af}

\bibitem[{M. {Gorski} {et~al.}(2018){Gorski}, {Ott}, {Rand}, {Meier}, {Momjian}, \& {Schinnerer}}]{Gorski2018}
{Gorski}, M., {Ott}, J., {Rand}, R., {et~al.} 2018, \bibinfo{title}{{Survey of Water and Ammonia in Nearby Galaxies (SWAN): Resolved Ammonia Thermometry and Water and Methanol Masers in IC 342, NGC 6946, and NGC 2146},} \apj, 856, 134, \dodoi{10.3847/1538-4357/aab3cc}

\bibitem[{ {GRAVITY Collaboration} {et~al.}(2019){GRAVITY Collaboration}, {Abuter}, {Amorim}, {Baub{\"o}ck}, {Berger}, {Bonnet}, {Brandner}, {Cl{\'e}net}, {Coud{\'e} Du Foresto}, {de Zeeuw}, {Dexter}, {Duvert}, {Eckart}, {Eisenhauer}, {F{\"o}rster Schreiber}, {Garcia}, {Gao}, {Gendron}, {Genzel}, {Gerhard}, {Gillessen}, {Habibi}, {Haubois}, {Henning}, {Hippler}, {Horrobin}, {Jim{\'e}nez-Rosales}, {Jocou}, {Kervella}, {Lacour}, {Lapeyr{\`e}re}, {Le Bouquin}, {L{\'e}na}, {Ott}, {Paumard}, {Perraut}, {Perrin}, {Pfuhl}, {Rabien}, {Rodriguez Coira}, {Rousset}, {Scheithauer}, {Sternberg}, {Straub}, {Straubmeier}, {Sturm}, {Tacconi}, {Vincent}, {von Fellenberg}, {Waisberg}, {Widmann}, {Wieprecht}, {Wiezorrek}, {Woillez}, \& {Yazici}}]{GravityCollab2019}
{GRAVITY Collaboration}, {Abuter}, R., {Amorim}, A., {et~al.} 2019, \bibinfo{title}{{A geometric distance measurement to the Galactic center black hole with 0.3\% uncertainty},} \aap, 625, L10, \dodoi{10.1051/0004-6361/201935656}

\bibitem[{M. {Gray}(2012){Gray}}]{Gray2012book}
{Gray}, M. 2012, {Maser Sources in Astrophysics} (Cambridge University Press)

\bibitem[{M.~D. {Gray} {et~al.}(2016){Gray}, {Baudry}, {Richards}, {Humphreys}, {Sobolev}, \& {Yates}}]{Gray2016}
{Gray}, M.~D., {Baudry}, A., {Richards}, A.~M.~S., {et~al.} 2016, \bibinfo{title}{{The physics of water masers observable with ALMA and SOFIA: model predictions for evolved stars},} \mnras, 456, 374, \dodoi{10.1093/mnras/stv2437}

\bibitem[{A.~J. {Green}(1974){Green}}]{Green1974}
{Green}, A.~J. 1974, \bibinfo{title}{{The structure of the Milky Way. I. A radio continuum survey of the galactic plane at 408 MHz.},} \aaps, 18, 267

\bibitem[{D.~A. {Green}(2014){Green}}]{Green2014}
{Green}, D.~A. 2014, \bibinfo{title}{{A catalogue of 294 Galactic supernova remnants},} Bulletin of the Astronomical Society of India, 42, 47, \dodoi{10.48550/arXiv.1409.0637}

\bibitem[{T.~P. {Greene} {et~al.}(1994){Greene}, {Wilking}, {Andre}, {Young}, \& {Lada}}]{Greene1994}
{Greene}, T.~P., {Wilking}, B.~A., {Andre}, P., {Young}, E.~T., \& {Lada}, C.~J. 1994, \bibinfo{title}{{Further Mid-Infrared Study of the rho Ophiuchi Cloud Young Stellar Population: Luminosities and Masses of Pre--Main-Sequence Stars},} \apj, 434, 614, \dodoi{10.1086/174763}

\bibitem[{D.~B. {Haarsma} {et~al.}(2000){Haarsma}, {Partridge}, {Windhorst}, \& {Richards}}]{Haarsma2000}
{Haarsma}, D.~B., {Partridge}, R.~B., {Windhorst}, R.~A., \& {Richards}, E.~A. 2000, \bibinfo{title}{{Faint Radio Sources and Star Formation History},} \apj, 544, 641, \dodoi{10.1086/317225}

\bibitem[{T. {Hasegawa} {et~al.}(1986){Hasegawa}, {Morita}, {Okumura}, {Kaifu}, {Suzuki}, {Ohishi}, {Hayashi}, \& {Ukita}}]{Hasegawa1986}
{Hasegawa}, T., {Morita}, K., {Okumura}, S., {et~al.} 1986, in Masers, Molecules, and Mass Outflows in Star Formation Regions, ed. A.~D. {Haschick}, 275

\bibitem[{H.~P. {Hatchfield} {et~al.}(2020){Hatchfield}, {Battersby}, {Keto}, {Walker}, {Barnes}, {Callanan}, {Ginsburg}, {Henshaw}, {Kauffmann}, {Kruijssen}, {Longmore}, {Lu}, {Mills}, {Pillai}, {Zhang}, {Bally}, {Butterfield}, {Contreras}, {Ho}, {Ott}, {Patel}, \& {Tolls}}]{Hatchfield2020}
{Hatchfield}, H.~P., {Battersby}, C., {Keto}, E., {et~al.} 2020, \bibinfo{title}{{CMZoom. II. Catalog of Compact Submillimeter Dust Continuum Sources in the Milky Way's Central Molecular Zone},} \apjs, 251, 14, \dodoi{10.3847/1538-4365/abb610}

\bibitem[{J.~D. {Henshaw} {et~al.}(2023){Henshaw}, {Barnes}, {Battersby}, {Ginsburg}, {Sormani}, \& {Walker}}]{Henshaw2023}
{Henshaw}, J.~D., {Barnes}, A.~T., {Battersby}, C., {et~al.} 2023, in Astronomical Society of the Pacific Conference Series, Vol. 534, Protostars and Planets VII, ed. S.~{Inutsuka}, Y.~{Aikawa}, T.~{Muto}, K.~{Tomida}, \& M.~{Tamura}, 83, \dodoi{10.48550/arXiv.2203.11223}

\bibitem[{T. {Hirota} {et~al.}(2021){Hirota}, {Cesaroni}, {Moscadelli}, {Sugiyama}, {Burns}, {Kim}, {Sunada}, \& {Yonekura}}]{Hirota2021}
{Hirota}, T., {Cesaroni}, R., {Moscadelli}, L., {et~al.} 2021, \bibinfo{title}{{Water maser variability in a high-mass YSO outburst. VERA and ALMA observations of S255 NIRS 3},} \aap, 647, A23, \dodoi{10.1051/0004-6361/202039798}

\bibitem[{S. {H{\"o}fner}(2008){H{\"o}fner}}]{Hofner2008}
{H{\"o}fner}, S. 2008, \bibinfo{title}{{Winds of M-type AGB stars driven by micron-sized grains},} \aap, 491, L1, \dodoi{10.1051/0004-6361:200810641}

\bibitem[{S. {H{\"o}fner} \& H. {Olofsson}(2018){H{\"o}fner} \& {Olofsson}}]{SHofner2018}
{H{\"o}fner}, S., \& {Olofsson}, H. 2018, \bibinfo{title}{{Mass loss of stars on the asymptotic giant branch. Mechanisms, models and measurements},} \aapr, 26, 1, \dodoi{10.1007/s00159-017-0106-5}

\bibitem[{K. {Immer} {et~al.}(2016){Immer}, {Kauffmann}, {Pillai}, {Ginsburg}, \& {Menten}}]{Immer2016}
{Immer}, K., {Kauffmann}, J., {Pillai}, T., {Ginsburg}, A., \& {Menten}, K.~M. 2016, \bibinfo{title}{{Temperature structures in Galactic center clouds. Direct evidence for gas heating via turbulence},} \aap, 595, A94, \dodoi{10.1051/0004-6361/201628777}

\bibitem[{K. {Immer} {et~al.}(2012){Immer}, {Schuller}, {Omont}, \& {Menten}}]{Immer2012}
{Immer}, K., {Schuller}, F., {Omont}, A., \& {Menten}, K.~M. 2012, \bibinfo{title}{{Recent star formation in the inner Galactic bulge seen by ISOGAL. II. The central molecular zone},} \aap, 537, A121, \dodoi{10.1051/0004-6361/201117857}

\bibitem[{R. {Indebetouw} {et~al.}(2005){Indebetouw}, {Mathis}, {Babler}, {Meade}, {Watson}, {Whitney}, {Wolff}, {Wolfire}, {Cohen}, {Bania}, {Benjamin}, {Clemens}, {Dickey}, {Jackson}, {Kobulnicky}, {Marston}, {Mercer}, {Stauffer}, {Stolovy}, \& {Churchwell}}]{Indebetouw2005}
{Indebetouw}, R., {Mathis}, J.~S., {Babler}, B.~L., {et~al.} 2005, \bibinfo{title}{{The Wavelength Dependence of Interstellar Extinction from 1.25 to 8.0 {\ensuremath{\mu}}m Using GLIMPSE Data},} \apj, 619, 931, \dodoi{10.1086/426679}

\bibitem[{P. {Iwanek} {et~al.}(2022){Iwanek}, {Soszy{\'n}ski}, {Koz{\l}owski}, {Poleski}, {Pietrukowicz}, {Skowron}, {Wrona}, {Mr{\'o}z}, {Udalski}, {Szyma{\'n}ski}, {Skowron}, {Ulaczyk}, {Gromadzki}, {Rybicki}, \& {Ratajczak}}]{Iwanek2022}
{Iwanek}, P., {Soszy{\'n}ski}, I., {Koz{\l}owski}, S., {et~al.} 2022, \bibinfo{title}{{The OGLE Collection of Variable Stars: Nearly 66,000 Mira Stars in the Milky Way},} \apjs, 260, 46, \dodoi{10.3847/1538-4365/ac6676}

\bibitem[{H. {J{\"o}nsson} {et~al.}(2020){J{\"o}nsson}, {Holtzman}, {Allende Prieto}, {Cunha}, {Garc{\'\i}a-Hern{\'a}ndez}, {Hasselquist}, {Masseron}, {Osorio}, {Shetrone}, {Smith}, {Stringfellow}, {Bizyaev}, {Edvardsson}, {Majewski}, {M{\'e}sz{\'a}ros}, {Souto}, {Zamora}, {Beaton}, {Bovy}, {Donor}, {Pinsonneault}, {Poovelil}, \& {Sobeck}}]{Jonsson2020}
{J{\"o}nsson}, H., {Holtzman}, J.~A., {Allende Prieto}, C., {et~al.} 2020, \bibinfo{title}{{APOGEE Data and Spectral Analysis from SDSS Data Release 16: Seven Years of Observations Including First Results from APOGEE-South},} \aj, 160, 120, \dodoi{10.3847/1538-3881/aba592}

\bibitem[{A.~J. {Kemball} {et~al.}(2009){Kemball}, {Diamond}, {Gonidakis}, {Mitra}, {Yim}, {Pan}, \& {Chiang}}]{Kemball2009}
{Kemball}, A.~J., {Diamond}, P.~J., {Gonidakis}, I., {et~al.} 2009, \bibinfo{title}{{Multi-Epoch Imaging Polarimetry of the SiO Masers in the Extended Atmosphere of the Mira Variable TX Cam},} \apj, 698, 1721, \dodoi{10.1088/0004-637X/698/2/1721}

\bibitem[{J. {Kim} {et~al.}(2010){Kim}, {Cho}, {Oh}, \& {Byun}}]{Kim2010}
{Kim}, J., {Cho}, S.-H., {Oh}, C.~S., \& {Byun}, D.-Y. 2010, \bibinfo{title}{{Simultaneous Observations of SiO and H$_{2}$O Masers Toward Known Stellar SiO and H$_{2}$O Maser Sources. I.},} \apjs, 188, 209, \dodoi{10.1088/0067-0049/188/1/209}

\bibitem[{S.~G. {Kleinmann} {et~al.}(1978){Kleinmann}, {Dickinson}, \& {Sargent}}]{Kleinmann1978}
{Kleinmann}, S.~G., {Dickinson}, D.~F., \& {Sargent}, D.~G. 1978, \bibinfo{title}{{Stellar H$_{2}$O masers.},} \aj, 83, 1206, \dodoi{10.1086/112312}

\bibitem[{S.~H. {Knowles} {et~al.}(1969){Knowles}, {Mayer}, {Cheung}, {Rank}, \& {Townes}}]{Knowles1969}
{Knowles}, S.~H., {Mayer}, C.~H., {Cheung}, A.~C., {Rank}, D.~M., \& {Townes}, C.~H. 1969, \bibinfo{title}{{Spectra, Variability, Size, and Polarization of H$_{2}$O Microwave Emission Sources in the Galaxy},} Science, 163, 1055, \dodoi{10.1126/science.163.3871.1055}

\bibitem[{X.~P. {Koenig} \& D.~T. {Leisawitz}(2014){Koenig} \& {Leisawitz}}]{Koenig2014}
{Koenig}, X.~P., \& {Leisawitz}, D.~T. 2014, \bibinfo{title}{{A Classification Scheme for Young Stellar Objects Using the Wide-field Infrared Survey Explorer AllWISE Catalog: Revealing Low-density Star Formation in the Outer Galaxy},} \apj, 791, 131, \dodoi{10.1088/0004-637X/791/2/131}

\bibitem[{C.~M. {Koepferl} {et~al.}(2015){Koepferl}, {Robitaille}, {Morales}, \& {Johnston}}]{Koepferl2015}
{Koepferl}, C.~M., {Robitaille}, T.~P., {Morales}, E. F.~E., \& {Johnston}, K.~G. 2015, \bibinfo{title}{{Main-sequence Stars Masquerading as Young Stellar Objects in the Central Molecular Zone},} \apj, 799, 53, \dodoi{10.1088/0004-637X/799/1/53}

\bibitem[{N. {Krieger} {et~al.}(2017){Krieger}, {Ott}, {Beuther}, {Walter}, {Kruijssen}, {Meier}, {Mills}, {Contreras}, {Edwards}, {Ginsburg}, {Henkel}, {Henshaw}, {Jackson}, {Kauffmann}, {Longmore}, {Mart{\'\i}n}, {Morris}, {Pillai}, {Rickert}, {Rosolowsky}, {Shinnaga}, {Walsh}, {Yusef-Zadeh}, \& {Zhang}}]{Krieger2017}
{Krieger}, N., {Ott}, J., {Beuther}, H., {et~al.} 2017, \bibinfo{title}{{The Survey of Water and Ammonia in the Galactic Center (SWAG): Molecular Cloud Evolution in the Central Molecular Zone},} \apj, 850, 77, \dodoi{10.3847/1538-4357/aa951c}

\bibitem[{P. {Kroupa} \& T. {Jerabkova}(2021){Kroupa} \& {Jerabkova}}]{Kroupa2021}
{Kroupa}, P., \& {Jerabkova}, T. 2021, \bibinfo{title}{{The initial mass function of stars and the star-formation rates of galaxies},} arXiv e-prints, arXiv:2112.10788, \dodoi{10.48550/arXiv.2112.10788}

\bibitem[{J.~M.~D. Kruijssen \& S.~N. Longmore(2013)Kruijssen \& Longmore}]{Kruijssen2013}
Kruijssen, J. M.~D., \& Longmore, S.~N. 2013, \bibinfo{title}{{Comparing molecular gas across cosmic time-scales: the Milky Way as both a typical spiral galaxy and a high-redshift galaxy analogue},} \mnras, 435, 2598, \dodoi{10.1093/mnras/stt1634}

\bibitem[{J.~M.~D. {Kruijssen} {et~al.}(2014){Kruijssen}, {Longmore}, {Elmegreen}, {Murray}, {Bally}, {Testi}, \& {Kennicutt}}]{Kruijssen2014}
{Kruijssen}, J.~M.~D., {Longmore}, S.~N., {Elmegreen}, B.~G., {et~al.} 2014, \bibinfo{title}{{What controls star formation in the central 500 pc of the Galaxy?},} \mnras, 440, 3370, \dodoi{10.1093/mnras/stu494}

\bibitem[{M.~R. {Krumholz} {et~al.}(2017){Krumholz}, {Kruijssen}, \& {Crocker}}]{Krumholz2017}
{Krumholz}, M.~R., {Kruijssen}, J.~M.~D., \& {Crocker}, R.~M. 2017, \bibinfo{title}{{A dynamical model for gas flows, star formation and nuclear winds in galactic centres},} \mnras, 466, 1213, \dodoi{10.1093/mnras/stw3195}

\bibitem[{M.~A. {Kuhn} {et~al.}(2021){Kuhn}, {de Souza}, {Krone-Martins}, {Castro-Ginard}, {Ishida}, {Povich}, {Hillenbrand}, \& {COIN Collaboration}}]{Kuhn2021}
{Kuhn}, M.~A., {de Souza}, R.~S., {Krone-Martins}, A., {et~al.} 2021, \bibinfo{title}{{SPICY: The Spitzer/IRAC Candidate YSO Catalog for the Inner Galactic Midplane},} \apjs, 254, 33, \dodoi{10.3847/1538-4365/abe465}

\bibitem[{S. {Kurtz} {et~al.}(2004){Kurtz}, {Hofner}, \& {{\'A}lvarez}}]{Kurtz2004}
{Kurtz}, S., {Hofner}, P., \& {{\'A}lvarez}, C.~V. 2004, \bibinfo{title}{{A Catalog of CH$_{3}$OH {}7$_{0}$-{}6$_{1}$ A$^{+}$ Maser Sources in Massive Star-forming Regions},} \apjs, 155, 149, \dodoi{10.1086/423956}

\bibitem[{N.~D. {Kylafis} \& C. {Norman}(1987){Kylafis} \& {Norman}}]{Kylafis1987}
{Kylafis}, N.~D., \& {Norman}, C. 1987, \bibinfo{title}{{On Pumping the Strong Water Maser Sources},} \apj, 323, 346, \dodoi{10.1086/165832}

\bibitem[{N.~D. {Kylafis} \& C.~A. {Norman}(1991){Kylafis} \& {Norman}}]{Kylafis1991}
{Kylafis}, N.~D., \& {Norman}, C.~A. 1991, \bibinfo{title}{{Collisional Pumping of H 2O Masers in Star-forming Regions},} \apj, 373, 525, \dodoi{10.1086/170071}

\bibitem[{D.~A. {Ladeyschikov} {et~al.}(2022){Ladeyschikov}, {Gong}, {Sobolev}, {Menten}, {Urquhart}, {Breen}, {Shakhvorostova}, {Bayandina}, \& {Tsivilev}}]{Ladeyschikov2022}
{Ladeyschikov}, D.~A., {Gong}, Y., {Sobolev}, A.~M., {et~al.} 2022, \bibinfo{title}{{Water Masers as an Early Tracer of Star Formation},} \apjs, 261, 14, \dodoi{10.3847/1538-4365/ac6b43}

\bibitem[{A.~P. {Lane} {et~al.}(1987){Lane}, {Johnston}, {Bowers}, {Spencer}, \& {Diamond}}]{Lane1987}
{Lane}, A.~P., {Johnston}, K.~J., {Bowers}, P.~F., {Spencer}, J.~H., \& {Diamond}, P.~J. 1987, \bibinfo{title}{{H 2O Masers in Circumstellar Envelopes},} \apj, 323, 756, \dodoi{10.1086/165869}

\bibitem[{E.~E. {Lekht} {et~al.}(2001){Lekht}, {Mendoza-Torres}, {Rudnitskij}, \& {Tolmachev}}]{Lekht2001}
{Lekht}, E.~E., {Mendoza-Torres}, J.~E., {Rudnitskij}, G.~M., \& {Tolmachev}, A.~M. 2001, \bibinfo{title}{{Variability of the H$_{2}$O maser associated with the Mira variable RS Virginis},} \aap, 376, 928, \dodoi{10.1051/0004-6361:20010967}

\bibitem[{D.~A. {Levine} {et~al.}(1993){Levine}, {Morris}, {Taylor}, \& {Schulman}}]{Levine1993}
{Levine}, D.~A., {Morris}, M., {Taylor}, G., \& {Schulman}, E. 1993, in American Astronomical Society Meeting Abstracts, Vol. 183, American Astronomical Society Meeting Abstracts, 116.09

\bibitem[{M.~O. {Lewis} {et~al.}(2020){Lewis}, {Pihlstr{\"o}m}, {Sjouwerman}, {Stroh}, {Morris}, \& {BAaDE Collaboration}}]{Lewis2020}
{Lewis}, M.~O., {Pihlstr{\"o}m}, Y.~M., {Sjouwerman}, L.~O., {et~al.} 2020, \bibinfo{title}{{Carbon- and Oxygen-rich Asymptotic Giant Branch (AGB) Stars in the Bulge Asymmetries and Dynamical Evolution (BAaDE) Survey},} \apj, 892, 52, \dodoi{10.3847/1538-4357/ab7920}

\bibitem[{L. {Likkel} \& M. {Morris}(1988){Likkel} \& {Morris}}]{Likkel1988}
{Likkel}, L., \& {Morris}, M. 1988, \bibinfo{title}{{The Circumstellar Water Fountain of IRAS 16342-3814: A Very High Velocity Bipolar Flow},} \apj, 329, 914, \dodoi{10.1086/166435}

\bibitem[{S.~T. {Linden} {et~al.}(2020){Linden}, {Murphy}, {Dong}, {Momjian}, {Kennicutt}, {Meier}, {Schinnerer}, \& {Turner}}]{Linden2020}
{Linden}, S.~T., {Murphy}, E.~J., {Dong}, D., {et~al.} 2020, \bibinfo{title}{{The Star Formation in Radio Survey: 3-33 GHz Imaging of Nearby Galaxy Nuclei and Extranuclear Star-forming Regions},} \apjs, 248, 25, \dodoi{10.3847/1538-4365/ab8a4d}

\bibitem[{M. {Lindqvist} {et~al.}(1992){Lindqvist}, {Winnberg}, {Habing}, \& {Matthews}}]{Lindqvist1992}
{Lindqvist}, M., {Winnberg}, A., {Habing}, H.~J., \& {Matthews}, H.~E. 1992, \bibinfo{title}{{OH/IR stars close to the Galactic Centre. I. Observational data.},} \aaps, 92, 43

\bibitem[{H.~S. {Liszt}(1992){Liszt}}]{Liszt1992}
{Liszt}, H.~S. 1992, \bibinfo{title}{{Radio Images of Sagittarius. I. Overview, Sagittarius D, and Sagittarius E},} \apjs, 82, 495, \dodoi{10.1086/191727}

\bibitem[{M.~M. {Litvak}(1969){Litvak}}]{Litvak1969}
{Litvak}, M.~M. 1969, \bibinfo{title}{{Hydroxyl and Water Masers in Protostars},} Science, 165, 855, \dodoi{10.1126/science.165.3896.855}

\bibitem[{S.~N. {Longmore} {et~al.}(2013){Longmore}, {Bally}, {Testi}, {Purcell}, {Walsh}, {Bressert}, {Pestalozzi}, {Molinari}, {Ott}, {Cortese}, {Battersby}, {Murray}, {Lee}, {Kruijssen}, {Schisano}, \& {Elia}}]{Longmore2013}
{Longmore}, S.~N., {Bally}, J., {Testi}, L., {et~al.} 2013, \bibinfo{title}{{Variations in the Galactic star formation rate and density thresholds for star formation},} \mnras, 429, 987, \dodoi{10.1093/mnras/sts376}

\bibitem[{S.~N. {Longmore} {et~al.}(2026){Longmore}, {Bally}, {Barnes}, {Battersby}, {Colzi}, {Ginsburg}, {Henshaw}, {Ho}, {Jim{\'e}nez-Serra}, {Kruijssen}, {Mills}, {Petkova}, {Sormani}, {Tress}, {Walker}, {Wallace}, {Alkhuja}, {Armillotta}, {Budaiev}, {Buddhacharya}, {Bulatek}, {Burton}, {Butterfield}, {Busch}, {Caselli}, {Chevance}, {Cook}, {Crowe}, {D{\'\i}az-Rodr{\'\i}guez}, {DiTeodoro}, {Dicker}, {Dutkowska}, {Fairley}, {Federrath}, {Fedriani}, {Feng}, {Fiteni}, {Fuller}, {Garc{\'\i}a}, {Goicoechea}, {Girichidis}, {Glover}, {Gorski}, {Gramze}, {Gu}, {Hatchfield}, {Henkel}, {Houghton}, {Hsieh}, {Hu}, {Immer}, {Jeff}, {Karoly}, {Kauffmann}, {Klessen}, {Krumholz}, {Lazarian}, {Levesque}, {Liang}, {Lipman}, {Liu}, {Lu}, {Luo}, {Lupi}, {McCafferty}, {Mart{\'\i}n}, {Mazoochi}, {Morris}, {Nonhebel}, {Nogueras-Lara}, {Oka}, {Ott}, {Padovani}, {Pan}, {Pineda}, {Pillai}, {Pound}, {Requena Torres}, {Riquelme-V{\'a}squez}, {Rivilla}, {Salo}, {S{\'a}nchez-Monge}, {Santa-Maria}, {Schoedel}, {Schmiedeke},
  {Schultheis}, {Smith}, {Sofue}, {Testi}, {Tremblay}, {Vasini}, {Vermari{\"e}n}, {Vikhlinin}, {Viti}, {Wang}, {Xu}, {Zhang}, \& {Zhang}}]{Longmore2026}
{Longmore}, S.~N., {Bally}, J., {Barnes}, A.~T., {et~al.} 2026, \bibinfo{title}{{ALMA Central Molecular Zone Exploration Survey (ACES) I: Overview},} \mnras, in press, \dodoi{10.48550/arXiv.2602.20340}

\bibitem[{X. {Lu} {et~al.}(2020){Lu}, {Cheng}, {Ginsburg}, {Longmore}, {Kruijssen}, {Battersby}, {Zhang}, \& {Walker}}]{Lu2020}
{Lu}, X., {Cheng}, Y., {Ginsburg}, A., {et~al.} 2020, \bibinfo{title}{{ALMA Observations of Massive Clouds in the Central Molecular Zone: Jeans Fragmentation and Cluster Formation},} \apjl, 894, L14, \dodoi{10.3847/2041-8213/ab8b65}

\bibitem[{X. {Lu} {et~al.}(2019{\natexlab{a}}){Lu}, {Zhang}, {Kauffmann}, {Pillai}, {Ginsburg}, {Mills}, {Kruijssen}, {Longmore}, {Battersby}, {Liu}, \& {Gu}}]{Lu2019}
{Lu}, X., {Zhang}, Q., {Kauffmann}, J., {et~al.} 2019{\natexlab{a}}, \bibinfo{title}{{Star Formation Rates of Massive Molecular Clouds in the Central Molecular Zone},} \apj, 872, 171, \dodoi{10.3847/1538-4357/ab017d}

\bibitem[{X. {Lu} {et~al.}(2019{\natexlab{b}}){Lu}, {Mills}, {Ginsburg}, {Walker}, {Barnes}, {Butterfield}, {Henshaw}, {Battersby}, {Kruijssen}, {Longmore}, {Zhang}, {Bally}, {Kauffmann}, {Ott}, {Rickert}, \& {Wang}}]{Lu-Mills2019}
{Lu}, X., {Mills}, E. A.~C., {Ginsburg}, A., {et~al.} 2019{\natexlab{b}}, \bibinfo{title}{{A Census of Early-phase High-mass Star Formation in the Central Molecular Zone},} \apjs, 244, 35, \dodoi{10.3847/1538-4365/ab4258}

\bibitem[{X. {Lu} {et~al.}(2021){Lu}, {Li}, {Ginsburg}, {Longmore}, {Kruijssen}, {Walker}, {Feng}, {Zhang}, {Battersby}, {Pillai}, {Mills}, {Kauffmann}, {Cheng}, \& {Inutsuka}}]{Lu2021}
{Lu}, X., {Li}, S., {Ginsburg}, A., {et~al.} 2021, \bibinfo{title}{{ALMA Observations of Massive Clouds in the Central Molecular Zone: Ubiquitous Protostellar Outflows},} \apj, 909, 177, \dodoi{10.3847/1538-4357/abde3c}

\bibitem[{X. {Lu} {et~al.}(2026){Lu}, {Walker}, {Ginsburg}, {Barnes}, {Hsieh}, {Sanchez-Monge}, {Gramze}, {Budaiev}, {Pound}, {Pineda}, {Bulatek}, {Cook}, {Henshaw}, {Immer}, {Issac}, {Jeff}, {Liang}, {Longmore}, {Mills}, {Martin}, {Pan}, {Zhang}, {Bally}, {Battersby}, {Colzi}, {Ho}, {Jimenez-Serra}, {Kruijssen}, {Petkova}, {Sormani}, {Tress}, {Wallace}, {Armijos-Abendano}, {Armillotta}, {Bijas}, {Buddhacharya}, {Busch}, {Butterfield}, {Chevance}, {Diaz-Rodriguez}, {Federrath}, {Fedriani}, {Garcia}, {Gu}, {Hatchfield}, {Houghton}, {Hu}, {Karoly}, {Klessen}, {Krumholz}, {Liu}, {Mazoochi}, {Nogueras-Lara}, {Pare}, {Riquelme-Vasquez}, {Rivilla}, {Santa-Maria}, {Schmiedeke}, {Sofue}, {Tolls}, {Wang}, {Williams}, {Xu}, \& {Zhang}}]{Lu2026}
{Lu}, X., {Walker}, D.~L., {Ginsburg}, A., {et~al.} 2026, \bibinfo{title}{{ALMA Central Molecular Zone Exploration Survey (ACES)-IV. Data of the two intermediate-width spectral windows},} \mnras, in press, \dodoi{10.48550/arXiv.2602.20445}

\bibitem[{N. {Matsunaga} {et~al.}(2009){Matsunaga}, {Kawadu}, {Nishiyama}, {Nagayama}, {Hatano}, {Tamura}, {Glass}, \& {Nagata}}]{Matsunaga2009}
{Matsunaga}, N., {Kawadu}, T., {Nishiyama}, S., {et~al.} 2009, \bibinfo{title}{{A near-infrared survey of Miras and the distance to the Galactic Centre},} \mnras, 399, 1709, \dodoi{10.1111/j.1365-2966.2009.15393.x}

\bibitem[{R.~A. {McLaren} \& A.~L. {Betz}(1980){McLaren} \& {Betz}}]{McLaren1980}
{McLaren}, R.~A., \& {Betz}, A.~L. 1980, \bibinfo{title}{{Infrared observations of circumstellar ammonio in OH/IR supergiants.},} \apjl, 240, L159, \dodoi{10.1086/183345}

\bibitem[{M.~L. {Meeks} {et~al.}(1969){Meeks}, {Carter}, {Barrett}, {Schwartz}, {Waters}, \& {Brown}}]{Meeks1969}
{Meeks}, M.~L., {Carter}, J.~C., {Barrett}, A.~H., {et~al.} 1969, \bibinfo{title}{{Water Vapor: Observations of Galactic Sources},} Science, 165, 180, \dodoi{10.1126/science.165.3889.180}

\bibitem[{D.~M. {Mehringer} \& K.~M. {Menten}(1997){Mehringer} \& {Menten}}]{Mehringer1997}
{Mehringer}, D.~M., \& {Menten}, K.~M. 1997, \bibinfo{title}{{44 GHz Methanol Masers and Quasi-Thermal Emission in Sagittarius B2},} \apj, 474, 346, \dodoi{10.1086/303454}

\bibitem[{K.~M. {Menten} \& J. {Alcolea}(1995){Menten} \& {Alcolea}}]{Menten1995}
{Menten}, K.~M., \& {Alcolea}, J. 1995, \bibinfo{title}{{Detection of Ammonia Emission toward Oxygen-rich Evolved Stars},} \apj, 448, 416, \dodoi{10.1086/175971}

\bibitem[{M. {Messineo} {et~al.}(2002){Messineo}, {Habing}, {Sjouwerman}, {Omont}, \& {Menten}}]{Messineo2002}
{Messineo}, M., {Habing}, H.~J., {Sjouwerman}, L.~O., {Omont}, A., \& {Menten}, K.~M. 2002, \bibinfo{title}{{86 GHz SiO maser survey of late-type stars in the Inner Galaxy. I. Observational data},} \aap, 393, 115, \dodoi{10.1051/0004-6361:20021017}

\bibitem[{O. {Miettinen}(2012){Miettinen}}]{Miettinen2012}
{Miettinen}, O. 2012, \bibinfo{title}{{LABOCA 870 {\ensuremath{\mu}}m dust continuum mapping of selected infrared-dark cloud regions in the Galactic plane},} \aap, 542, A101, \dodoi{10.1051/0004-6361/201219144}

\bibitem[{E.~A.~C. {Mills} {et~al.}(2018){Mills}, {Ginsburg}, {Immer}, {Barnes}, {Wiesenfeld}, {Faure}, {Morris}, \& {Requena-Torres}}]{Mills2018}
{Mills}, E.~A.~C., {Ginsburg}, A., {Immer}, K., {et~al.} 2018, \bibinfo{title}{{The Dense Gas Fraction in Galactic Center Clouds},} \apj, 868, 7, \dodoi{10.3847/1538-4357/aae581}

\bibitem[{M.-A. {Miville-Desch{\^e}nes} {et~al.}(2017){Miville-Desch{\^e}nes}, {Murray}, \& {Lee}}]{Miville-Desch2017}
{Miville-Desch{\^e}nes}, M.-A., {Murray}, N., \& {Lee}, E.~J. 2017, \bibinfo{title}{{Physical Properties of Molecular Clouds for the Entire Milky Way Disk},} \apj, 834, 57, \dodoi{10.3847/1538-4357/834/1/57}

\bibitem[{K.-I. {Morita} {et~al.}(1992){Morita}, {Hasegawa}, {Ukita}, {Okumura}, \& {Ishiguro}}]{Morita1992}
{Morita}, K.-I., {Hasegawa}, T., {Ukita}, N., {Okumura}, S.~K., \& {Ishiguro}, M. 1992, \bibinfo{title}{{Accurate Positions of SiO Masers in Active Star-Forming Regions: Orion-KL, W51-IRS2, and Sagittarius-B2 MD5},} \pasj, 44, 373, \dodoi{10.1093/pasj/44.4.373}

\bibitem[{M. {Morris}(1976){Morris}}]{Morris1976}
{Morris}, M. 1976, \bibinfo{title}{{The extreme high-velocity H$_{2}$O maser features in W49N, W51, and Sagittarius B2.},} \apj, 210, 100, \dodoi{10.1086/154806}

\bibitem[{M. {Morris} \& E. {Serabyn}(1996){Morris} \& {Serabyn}}]{Morris1996}
{Morris}, M., \& {Serabyn}, E. 1996, \bibinfo{title}{{The Galactic Center Environment},} \araa, 34, 645, \dodoi{10.1146/annurev.astro.34.1.645}

\bibitem[{M.~P. {Muno} {et~al.}(2006){Muno}, {Bauer}, {Bandyopadhyay}, \& {Wang}}]{Muno2006}
{Muno}, M.~P., {Bauer}, F.~E., {Bandyopadhyay}, R.~M., \& {Wang}, Q.~D. 2006, \bibinfo{title}{{A Chandra Catalog of X-Ray Sources in the Central 150 pc of the Galaxy},} \apjs, 165, 173, \dodoi{10.1086/504798}

\bibitem[{E.~J. {Murphy} {et~al.}(2011){Murphy}, {Condon}, {Schinnerer}, {Kennicutt}, {Calzetti}, {Armus}, {Helou}, {Turner}, {Aniano}, {Beir{\~a}o}, {Bolatto}, {Brandl}, {Croxall}, {Dale}, {Donovan Meyer}, {Draine}, {Engelbracht}, {Hunt}, {Hao}, {Koda}, {Roussel}, {Skibba}, \& {Smith}}]{Murphy2011}
{Murphy}, E.~J., {Condon}, J.~J., {Schinnerer}, E., {et~al.} 2011, \bibinfo{title}{{Calibrating Extinction-free Star Formation Rate Diagnostics with 33 GHz Free-free Emission in NGC 6946},} \apj, 737, 67, \dodoi{10.1088/0004-637X/737/2/67}

\bibitem[{N. {Murray} \& M. {Rahman}(2010){Murray} \& {Rahman}}]{Murray2010}
{Murray}, N., \& {Rahman}, M. 2010, \bibinfo{title}{{Star Formation in Massive Clusters Via the Wilkinson Microwave Anisotropy Probe and the Spitzer Glimpse Survey},} \apj, 709, 424, \dodoi{10.1088/0004-637X/709/1/424}

\bibitem[{A. {Nilipour} {et~al.}(2024){Nilipour}, {Ott}, {Meier}, {Svoboda}, {Sormani}, {Ginsburg}, {Gramze}, {Butterfield}, \& {Klessen}}]{Nilipour2024}
{Nilipour}, A., {Ott}, J., {Meier}, D.~S., {et~al.} 2024, \bibinfo{title}{{Turbulent Pressure Heats Gas and Suppresses Star Formation in Galactic Bar Molecular Clouds},} \apj, 977, 37, \dodoi{10.3847/1538-4357/ad8631}

\bibitem[{M. {Nonhebel} {et~al.}(2024){Nonhebel}, {Barnes}, {Immer}, {Armijos-Abenda{\~n}o}, {Bally}, {Battersby}, {Burton}, {Butterfield}, {Colzi}, {Garc{\'\i}a}, {Ginsburg}, {Henshaw}, {Hu}, {Jim{\'e}nez-Serra}, {Klessen}, {Kruijssen}, {Liang}, {Longmore}, {Lu}, {Mart{\'\i}n}, {Mills}, {Nogueras-Lara}, {Petkova}, {Pineda}, {Rivilla}, {S{\'a}nchez-Monge}, {Santa-Maria}, {Smith}, {Sofue}, {Sormani}, {Tolls}, {Walker}, {Wallace}, {Wang}, {Williams}, \& {Xu}}]{Nonhebel2024}
{Nonhebel}, M., {Barnes}, A.~T., {Immer}, K., {et~al.} 2024, \bibinfo{title}{{Disruption of a massive molecular cloud by a supernova in the Galactic Centre: Initial results from the ACES project},} \aap, 691, A70, \dodoi{10.1051/0004-6361/202451190}

\bibitem[{J. {Ott} {et~al.}(2018){Ott}, {Krieger}, {Rickert}, {Meier}, {Ginsburg}, {Yusef-Zadeh}, \& {SWAG Team}}]{Ott2018}
{Ott}, J., {Krieger}, N., {Rickert}, M., {et~al.} 2018, in Astrophysical Masers: Unlocking the Mysteries of the Universe, ed. A.~{Tarchi}, M.~J. {Reid}, \& P.~{Castangia}, Vol. 336, 172--175, \dodoi{10.1017/S1743921317009322}

\bibitem[{F. {Palagi} {et~al.}(1993){Palagi}, {Cesaroni}, {Comoretto}, {Felli}, \& {Natale}}]{Palagi1993}
{Palagi}, F., {Cesaroni}, R., {Comoretto}, G., {Felli}, M., \& {Natale}, V. 1993, \bibinfo{title}{{Classification and statistical properties of galactic H2O masers.},} \aaps, 101, 153

\bibitem[{H. {Parsons} {et~al.}(2018){Parsons}, {Dempsey}, {Thomas}, {Berry}, {Currie}, {Friberg}, {Wouterloot}, {Chrysostomou}, {Graves}, {Tilanus}, {Bell}, \& {Rawlings}}]{Parsons2018}
{Parsons}, H., {Dempsey}, J.~T., {Thomas}, H.~S., {et~al.} 2018, \bibinfo{title}{{The Dusty Galactic Center as Seen by SCUBA-2},} \apjs, 234, 22, \dodoi{10.3847/1538-4365/aa989c}

\bibitem[{S.~E. {Persson} {et~al.}(1983){Persson}, {Aaronson}, {Cohen}, {Frogel}, \& {Matthews}}]{Persson1983}
{Persson}, S.~E., {Aaronson}, M., {Cohen}, J.~G., {Frogel}, J.~A., \& {Matthews}, K. 1983, \bibinfo{title}{{Photometric studies of composite stellar systems. V. Infrared photometry of star clusters in the Magellanic Clouds.},} \apj, 266, 105, \dodoi{10.1086/160763}

\bibitem[{Y.~M. {Pihlstr{\"o}m} {et~al.}(2014){Pihlstr{\"o}m}, {Sjouwerman}, {Frail}, {Claussen}, {Mesler}, \& {McEwen}}]{Pihlstrom2014}
{Pihlstr{\"o}m}, Y.~M., {Sjouwerman}, L.~O., {Frail}, D.~A., {et~al.} 2014, \bibinfo{title}{{Detection of Class I Methanol (CH$_{3}$OH) Maser Candidates in Supernova Remnants},} \aj, 147, 73, \dodoi{10.1088/0004-6256/147/4/73}

\bibitem[{C.~R. {Purcell} {et~al.}(2012){Purcell}, {Longmore}, {Walsh}, {Whiting}, {Breen}, {Britton}, {Brooks}, {Burton}, {Cunningham}, {Green}, {Harvey-Smith}, {Hindson}, {Hoare}, {Indermuehle}, {Jones}, {Lo}, {Lowe}, {Phillips}, {Thompson}, {Urquhart}, {Voronkov}, \& {White}}]{Purcell2012}
{Purcell}, C.~R., {Longmore}, S.~N., {Walsh}, A.~J., {et~al.} 2012, \bibinfo{title}{{The H$_{2}$O Southern Galactic Plane Survey: NH$_{3}$ (1,1) and (2,2) catalogues},} \mnras, 426, 1972, \dodoi{10.1111/j.1365-2966.2012.21800.x}

\bibitem[{H.-H. {Qiao} {et~al.}(2018){Qiao}, {Walsh}, {Breen}, {G{\'o}mez}, {Dawson}, {Imai}, {Ellingsen}, {Green}, \& {Shen}}]{Qiao2018}
{Qiao}, H.-H., {Walsh}, A.~J., {Breen}, S.~L., {et~al.} 2018, \bibinfo{title}{{Accurate OH Maser Positions. II. The Galactic Center Region},} \apjs, 239, 15, \dodoi{10.3847/1538-4365/aae580}

\bibitem[{S.~L. {Qin} {et~al.}(2011){Qin}, {Schilke}, {Rolffs}, {Comito}, {Lis}, \& {Zhang}}]{Qin2011}
{Qin}, S.~L., {Schilke}, P., {Rolffs}, R., {et~al.} 2011, \bibinfo{title}{{Submillimeter continuum observations of Sagittarius B2 at subarcsecond spatial resolution},} \aap, 530, L9, \dodoi{10.1051/0004-6361/201116928}

\bibitem[{S.-L. {Qin} {et~al.}(2008){Qin}, {Zhao}, {Moran}, {Marrone}, {Patel}, {Wang}, {Liu}, \& {Kuan}}]{Qin2008}
{Qin}, S.-L., {Zhao}, J.-H., {Moran}, J.~M., {et~al.} 2008, \bibinfo{title}{{Infall and Outflow of Molecular Gas in Sgr B2},} \apj, 677, 353, \dodoi{10.1086/529067}

\bibitem[{S.~V. {Ram{\'\i}rez} {et~al.}(2008){Ram{\'\i}rez}, {Arendt}, {Sellgren}, {Stolovy}, {Cotera}, {Smith}, \& {Yusef-Zadeh}}]{Spitzer2008}
{Ram{\'\i}rez}, S.~V., {Arendt}, R.~G., {Sellgren}, K., {et~al.} 2008, \bibinfo{title}{{Point Sources from a Spitzer IRAC Survey of the Galactic Center},} \apjs, 175, 147, \dodoi{10.1086/524015}

\bibitem[{M. {Rickert}(2017){Rickert}}]{Rickert2017}
{Rickert}, M. 2017, PhD thesis, Northwestern University

\bibitem[{M. {Rickert} {et~al.}(2019){Rickert}, {Yusef-Zadeh}, \& {Ott}}]{Rickert2019}
{Rickert}, M., {Yusef-Zadeh}, F., \& {Ott}, J. 2019, \bibinfo{title}{{A 6.7 GHz methanol maser survey of the central molecular zone},} \mnras, 482, 5349, \dodoi{10.1093/mnras/sty2901}

\bibitem[{T.~P. {Robitaille} {et~al.}(2008){Robitaille}, {Meade}, {Babler}, {Whitney}, {Johnston}, {Indebetouw}, {Cohen}, {Povich}, {Sewilo}, {Benjamin}, \& {Churchwell}}]{Robitaille2008}
{Robitaille}, T.~P., {Meade}, M.~R., {Babler}, B.~L., {et~al.} 2008, \bibinfo{title}{{Intrinsically Red Sources Observed by Spitzer in the Galactic Midplane},} \aj, 136, 2413, \dodoi{10.1088/0004-6256/136/6/2413}

\bibitem[{L.~F. {Rodriguez} {et~al.}(1980){Rodriguez}, {Moran}, {Ho}, \& {Gottlieb}}]{Rodriguez1980}
{Rodriguez}, L.~F., {Moran}, J.~M., {Ho}, P.~T.~P., \& {Gottlieb}, E.~W. 1980, \bibinfo{title}{{Radio observations of water vapor, hydroxyl, silicon monoxide, ammonia, carbon monoxide, and compact H II regions in the vicinities of suspected Herbig-Haro objects.},} \apj, 235, 845, \dodoi{10.1086/157687}

\bibitem[{R. {Sahai} {et~al.}(1999){Sahai}, {te Lintel Hekkert}, {Morris}, {Zijlstra}, \& {Likkel}}]{Sahai1999}
{Sahai}, R., {te Lintel Hekkert}, P., {Morris}, M., {Zijlstra}, A., \& {Likkel}, L. 1999, \bibinfo{title}{{The ``Water-Fountain Nebula'' IRAS 16342-3814: Hubble Space Telescope/Very Large Array Study of a Bipolar Protoplanetary Nebula},} \apjl, 514, L115, \dodoi{10.1086/311955}

\bibitem[{D. {Sakai} {et~al.}(2023){Sakai}, {Oyama}, {Nagayama}, {Honma}, \& {Kobayashi}}]{Sakai2023}
{Sakai}, D., {Oyama}, T., {Nagayama}, T., {Honma}, M., \& {Kobayashi}, H. 2023, \bibinfo{title}{{Water maser distributions and their internal motions in the Sagittarius B2 complex},} \pasj, 75, 937, \dodoi{10.1093/pasj/psad052}

\bibitem[{N.~N. {Samus'} {et~al.}(2017){Samus'}, {Kazarovets}, {Durlevich}, {Kireeva}, \& {Pastukhova}}]{Samus2017}
{Samus'}, N.~N., {Kazarovets}, E.~V., {Durlevich}, O.~V., {Kireeva}, N.~N., \& {Pastukhova}, E.~N. 2017, \bibinfo{title}{{General catalogue of variable stars: Version GCVS 5.1},} Astronomy Reports, 61, 80, \dodoi{10.1134/S1063772917010085}

\bibitem[{R.~J. {Sault} {et~al.}(1995){Sault}, {Teuben}, \& {Wright}}]{Sault1995}
{Sault}, R.~J., {Teuben}, P.~J., \& {Wright}, M.~C.~H. 1995, in Astronomical Society of the Pacific Conference Series, Vol.~77, Astronomical Data Analysis Software and Systems IV, ed. R.~A. {Shaw}, H.~E. {Payne}, \& J.~J.~E. {Hayes}, 433, \dodoi{10.48550/arXiv.astro-ph/0612759}

\bibitem[{M. {Schultheis} {et~al.}(1999){Schultheis}, {Ganesh}, {Simon}, {Omont}, {Alard}, {Borsenberger}, {Copet}, {Epchtein}, {Fouqu{\'e}}, \& {Habing}}]{Schultheis1999}
{Schultheis}, M., {Ganesh}, S., {Simon}, G., {et~al.} 1999, \bibinfo{title}{{Interstellar extinction towards the inner Galactic Bulge},} \aap, 349, L69, \dodoi{10.48550/arXiv.astro-ph/9908349}

\bibitem[{M. {Schultheis} {et~al.}(2000){Schultheis}, {Ganesh}, {Glass}, {Omont}, {Ortiz}, {Simon}, {van Loon}, {Alard}, {Blommaert}, {Borsenberger}, {Fouqu{\'e}}, \& {Habing}}]{Schultheis2000}
{Schultheis}, M., {Ganesh}, S., {Glass}, I.~S., {et~al.} 2000, \bibinfo{title}{{DENIS and ISOGAL properties of variable star candidates in the Galactic Bulge},} \aap, 362, 215

\bibitem[{P.~R. {Schwartz} \& A.~H. {Barrett}(1970){Schwartz} \& {Barrett}}]{Schwartz1970}
{Schwartz}, P.~R., \& {Barrett}, A.~H. 1970, \bibinfo{title}{{Observations of Water-Vapor Emission Associated with Infrared Stars},} \apjl, 159, L123, \dodoi{10.1086/180491}

\bibitem[{M.~N. {Sevenster} {et~al.}(1997){Sevenster}, {Chapman}, {Habing}, {Killeen}, \& {Lindqvist}}]{Sevenster1997}
{Sevenster}, M.~N., {Chapman}, J.~M., {Habing}, H.~J., {Killeen}, N.~E.~B., \& {Lindqvist}, M. 1997, \bibinfo{title}{{The ATCA/VLA OH 1612 MHz survey. I. Observations of the galactic bulge Region},} \aaps, 122, 79, \dodoi{10.1051/aas:1997294}

\bibitem[{T. {Shimoikura} {et~al.}(2005){Shimoikura}, {Kobayashi}, {Omodaka}, {Diamond}, {Matveyenko}, \& {Fujisawa}}]{Shimoikura2005}
{Shimoikura}, T., {Kobayashi}, H., {Omodaka}, T., {et~al.} 2005, \bibinfo{title}{{VLBA Observations of a Bursting Water Maser in Orion KL},} \apj, 634, 459, \dodoi{10.1086/432865}

\bibitem[{L.~O. {Sjouwerman} {et~al.}(2010){Sjouwerman}, {Pihlstr{\"o}m}, \& {Fish}}]{Sjouwerman2010}
{Sjouwerman}, L.~O., {Pihlstr{\"o}m}, Y.~M., \& {Fish}, V.~L. 2010, \bibinfo{title}{{Expanded Very Large Array Detection of 36.2 GHz Class I Methanol Masers in Sagittarius A},} \apjl, 710, L111, \dodoi{10.1088/2041-8205/710/2/L111}

\bibitem[{L.~O. {Sjouwerman} {et~al.}(1998){Sjouwerman}, {van Langevelde}, {Winnberg}, \& {Habing}}]{Sjouwerman1998}
{Sjouwerman}, L.~O., {van Langevelde}, H.~J., {Winnberg}, A., \& {Habing}, H.~J. 1998, \bibinfo{title}{{A new sample of OH/IR stars in the Galactic center},} \aaps, 128, 35, \dodoi{10.1051/aas:1998127}

\bibitem[{V.~I. {Slysh} {et~al.}(1994){Slysh}, {Kalenskii}, {Valtts}, \& {Otrupcek}}]{Slysh1994}
{Slysh}, V.~I., {Kalenskii}, S.~V., {Valtts}, I.~E., \& {Otrupcek}, R. 1994, \bibinfo{title}{{The Parkes Survey of Methanol Masers at 44.07-GHz},} \mnras, 268, 464, \dodoi{10.1093/mnras/268.2.464}

\bibitem[{L.~E. {Snyder} \& D. {Buhl}(1974){Snyder} \& {Buhl}}]{Snyder1974}
{Snyder}, L.~E., \& {Buhl}, D. 1974, \bibinfo{title}{{Detection of Possible Maser Emission Near 3.48 Millimeters from an Unidentified Molecular Species in Orion},} \apjl, 189, L31, \dodoi{10.1086/181457}

\bibitem[{A.~M. {Sobolev} {et~al.}(1997){Sobolev}, {Cragg}, \& {Godfrey}}]{Sobolev1997}
{Sobolev}, A.~M., {Cragg}, D.~M., \& {Godfrey}, P.~D. 1997, \bibinfo{title}{{Pumping of Class II methanol masers. II. The 5\_1\_-6\_0\_A\^+\^ transition.},} \aap, 324, 211

\bibitem[{Y. {Sofue} {et~al.}(2025){Sofue}, {Oka}, {Longmore}, {Walker}, {Ginsburg}, {Henshaw}, {Bally}, {Barnes}, {Battersby}, {Colzi}, {Ho}, {Jimenez-Serra}, {Kruijssen}, {Mills}, {Petkova}, {Sormani}, {Wallace}, {Armijos-Abenda{\~n}o}, {Dutkowska}, {Enokiya}, {Fukui}, {Garc{\'\i}a}, {Guzman}, {Henkel}, {Hsieh}, {Hu}, {Immer}, {Jeff}, {Klessen}, {Kohno}, {Krumholz}, {Lipman}, {Morris}, {Nogueras-Lara}, {Nonhebel}, {Ott}, {Pineda}, {Mart{\'\i}n}, {Requena-Torres}, {Rivilla}, {Riquelme-V{\'a}squez}, {S{\'a}nchez-Monge}, {Santa-Maria}, {Smith}, {Tanvir}, {Tolls}, \& {Wang}}]{Sofue2025}
{Sofue}, Y., {Oka}, T., {Longmore}, S.~N., {et~al.} 2025, \bibinfo{title}{{The Galactic Center arms inferred from the ALMA CMZ Exploration Survey (ACES)},} \pasj, 77, 687, \dodoi{10.1093/pasj/psaf034}

\bibitem[{M.~C. {Sormani} \& A.~T. {Barnes}(2019){Sormani} \& {Barnes}}]{Sormani_Barnes2019}
{Sormani}, M.~C., \& {Barnes}, A.~T. 2019, \bibinfo{title}{{Mass inflow rate into the Central Molecular Zone: observational determination and evidence of episodic accretion},} \mnras, 484, 1213, \dodoi{10.1093/mnras/stz046}

\bibitem[{M.~C. {Sormani} {et~al.}(2015){Sormani}, {Binney}, \& {Magorrian}}]{Sormani2015}
{Sormani}, M.~C., {Binney}, J., \& {Magorrian}, J. 2015, \bibinfo{title}{{Gas flow in barred potentials},} \mnras, 449, 2421, \dodoi{10.1093/mnras/stv441}

\bibitem[{M.~C. {Sormani} {et~al.}(2020){Sormani}, {Tress}, {Glover}, {Klessen}, {Battersby}, {Clark}, {Hatchfield}, \& {Smith}}]{Sormani2020}
{Sormani}, M.~C., {Tress}, R.~G., {Glover}, S. C.~O., {et~al.} 2020, \bibinfo{title}{{Simulations of the Milky Way's Central Molecular Zone - II. Star formation},} \mnras, 497, 5024, \dodoi{10.1093/mnras/staa1999}

\bibitem[{M.~C. {Sormani} {et~al.}(2019){Sormani}, {Tre{\ss}}, {Glover}, {Klessen}, {Barnes}, {Battersby}, {Clark}, {Hatchfield}, \& {Smith}}]{Sormani2019}
{Sormani}, M.~C., {Tre{\ss}}, R.~G., {Glover}, S. C.~O., {et~al.} 2019, \bibinfo{title}{{The geometry of the gas surrounding the Central Molecular Zone: on the origin of localized molecular clouds with extreme velocity dispersions},} \mnras, 488, 4663, \dodoi{10.1093/mnras/stz2054}

\bibitem[{D.~G. {Steer} {et~al.}(1984){Steer}, {Dewdney}, \& {Ito}}]{Steer1984}
{Steer}, D.~G., {Dewdney}, P.~E., \& {Ito}, M.~R. 1984, \bibinfo{title}{{Enhancements to the deconvolution algorithm 'CLEAN'},} \aap, 137, 159

\bibitem[{M.~C. {Stroh} {et~al.}(2019){Stroh}, {Pihlstr{\"o}m}, {Sjouwerman}, {Lewis}, {Claussen}, {Morris}, \& {Rich}}]{Stroh2019}
{Stroh}, M.~C., {Pihlstr{\"o}m}, Y.~M., {Sjouwerman}, L.~O., {et~al.} 2019, \bibinfo{title}{{The Bulge Asymmetries and Dynamical Evolution (BAaDE) SiO Maser Survey at 86 GHz with ALMA},} \apjs, 244, 25, \dodoi{10.3847/1538-4365/ab3c35}

\bibitem[{M. {Szymczak} {et~al.}(2005){Szymczak}, {Pillai}, \& {Menten}}]{Szymczak2005}
{Szymczak}, M., {Pillai}, T., \& {Menten}, K.~M. 2005, \bibinfo{title}{{Masers as signposts of high-mass protostars. A water maser survey of methanol maser sources},} \aap, 434, 613, \dodoi{10.1051/0004-6361:20042437}

\bibitem[{M.~B. {Taylor}(2005){Taylor}}]{topcat2005}
{Taylor}, M.~B. 2005, in Astronomical Society of the Pacific Conference Series, Vol. 347, Astronomical Data Analysis Software and Systems XIV, ed. P.~{Shopbell}, M.~{Britton}, \& R.~{Ebert}, 29

\bibitem[{A.~R. {Thompson} {et~al.}(2017){Thompson}, {Moran}, \& {Swenson}}]{Thompson2017}
{Thompson}, A.~R., {Moran}, J.~M., \& {Swenson}, Jr., G.~W. 2017, {Interferometry and Synthesis in Radio Astronomy, 3rd Edition}, \dodoi{10.1007/978-3-319-44431-4}

\bibitem[{A.~M. {Titmarsh} {et~al.}(2016){Titmarsh}, {Ellingsen}, {Breen}, {Caswell}, \& {Voronkov}}]{Titmarsh2016}
{Titmarsh}, A.~M., {Ellingsen}, S.~P., {Breen}, S.~L., {Caswell}, J.~L., \& {Voronkov}, M.~A. 2016, \bibinfo{title}{{A search for water masers associated with class II methanol masers - II. Longitude range 341{\textdegree} to 6{\textdegree}},} \mnras, 459, 157, \dodoi{10.1093/mnras/stw636}

\bibitem[{J.~M. {Torrelles} {et~al.}(1998){Torrelles}, {G{\'o}mez}, {Rodr{\'\i}guez}, {Curiel}, {Anglada}, \& {Ho}}]{Torrelles1998}
{Torrelles}, J.~M., {G{\'o}mez}, J.~F., {Rodr{\'\i}guez}, L.~F., {et~al.} 1998, \bibinfo{title}{{Radio Continuum-H$_{2}$O Maser Systems in NGC 2071: H$_{2}$O Masers Tracing a Jet (IRS 1) and a Rotating Proto-planetary Disk of Radius 20 AU (IRS 3)},} \apj, 505, 756, \dodoi{10.1086/306205}

\bibitem[{J.~M. {Torrelles} {et~al.}(1997){Torrelles}, {G{\'o}mez}, {Rodr{\'\i}guez}, {Ho}, {Curiel}, \& {V{\'a}zquez}}]{Torrelles1997}
{Torrelles}, J.~M., {G{\'o}mez}, J.~F., {Rodr{\'\i}guez}, L.~F., {et~al.} 1997, \bibinfo{title}{{A Radio Jet-H$_{2}$O Maser System in W75N(B) at a 200 Au Scale: Exploring the Evolutionary Stages of Young Stellar Objects},} \apj, 489, 744, \dodoi{10.1086/304824}

\bibitem[{R.~G. {Tress} {et~al.}(2024){Tress}, {Sormani}, {Girichidis}, {Glover}, {Klessen}, {Smith}, {Sobacchi}, {Armillotta}, {Barnes}, {Battersby}, {Bogue}, {Brucy}, {Colzi}, {Federrath}, {Garc{\'\i}a}, {Ginsburg}, {G{\"o}ller}, {Hatchfield}, {Henkel}, {Hennebelle}, {Henshaw}, {Hirschmann}, {Hu}, {Kauffmann}, {Kruijssen}, {Lazarian}, {Lipman}, {Longmore}, {Morris}, {Nogueras-Lara}, {Petkova}, {Pillai}, {Rivilla}, {S{\'a}nchez-Monge}, {Soler}, {Whitworth}, \& {Zhang}}]{Tress2024}
{Tress}, R.~G., {Sormani}, M.~C., {Girichidis}, P., {et~al.} 2024, \bibinfo{title}{{Magnetic field morphology and evolution in the Central Molecular Zone and its effect on gas dynamics},} \aap, 691, A303, \dodoi{10.1051/0004-6361/202450035}

\bibitem[{J.~L. {Turner} \& P.~T.~P. {Ho}(1994){Turner} \& {Ho}}]{Turner1994}
{Turner}, J.~L., \& {Ho}, P. T.~P. 1994, \bibinfo{title}{{Bright Radio Continuum Emission from Star Formation in the Cores of Nearby Spiral Galaxies},} \apj, 421, 122, \dodoi{10.1086/173631}

\bibitem[{J.~S. {Urquhart} {et~al.}(2011){Urquhart}, {Morgan}, {Figura}, {Moore}, {Lumsden}, {Hoare}, {Oudmaijer}, {Mottram}, {Davies}, \& {Dunham}}]{Urquhart2011}
{Urquhart}, J.~S., {Morgan}, L.~K., {Figura}, C.~C., {et~al.} 2011, \bibinfo{title}{{The Red MSX Source survey: ammonia and water maser analysis of massive star-forming regions},} \mnras, 418, 1689, \dodoi{10.1111/j.1365-2966.2011.19594.x}

\bibitem[{J.~S. {Urquhart} {et~al.}(2013){Urquhart}, {Moore}, {Schuller}, {Wyrowski}, {Menten}, {Thompson}, {Csengeri}, {Walmsley}, {Bronfman}, \& {K{\"o}nig}}]{Urquhart2013}
{Urquhart}, J.~S., {Moore}, T.~J.~T., {Schuller}, F., {et~al.} 2013, \bibinfo{title}{{ATLASGAL - environments of 6.7 GHz methanol masers},} \mnras, 431, 1752, \dodoi{10.1093/mnras/stt287}

\bibitem[{I.~E. {Val'tts} {et~al.}(2000){Val'tts}, {Ellingsen}, {Slysh}, {Kalenskii}, {Otrupcek}, \& {Larionov}}]{VES2000}
{Val'tts}, I.~E., {Ellingsen}, S.~P., {Slysh}, V.~I., {et~al.} 2000, \bibinfo{title}{{Detection of new sources of methanol emission at 95GHz with the Mopra telescope},} \mnras, 317, 315, \dodoi{10.1046/j.1365-8711.2000.03518.x}

\bibitem[{J. {van der Walt}(2005){van der Walt}}]{van_der_Walt2005}
{van der Walt}, J. 2005, \bibinfo{title}{{On the number and lifetime of 6.7-GHz methanol masers},} \mnras, 360, 153, \dodoi{10.1111/j.1365-2966.2005.09026.x}

\bibitem[{W.~H.~T. {Vlemmings} \& H.~J. {van Langevelde}(2005){Vlemmings} \& {van Langevelde}}]{Vlemmings2005}
{Vlemmings}, W.~H.~T., \& {van Langevelde}, H.~J. 2005, \bibinfo{title}{{Astrophysical water masers: Line profiles analysis},} \aap, 434, 1021, \dodoi{10.1051/0004-6361:20042430}

\bibitem[{E.~I. {Vorobyov}(2010){Vorobyov}}]{Vorobyov2010}
{Vorobyov}, E.~I. 2010, \bibinfo{title}{{Lifetime of the Embedded Phase of Low-Mass Star Formation and the Envelope Depletion Rates},} \apj, 713, 1059, \dodoi{10.1088/0004-637X/713/2/1059}

\bibitem[{J.~M. {Vorster} {et~al.}(2024){Vorster}, {Chibueze}, {Hirota}, {MacLeod}, {van der Walt}, {Vorobyov}, {Sobolev}, \& {Juvela}}]{Vorster2024}
{Vorster}, J.~M., {Chibueze}, J.~O., {Hirota}, T., {et~al.} 2024, \bibinfo{title}{{Identifying the mechanisms of water maser variability during the accretion burst in NGC6334I},} \aap, 691, A157, \dodoi{10.1051/0004-6361/202450751}

\bibitem[{A.~J. {Walsh} {et~al.}(1998){Walsh}, {Burton}, {Hyland}, \& {Robinson}}]{Walsh1998}
{Walsh}, A.~J., {Burton}, M.~G., {Hyland}, A.~R., \& {Robinson}, G. 1998, \bibinfo{title}{{Studies of ultracompact HII regions - II. High-resolution radio continuum and methanol maser survey},} \mnras, 301, 640, \dodoi{10.1046/j.1365-8711.1998.02014.x}

\bibitem[{A.~J. {Walsh} {et~al.}(1997){Walsh}, {Hyland}, {Robinson}, \& {Burton}}]{Walsh1997}
{Walsh}, A.~J., {Hyland}, A.~R., {Robinson}, G., \& {Burton}, M.~G. 1997, \bibinfo{title}{{Studies of ultracompact HII regions - I. Methanol maser survey of IRAS-selected sources},} \mnras, 291, 261, \dodoi{10.1093/mnras/291.2.261}

\bibitem[{A.~J. {Walsh} {et~al.}(2014){Walsh}, {Purcell}, {Longmore}, {Breen}, {Green}, {Harvey-Smith}, {Jordan}, \& {Macpherson}}]{Walsh2014}
{Walsh}, A.~J., {Purcell}, C.~R., {Longmore}, S.~N., {et~al.} 2014, \bibinfo{title}{{Accurate water maser positions from HOPS},} \mnras, 442, 2240, \dodoi{10.1093/mnras/stu989}

\bibitem[{A.~J. {Walsh} {et~al.}(2011){Walsh}, {Breen}, {Britton}, {Brooks}, {Burton}, {Cunningham}, {Green}, {Harvey-Smith}, {Hindson}, {Hoare}, {Indermuehle}, {Jones}, {Lo}, {Longmore}, {Lowe}, {Phillips}, {Purcell}, {Thompson}, {Urquhart}, {Voronkov}, {White}, \& {Whiting}}]{Walsh2011}
{Walsh}, A.~J., {Breen}, S.~L., {Britton}, T., {et~al.} 2011, \bibinfo{title}{{The H$_{2}$O Southern Galactic Plane Survey (HOPS) - I. Techniques and H$_{2}$O maser data},} \mnras, 416, 1764, \dodoi{10.1111/j.1365-2966.2011.19115.x}

\bibitem[{S. {Wang} \& X. {Chen}(2019){Wang} \& {Chen}}]{Wang2019}
{Wang}, S., \& {Chen}, X. 2019, \bibinfo{title}{{The Optical to Mid-infrared Extinction Law Based on the APOGEE, Gaia DR2, Pan-STARRS1, SDSS, APASS, 2MASS, and WISE Surveys},} \apj, 877, 116, \dodoi{10.3847/1538-4357/ab1c61}

\bibitem[{B.~A. {Whitney} {et~al.}(2003){Whitney}, {Wood}, {Bjorkman}, \& {Cohen}}]{Whitney2003}
{Whitney}, B.~A., {Wood}, K., {Bjorkman}, J.~E., \& {Cohen}, M. 2003, \bibinfo{title}{{Two-dimensional Radiative Transfer in Protostellar Envelopes. II. An Evolutionary Sequence},} \apj, 598, 1079, \dodoi{10.1086/379068}

\bibitem[{B.~A. {Whitney} {et~al.}(2004){Whitney}, {Indebetouw}, {Babler}, {Meade}, {Watson}, {Wolff}, {Wolfire}, {Clemens}, {Bania}, {Benjamin}, {Cohen}, {Devine}, {Dickey}, {Heitsch}, {Jackson}, {Kobulnicky}, {Marston}, {Mathis}, {Mercer}, {Stauffer}, {Stolovy}, \& {Churchwell}}]{Whitney2004}
{Whitney}, B.~A., {Indebetouw}, R., {Babler}, B.~L., {et~al.} 2004, \bibinfo{title}{{A GLIMPSE of Star Formation in the Giant H II Region RCW 49},} \apjs, 154, 315, \dodoi{10.1086/422557}

\bibitem[{B.~A. {Wilking} {et~al.}(1989){Wilking}, {Lada}, \& {Young}}]{Wilking1989}
{Wilking}, B.~A., {Lada}, C.~J., \& {Young}, E.~T. 1989, \bibinfo{title}{{IRAS Observations of the rho Ophiuchi Infrared Cluster: Spectral Energy Distributions and Luminosity Function},} \apj, 340, 823, \dodoi{10.1086/167439}

\bibitem[{T.~L. Wilson {et~al.}(2013)Wilson, Rohlfs, \& H{\"u}ttemeister}]{Tools}
Wilson, T.~L., Rohlfs, K., \& H{\"u}ttemeister, S. 2013, Tools of Radio Astronomy (Berlin, Heidelberg: Springer Berlin Heidelberg), \dodoi{10.1007/978-3-642-39950-3_1}

\bibitem[{W.~E. {Wilson} {et~al.}(2011){Wilson}, {Ferris}, {Axtens}, {Brown}, {Davis}, {Hampson}, {Leach}, {Roberts}, {Saunders}, {Koribalski}, {Caswell}, {Lenc}, {Stevens}, {Voronkov}, {Wieringa}, {Brooks}, {Edwards}, {Ekers}, {Emonts}, {Hindson}, {Johnston}, {Maddison}, {Mahony}, {Malu}, {Massardi}, {Mao}, {McConnell}, {Norris}, {Schnitzeler}, {Subrahmanyan}, {Urquhart}, {Thompson}, \& {Wark}}]{Wilson2011}
{Wilson}, W.~E., {Ferris}, R.~H., {Axtens}, P., {et~al.} 2011, \bibinfo{title}{{The Australia Telescope Compact Array Broad-band Backend: description and first results},} \mnras, 416, 832, \dodoi{10.1111/j.1365-2966.2011.19054.x}

\bibitem[{K.~T. {Wong} {et~al.}(2018){Wong}, {Menten}, {Kami{\'n}ski}, {Wyrowski}, {Lacy}, \& {Greathouse}}]{Wong2018}
{Wong}, K.~T., {Menten}, K.~M., {Kami{\'n}ski}, T., {et~al.} 2018, \bibinfo{title}{{Circumstellar ammonia in oxygen-rich evolved stars},} \aap, 612, A48, \dodoi{10.1051/0004-6361/201731873}

\bibitem[{F. {Yusef-Zadeh} {et~al.}(2013){Yusef-Zadeh}, {Cotton}, {Viti}, {Wardle}, \& {Royster}}]{Yusef-Zadeh2013}
{Yusef-Zadeh}, F., {Cotton}, W., {Viti}, S., {Wardle}, M., \& {Royster}, M. 2013, \bibinfo{title}{{Widespread Methanol Emission from the Galactic Center: The Role of Cosmic Rays},} \apjl, 764, L19, \dodoi{10.1088/2041-8205/764/2/L19}

\bibitem[{F. {Yusef-Zadeh} {et~al.}(2009){Yusef-Zadeh}, {Hewitt}, {Arendt}, {Whitney}, {Rieke}, {Wardle}, {Hinz}, {Stolovy}, {Lang}, {Burton}, \& {Ramirez}}]{Yusef-Zadeh2009}
{Yusef-Zadeh}, F., {Hewitt}, J.~W., {Arendt}, R.~G., {et~al.} 2009, \bibinfo{title}{{Star Formation in the Central 400 pc of the Milky Way: Evidence for a Population of Massive Young Stellar Objects},} \apj, 702, 178, \dodoi{10.1088/0004-637X/702/1/178}

\bibitem[{Y.-J. {Zhang} {et~al.}(2016){Zhang}, {Zhou}, {Esimbek}, {He}, {Li}, {Tang}, {Ji}, {Yuan}, \& {Guo}}]{Zhang2016}
{Zhang}, Y.-J., {Zhou}, J.-J., {Esimbek}, J., {et~al.} 2016, \bibinfo{title}{{The global chemical properties of high-mass star forming clumps at different evolutionary stages},} \apss, 361, 191, \dodoi{10.1007/s10509-016-2773-5}

\end{thebibliography}
\bibliographystyle{aasjournalv7}

\begin{figure*}[htb!]
\includegraphics[width=\linewidth]{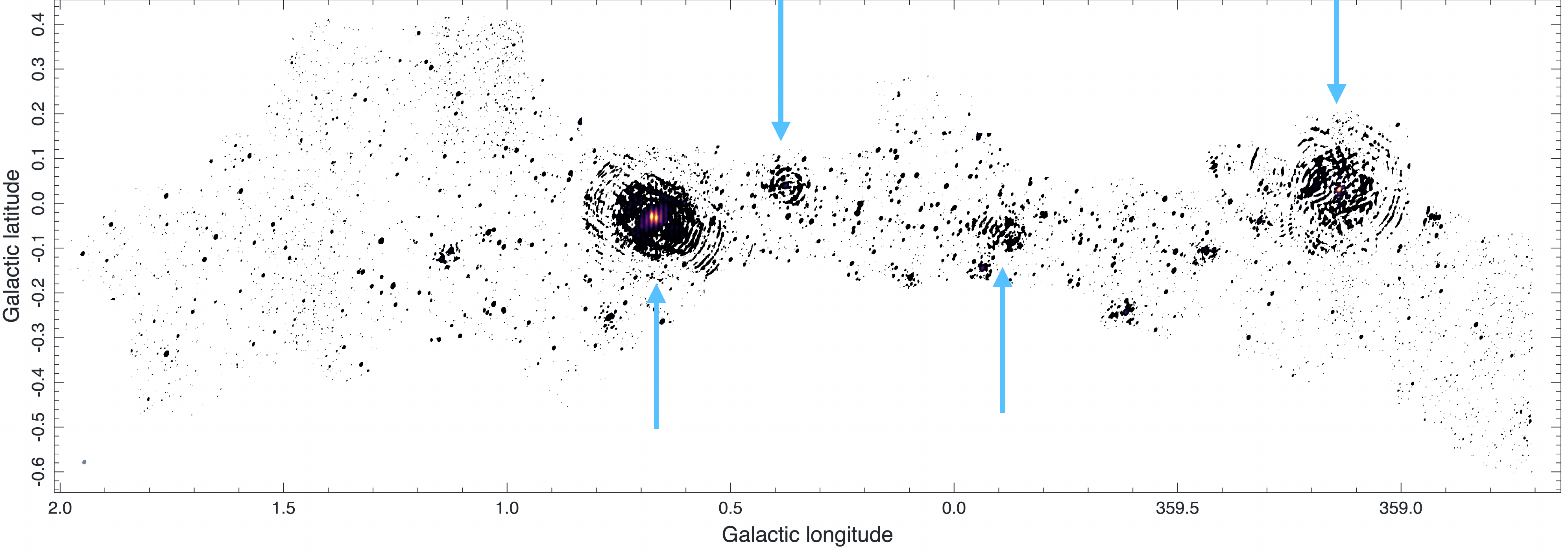}
\caption{A 5$\sigma$ cutoff integrated intensity map of the 22 GHz water maser data over the full survey velocity range ($-250$ to $+250$\,km\,s$^{-1}$) prior to masking. The sidelobes are seen by the circular patterns, which the blue arrows label.}
\label{fig:nonmasked_mom0}
\end{figure*}

\appendix
The figures below show the 22 GHz water maser integrated intensity map before masking sidelobes (Figure \ref{fig:nonmasked_mom0}) and the sensitivity map with the 31 regions that \texttt{astrodendro} was independently ran on.

\section{Sidelobe and Sensitivity Figures} \label{sec:appendix_figs}

\begin{figure*}[htb!]
\includegraphics[width=\linewidth]{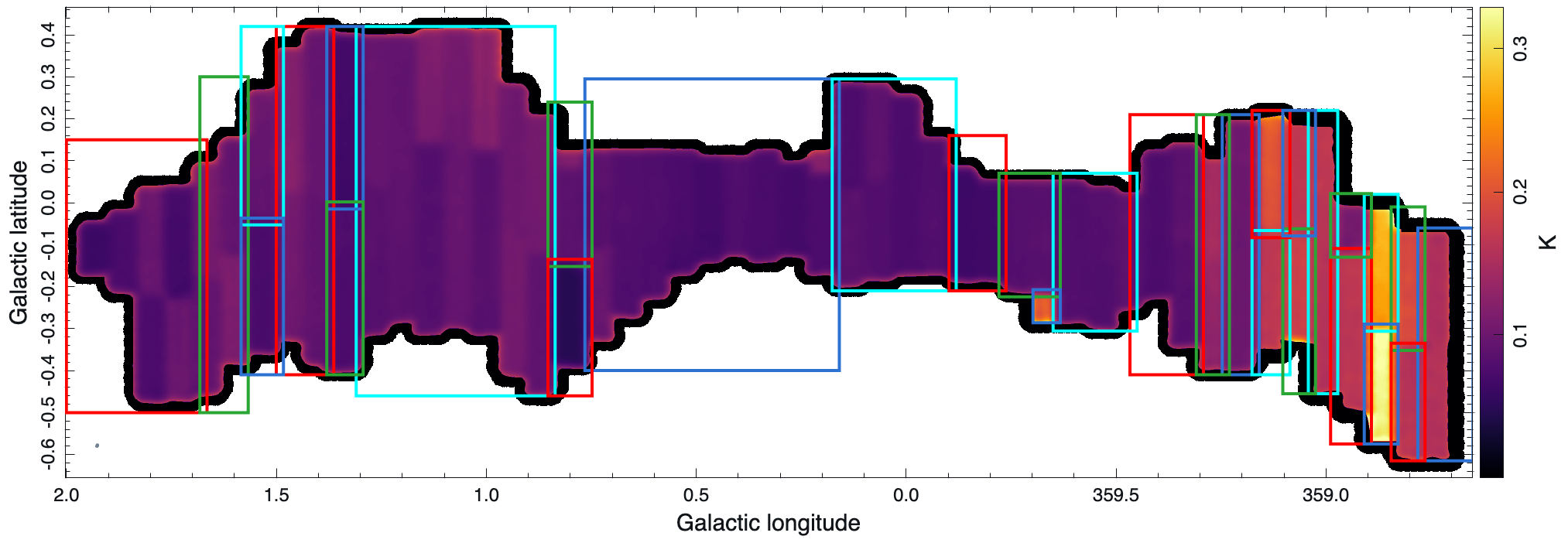}
\caption{SWAG sensitivity map with 31 rectangles showing the 31 separate regions used during the \texttt{astrodendro} analysis. The regions were chosen to account for the variable rms across the map, where the color of the map represents the local noise. To minimize possible edge effects, there is a 1 arcminute overlap between each region where 30 arcseconds of each edge are excluded during the clump finding algorithm to avoid double counting.}
\label{fig:sens_regions}
\end{figure*}

\section{Fitted SWAG H$_2$O Maser Spectra} \label{sec:appendix_fits}
The plots below show the Gaussian fit (orange) overlaid on the data (blue) for all 593 SWAG H$_2$O maser sources. The velocity range was chosen for each source by subtracting 20\,km\,s$^{-1}$ from the most blueshifted component and adding 20\,km\,s$^{-1}$ to the most redshifted component. Thus, each spectrum shows all of the maser peaks detected for each source.

\begin{figure}
\figurenum{25}
\includegraphics[width=\linewidth]{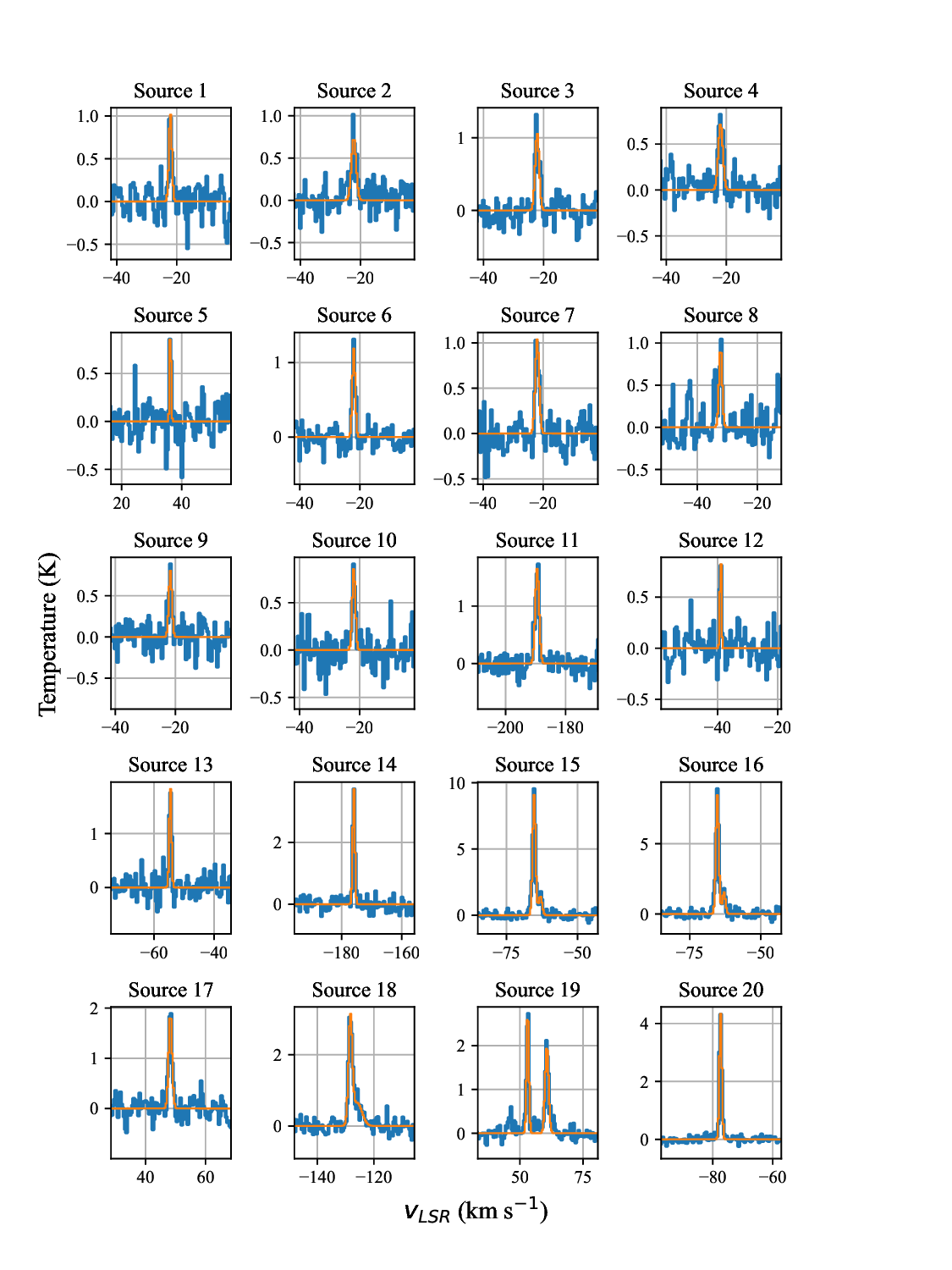}
\caption{All of the detected SWAG 22 GHz H$_2$O maser spectra. The data is in blue and the Gaussian fit is in orange. Each spectrum is zoomed in to show $-$20\,km\,s$^{-1}$ from the most blue shifted peak and +20\,km\,s$^{-1}$ from the most red shifted peak. The complete figure set will be available in the online journal}
\end{figure}

\section{SWAG H$_2$O Maser with Fitted ACES SiO Maser Counterparts Spectra} \label{sec:appendix_fits_swag_aces}
For each SWAG H$_2$O maser source that has an ACES SiO maser counterpart, the spectrum of both the H$_2$O and SiO maser is listed. The SiO maser counterpart spectrum is shown below the relevant H$_2$O maser spectrum. For example, below H$_2$O maser Source 102 is the ACES SiO maser spectrum counterpart. The data (in blue) and the Gaussian fit (in orange) are shown in all the spectra.

\begin{figure}
\figurenum{26}
\includegraphics[width=\linewidth]{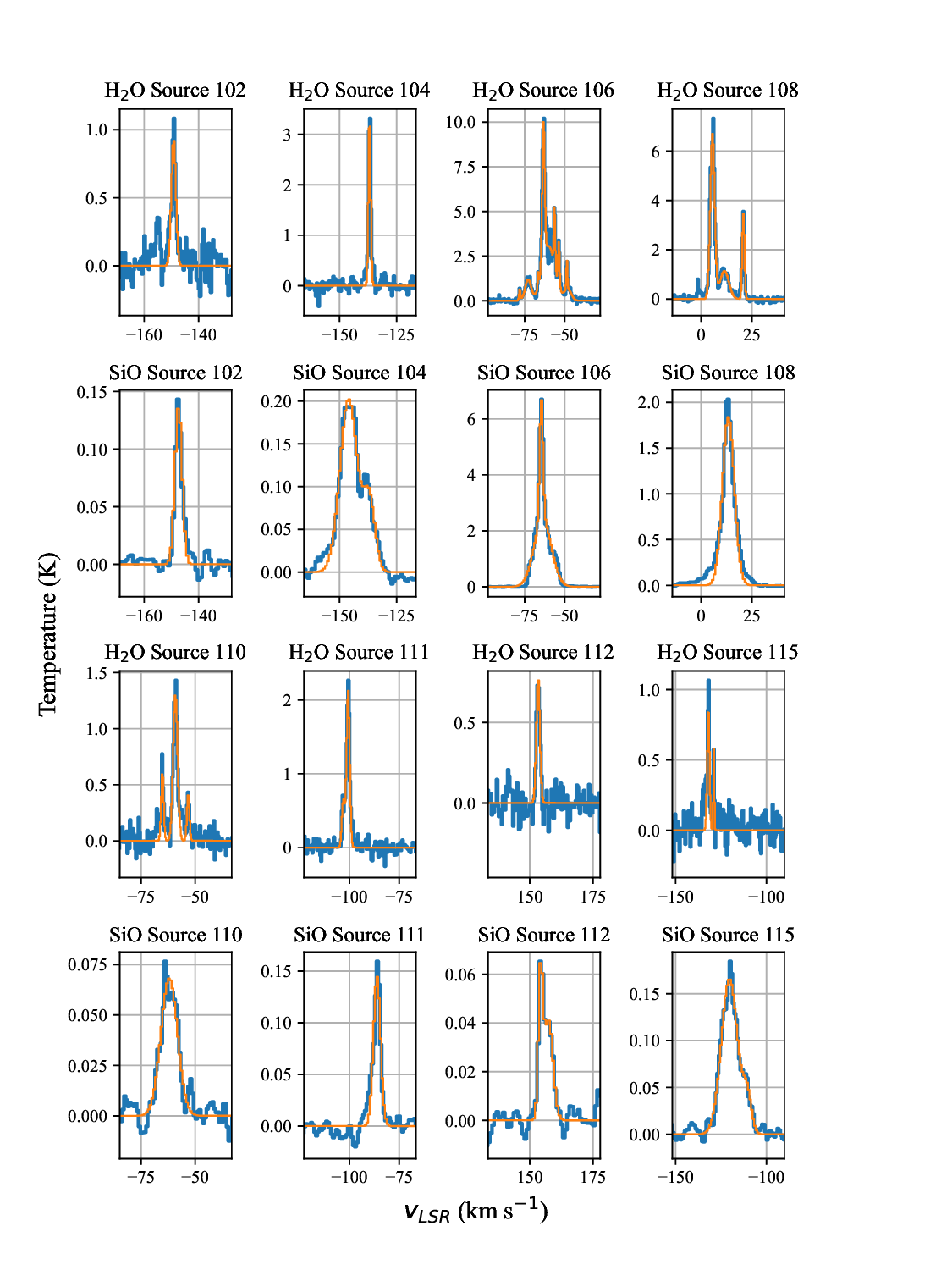}
\caption{All of the SWAG H$_2$O maser spectra that have an ACES SiO maser counterpart are shown along with the SiO maser spectra. Directly underneath each H$_2$O spectrum is the ACES SiO maser counterpart spectrum. The data is in blue and the Gaussian fit is overlaid in orange. Each spectrum is zoomed in to show $-$20\,km\,s$^{-1}$ from the most blue shifted peak and +20\,km\,s$^{-1}$ from the most red shifted peak between H$_2$O and SiO.}
\end{figure}

\section{Astrodendro Spectra from the ``Maybe'' Catalog} \label{sec:maybe_appendix}

\begin{figure}
\figurenum{27}
\includegraphics[width=\linewidth]{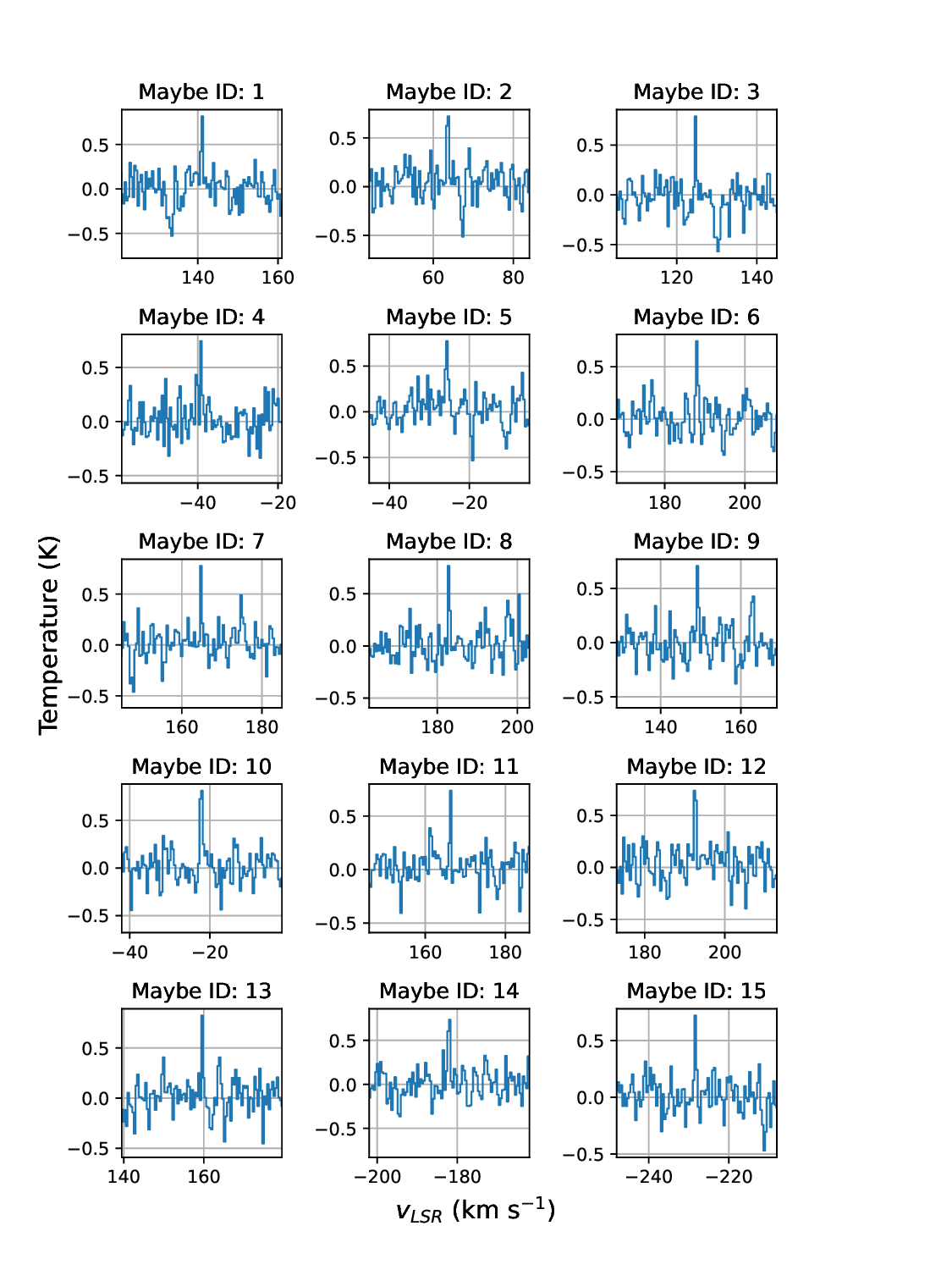}
\caption{Spectra for the masers in the maybe catalog which were extracted by using \texttt{astrodendro} with a 4$\sigma$ detection threshold. None of these masers are in the ironclad
catalog.}
\end{figure}

\end{document}